\documentclass[letterpaper,onecolumn]{IEEEtran}

\usepackage[utf8]{inputenc}
\usepackage[T1]{fontenc}
\usepackage{url}
\usepackage{ifthen}
\usepackage{cite}
\usepackage{bm}
\usepackage[cmex10]{amsmath}
\usepackage{amsthm}
\usepackage{algorithmicx,algorithm}
\usepackage[noend]{algpseudocode}
\usepackage{subcaption}
\usepackage{placeins}

\usepackage{mathtools}
\usepackage{amssymb}
\usepackage{booktabs}
\usepackage{caption}
\usepackage{longtable}
\newtheorem{definition}{Definition}
\newtheorem{theorem}{Theorem}
\newtheorem{lemma}{Lemma}
\newtheorem{prop}{Proposition}
\newtheorem{remark}{Remark}
\newtheorem{corollary}{Corollary}
\usepackage{graphicx}
\usepackage{tikz}
\def \Ng{\it{Ngh}}
\def \PXb{\bar{P}_X}
\def \dest{{\mathrm{dest}}}
\def \PYb{\bar{P}_Y}
\newcommand{\LN}{\mathrm{LN}}

\newcommand{\head}{{\rm head}}
\newcommand{\tail}{{\rm tail}}

\usepackage{enumitem}
\usepackage[hidelinks,bookmarksnumbered]{hyperref}
\hypersetup{
  pdftitle={On the Network Coding Capacity of Wireless Multicast Networks under One-Hop Interference},
  pdfauthor={Xiaohong Cai, Raymond W. Yeung}
}
\makeatletter
\newenvironment{breakablealgorithm}
{
		\begin{center}
			\refstepcounter{algorithm}
			\hrule height.8pt depth0pt \kern2pt
			\renewcommand{\caption}[2][\relax]{
				{\raggedright\textbf{\ALG@name~\thealgorithm} ##2\par}
				\ifx\relax##1\relax
				\addcontentsline{loa}{algorithm}{\protect\numberline{\thealgorithm}##2}
				\else
				\addcontentsline{loa}{algorithm}{\protect\numberline{\thealgorithm}##1}
				\fi
				\kern2pt\hrule\kern2pt
			}
		}{
		\kern2pt\hrule\relax
	\end{center}
}
\makeatother

\begin{document}
\title{On the Network Coding Capacity of Wireless Multicast Networks
under One-Hop Interference}

\author{Xiaohong~Cai and Raymond~W.~Yeung%
\thanks{X. Cai and R. W. Yeung are with the Department of Information
Engineering, The Chinese University of Hong Kong, Shatin, New Territories,
Hong Kong SAR, China (e-mail: cx021@ie.cuhk.edu.hk; whyeung@ie.cuhk.edu.hk).
This work was supported in part by a fellowship award from the Research
Grants Council of the Hong Kong Special Administrative Region, China,
under Grant CUHK SRFS2223-4S03.}}

\maketitle

\begin{abstract}
This paper is an in-depth study on the network coding capacity of a wireless network subject to the one-hop interference constraint.
Consider a finite directed acyclic wireless network with a source \(s\) and a destination set \(\mathcal T\) under the one-hop interference model. Network coding is allowed throughout the network, and the network capacity \(C\) is defined as the maximum multicast rate from \(s\) to all the destinations in \(\mathcal T\) that can be supported by the network. We assume that every non-destination node can multicast losslessly to any nonempty subset of its out-neighbors. A feasible resource allocation scheme assigns subsets of a resource pool to these local multicast transmissions, subject to the constraint from the one-hop interference model that transmissions incident to a common node must use disjoint resources. We first prove that for each feasible resource allocation, the maximum multicast rate is the size of the minimum source-destination cut over all destinations in the hypergraph representation of the network. The network capacity \(C\) is then the maximum of this min-cut value over all feasible resource allocations.
With the size of the resource pool normalized to~1, we prove the universal upper bound \(C\le 1\).
Then we obtain the exact value of $C$ for a few simple networks. While it is very difficult to determine $C$ in closed form for a general network, we obtain various lower and upper bounds on $C$ when the network satisfies certain structural properties. For networks with two destinations, we show that if both are reachable from $s$ and neither is directly connected to $s$, then either $C = 1/2$ or $3/4 \le C \le 1$.
For the latter class of networks, we study the special case of butterfly-like networks and tighten the upper bound to $5/6$. Finally, we obtain a necessary and sufficient condition for a butterfly-like network to achieve this upper bound.

\end{abstract}

\begin{IEEEkeywords}
Network coding, directed hypergraphs, wireless multicast networks, one-hop interference, resource allocation.
\end{IEEEkeywords}

\section{Introduction}

Network coding has fundamentally changed the understanding of information flow in communication networks. In the seminal work of Ahlswede, Cai, Li, and Yeung~\cite{AhlswedeCaiLiYeung2000}, it was shown that, for a single-source multicast session over a noiseless directed network, allowing intermediate nodes to apply coding to incoming information can achieve the multicast capacity characterized by the minimum source-destination cut, which in general is not possible by routing alone. Subsequent works established the sufficiency of linear network coding for multicast and developed algebraic frameworks for code construction~\cite{LiYeungCai2003}\cite{KoetterMedard2003}, and showed that random linear network coding provides a distributed and robust approach to multicast~\cite{HoMedardKoetterKargerEffrosShiLeong2006}. These results form the classical foundation of network coding, where link capacities are usually treated as fixed and independent resources, which is a valid assumption for wireline networks.

Wireless networks, however, differ from wireline networks in two essential aspects. First, wireless transmission has a broadcast nature: a single transmission from a node may be received by multiple neighboring nodes. Second, wireless transmissions share a common medium and are constrained by interference. In particular, under the \emph{one-hop} (also called \emph{primary}) interference model, two transmissions that are incident to a common node cannot share the same resource.

Interference-aware scheduling in wireless networks has been extensively studied, often through conflict graphs or matching-based formulations~\cite{TassiulasEphremides1992}\cite{JainPadhyePadmanabhanQiu2005}. When wireless broadcast and network coding are considered together, scheduling must account for both broadcast transmissions and coded information flows. Distributed scheduling formulations have been developed for wireless networks that exploit both broadcast and network coding~\cite{CuiChenHo2010}. Thus, in wireless multicast networks, capacity depends not only on connectivity and coding opportunities, but also on the interaction between wireless broadcast and interference constraints.

Several works have studied network coding over wireless or packet networks from optimization, algorithmic, and implementation perspectives. Minimum-cost multicast over coded packet networks, including wireless packet networks, was studied in~\cite{LunRatnakarMedardKoetterKargerHoAhmedZhao2006}. Practical wireless network coding architectures such as COPE demonstrated that coding can improve throughput in wireless mesh networks by exploiting overhearing and packet mixing~\cite{KattiRahulHuKatabiMedardCrowcroft2008}. The work in~\cite{RajawatGatsisGiannakis2011} studied cross-layer resource allocation for coded wireless multicast over fading broadcast links.

In this paper, we study the fundamental limit on the multicast rate supported by a given wireless multicast network under the one-hop interference model. We consider a finite directed acyclic wireless network in which a source \(s\) multicasts a common message to every destination in \(\mathcal T\). To remove the effects of transmission noise, we assume that sufficient error control is employed so that the local transmissions are lossless. Specifically, a local multicast transmission sends the same information from one node to a set of neighboring nodes without error. A resource allocation scheme assigns measurable subsets of the resource pool to such transmissions, subject to the one-hop interference constraint that transmissions incident to a common node receive disjoint resources. The network capacity is the maximum multicast rate supportable by the network.

Compared with our work, instead of assuming lossless local transmissions, the framework in~\cite{RajawatGatsisGiannakis2011} accounts for wireless broadcast and one-hop interference in cross-layer resource allocation. In particular, it includes conflict-graph scheduling of wireless broadcasts under one-hop interference. Their work focuses on jointly optimizing coded flows, link capacities, and power allocations, whereas our work focuses on characterizing the network capacity under resource allocations constrained by the one-hop interference model.

Without loss of generality, we normalize the size of the resource pool to 1. With this, it can be shown that the network capacity is upper bounded by 1 (see Theorem~\ref{them: C<=1}).
The central difficulty of determining the network capacity is that even similar network structures can have very different network capacities under one-hop interference. A single source-destination path, or {\it routing path}, with at least one relay node has rate at most \(1/2\), because two consecutive transmissions on the path are incident to the same relay node and hence must use disjoint resources. When there are two disjoint routing paths (i.e., the routing paths are node-disjoint except at the source and the destination), one may hope to achieve rate \(1\) by using the two paths in parallel; however, as will be discussed shortly, this depends on the parity of the path lengths (odd or even). In networks with multiple destinations, the interaction between routing paths becomes more complicated: paths may share a common prefix before branching, creating multicast opportunities, and distinct paths may merge at an intermediate node, creating intersections where incident transmissions compete for resources. The main objective of this paper is to formalize these structural phenomena and quantify their impact on the network coding capacity.

The contributions of this paper are summarized as follows.

\noindent First, we introduce a hypergraph representation for an acyclic wireless network. Then, we obtain a mincut characterization of the multicast capacity of the network in terms of this hypergraph.

Second, we study networks formed by disjoint routing paths, with two paths connecting the source to each destination. We first prove that \(C=1\) if, for every destination, at least one of its two paths has length one or the two paths have the \emph{same parity}. We then consider the single-destination case, where the destination is connected by two disjoint routing paths, both of length at least two and of \emph{opposite parity}. If their lengths are \(L_1\) and \(L_2\), we show that the exact capacity is
\[
1-\frac{1}{2\max\{L_1,L_2\}},
\]
which is strictly less than 1.
Thus, even in the absence of path intersections, the parity of the path lengths can cause a capacity loss under one-hop interference. We also extend the analysis to multi-destination networks formed by disjoint routing paths and determine their exact capacity.

Third, we focus on networks with at least two disjoint routing paths from the source to each destination.
 We first show that for every destination not directly connected to \(s\), two disjoint routing paths from \(s\) to that destination are necessary for the capacity to exceed \(1/2\).  We then show that, in the two-destination case, if one destination has three or more disjoint routing paths and the other has at least two, it is always possible to select two disjoint routing paths to each destination such that the subgraph formed by these paths contains no \emph{intersection node}, where an intersection node is a non-destination node with input degree at least 2. For the case where there exist only two disjoint routing paths for each destination, we show that it is always possible to find a subgraph that contains two disjoint routing paths for each destination and at most one intersection node.

Fourth, building on these structural results, we establish capacity bounds for two-destination networks. We prove that the existence of a routing subgraph guarantees that \(C\ge 3/4\), and that this lower bound can be improved to \(C\ge 5/6\) when an intersection-free routing subgraph exists. For a class of networks called \emph{butterfly-like networks}, we establish an upper bound of \(5/6\). We then prove necessary conditions for a resource allocation on a butterfly-like network to achieve a multicast rate of \(5/6\). We also prove a necessary and sufficient condition for a butterfly-like network to have capacity \(5/6\).

The rest of the paper is organized as follows. Section~\ref{Sec: System model} introduces the network model and discusses the hypergraph representation and the one-hop interference constraint. The hypergraph min-cut characterization of the network capacity is established. The dummy-node transformation and the edge-based representation that will be used later in the paper are discussed. Section~\ref{sec: Structural Preliminaries} develops path-based structural notions, including routing paths, multicast nodes, and intersection nodes. Section~\ref{sec: half-rate threshold} establishes the pathwise and network-level half-rate threshold for the network capacity. Section~\ref{sec: capacity of non-intersect network} studies disjoint routing paths and the parity effect, including the full-rate condition for the network capacity and the exact opposite-parity capacity. Section~\ref{Sec: Routing Graphs} introduces the two-destination routing graph and proves the structural reductions leading to intersection-free and butterfly-like networks. Section~\ref{Sec: Capacity Bounds for Two-Destination Routing Graphs} establishes various bounds on the network capacity including
a \(5/6\) lower bound for intersection-free networks, a \(3/4\) lower bound for general routing graphs, and a \(5/6\) upper bound for butterfly-like networks. Section~\ref{Sec: Conditions for Achieving the 5/6 Bound} gives a complete characterization of when butterfly-like networks achieve the \(5/6\) bound. Section~\ref{Sec: Conclusion} concludes the paper.

\section{System Model}\label{Sec: System model}
\subsection{Network Model and Hypergraph Representation}

 This section introduces the network model for a {\it lossless} wireless network comprising a finite number of wireless stations, including one source and multiple destinations.
 It is assumed that network coding can be applied throughout the network so that the maximum multicast transmission rate, i.e., the network capacity, can be achieved~\cite{AhlswedeCaiLiYeung2000}.

 We represent the network using a directed acyclic graph $G_0=(\mathcal{N}_0,\mathcal{E}_0)$, where $\mathcal{N}_0$ and $\mathcal{E}_0$ are finite sets of nodes and edges, respectively. The nodes in graph $G_0$ represent the stations in the network. The source is denoted by $s$, and the set of all the destinations is denoted by $\mathcal{T}$, where $s \notin \mathcal{T}$. An edge from node $a$ to node $b$ indicates that node $a$ can transmit information directly to node $b$. We use $\Ng (a) \coloneqq \{b \in \mathcal{N}_0: (a,b)\in \mathcal{E}_0\}$ to denote the set of {\it (out-)neighbors} of node $a$. Our model assumes that the source and the destinations cannot function as relay nodes, i.e., the source has only output edges, and the destinations have only input edges.

Due to the broadcast nature of wireless transmission, we assume that every non-destination node \(a\) can multicast to every nonempty subset \(B\subseteq\Ng(a)\), where the information sent by these multicast transmissions for different subsets can be different.
To facilitate our discussion, we use a hypergraph to represent all the possible transmissions in the network.
Specifically, for any node $a$ $\notin \mathcal{T}$ and any set of nodes $B \subseteq \Ng(a)$, where $B \neq \emptyset$, we use a hyperedge $(a, B)$ to represent the corresponding multicast transmission,\footnote{If $B$ is a singleton, then the transmission is a unicast, which is regarded as the degenerate case of a multicast. For notational and discussion convenience, we will not distinguish a hyperedge $(a, \{b\})$ and an edge $(a,b)$, and we call $(a, \{b\})$ a unicast hyperedge.} which will also be referred to as a {\em channel}. Node $a$ and the set of nodes $B$ are referred to as the input and output of the channel, denoted by $\tail(e)$ and $\head(e)$, respectively. With this channel, information can be broadcast losslessly from node $a$ to all the nodes in $B$ at a certain rate. Then, the graph $G_0=(\mathcal{N}_0, \mathcal{E}_0)$ can be transformed into a hypergraph $H=(\mathcal{N}_0, \mathcal{E}_H)$, where $\mathcal{E}_H=\{(a,B):  a \in \mathcal{N}_0 \setminus \mathcal{T}, \emptyset \neq B\subseteq \Ng(a)\}$.\footnote{Here, $H$ is a special hypergraph where each hyperedge has only one tail. In general, a hyperedge can have more than one tail \cite{cambini1997flows}.}

\subsection{One-Hop Interference and Feasible Resource Allocations}

We represent the whole resource pool by a set $\Omega$, and a resource by a subset of $\Omega$. We assume the resource pool can be split into arbitrary resource blocks (which will be referred to as ``a resource'' when there is no ambiguity).

Without loss of generality, we let the resource pool $\Omega$ be the interval $[0,1]$ in $\mathbb{R}$.
Let $\mathcal{L}(\Omega)$ denote the Lebesgue measurable subsets of $\Omega$.
A {\it resource allocation scheme} \(M\), henceforth simply referred to as a \emph{resource allocation}, is a function
\begin{equation}
    F_{\it{M}}: \mathcal{E}_H \rightarrow \mathcal{L}(\Omega)
\end{equation}
that maps a channel to a resource, which is a Lebesgue measurable subset of~$\Omega$. Note that a channel is mapped to one and only one resource, but more than one channel can be mapped to the same resource.

To simplify notation, write
$F_{M}(e) = m_e$. For two channels $e$ and $e'$, we say $m_e$ and $m_{e'}$ do not overlap to mean that
there is no shared resource between the two channels, i.e., $m_e \cap m_{e'}=\emptyset$. On a channel $e = (a,B)$, node~$a$ uses the resource $m_e$ to multicast information to all the nodes in $B$ at
a rate proportional to $|m_e|$.
For this reason, the capacity of hyperedge~$e$ is defined as $C_e = |m_e|$, which is also referred to as the weight of hyperedge~$e$.

The resource allocation scheme cannot allocate resources to the channels arbitrarily for different reasons. In this paper, we adopt the one-hop interference model that takes into account the interference between simultaneous transmissions. In this model, for distinct hyperedges $(a_1,B_1)$, $(a_2,B_2) \in \mathcal{E}_H$ such that $(\{a_1\}\cup B_1)\cap (\{a_2\}\cup B_2) \neq \emptyset$, the resources assigned to them must not overlap, i.e., $m_{(a_1,B_1)} \cap m_{(a_2,B_2)} = \emptyset$.

Let $\mathcal{M}$ be the set of all the resource allocation schemes under consideration.  The size of the set $\mathcal{M}$ can be uncountably infinite if the resource is infinitely divisible, which is assumed to be the case in our model. Our objective is to maximize the multicast rate of the network.

The relation \(C_e=|m_e|\) assumes the same transmission rate per unit resource for all hyperedges. Within a fixed resource pool, parallel unit-rate links between the same two nodes must use disjoint resources, so their maximum aggregate rate is no greater than that of a single unit-rate link. Moreover, the one-hop interference constraint is determined solely by the participating node sets of scheduled hyperedges. It does not account for additional physical interference at non-selected neighbors, such as interference with their reception of other transmissions.

\subsection{Graph and Hypergraph Characterizations of Network Capacity}

In this section, we give a graph-theoretic characterization of the maximum multicast rate of the network. We first present the definitions of a cut and a cutset in a hypergraph.

\begin{definition}[Cut and cutset in a hypergraph]\label{def: cut and cutset}
    A cut between the source $s$ and a destination $t$ of $H = (\mathcal{N}, \mathcal{E})$ is a partition of $\mathcal{N}$ into two subsets $\mathcal{N}_s$ and $\mathcal{N}_t$, denoted by $\{\mathcal{N}_s, \mathcal{N}_t\}$, such that $s \in \mathcal{N}_s$ and $t \in \mathcal{N}_t$. The associated cutset is the set of all hyperedges $e \in \mathcal{E}$ such that $\tail(e) \in \mathcal{N}_s$ and $\head(e) \cap \mathcal{N}_t \neq \emptyset$. The size of the cut is the sum of the capacities of all hyperedges in the cutset.
\end{definition}

With Definition \ref{def: cut and cutset},  let $C^{\min}_H(t, M)$ denote the minimum cut (mincut) from the source $s$ to a destination $t \in \mathcal{T}$, for a given resource allocation scheme $M$.
We now define \begin{equation}\label{eq: H's min cut}
    C^{\min}_H(t, M)= \underset{K \in \mathcal{C}_{H}^{st}}{\min}\left\{ \sum_{(i,J)\in K} |m_{(i,J)}|\right\},
\end{equation}
 where $\mathcal{C}^{st}_H$ is the set of all the cutsets between $s$ and $t$ in $H$. We further define
 \begin{equation}\label{eq: C(M)=minC(t,M)}
     C(M)=\min\limits_{t\in \mathcal{T}} C^{\min}_H(t,M).
 \end{equation}

Let
 \begin{equation}\label{eq: C=C(M)}
     C\triangleq\max_{M\in \mathcal{M}}C(M).
 \end{equation}
We will establish in Theorem~\ref{Them: C=C'}, the main result of this subsection, that $C$ is equal to the maximum multicast rate of the network, called the {\it network capacity}. In particular, $C(M)$ is the maximum multicast rate under scheme $M$, which will be referred to as the {\it throughput} of scheme $M$.

\begin{figure}
    \centering
    \includegraphics[width=0.6\linewidth]{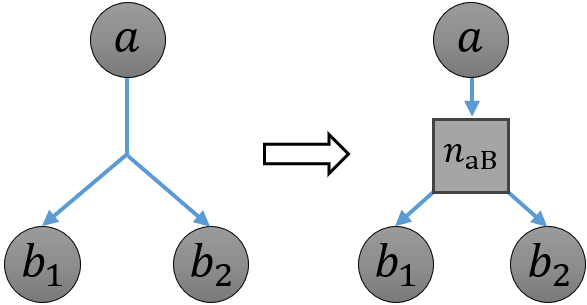}
    \caption{Transforming a hyperedge $(a,B)$ where $B=\{b_1,b_2\}$ in $H$ by the dummy node technique.}
    \label{fig: dummy node}
\end{figure}

We now discuss a characterization of the multicast rate of the network specified by the hypergraph $H=(\mathcal{N}_0, \mathcal{E}_H)$ through the dummy node technique introduced in \cite[Section~17]{yeung2008information}.
The dummy node technique is a method to represent the network by a graph instead of a hypergraph so that the associated network communication problem can be cast into the problem studied in the classical theory of network coding. In the dummy node technique, a hyperedge $(a,B)$ is transformed into a dummy node $n_{aB}$ and the edges $(a,n_{aB})$ and $(n_{aB},b_i)$ for all $b_i \in B$. The weights of these new edges are equal to the weight of the hyperedge $(a,B)$. Denote the graph obtained as such by $G_d=(\mathcal{N}_d, \mathcal{E}_d)$.   In Figure~\ref{fig: dummy node}, we illustrate the technique for $B=\{B_1,B_2\}$.

\begin{definition}[Cut and cutset in a graph]\label{def: cut and cutset in G}
    Let $G=(\mathcal{N},\mathcal{E})$ be a graph, where $\mathcal{N}$ is the set of nodes and $\mathcal{E}$ is the set of edges. Let $C_e$ denote the capacity of an edge $e\in \mathcal{E}$.
    A cut between the source $s$ and a destination $t$ of $G$ is a partition of $\mathcal{N}$ into two subsets $\mathcal{N}_s$ and $\mathcal{N}_t$, denoted by $\{\mathcal{N}_s, \mathcal{N}_t\}$, such that $s \in \mathcal{N}_s$ and $t \in \mathcal{N}_t$. The associated cutset is the set of all edges $e \in \mathcal{E}$ such that $\tail(e) \in \mathcal{N}_s$ and $\head(e) \in \mathcal{N}_t$, where $\tail(e)$ and $\head(e)$ denote the tail and the head of $e$, respectively. The size of the cut is the sum of the capacities of all edges in the cutset.
\end{definition}

With Definition~\ref{def: cut and cutset in G}, we let $C^{\min}_d(t, M)$ denote the mincut from the source $s$ to a destination $t \in \mathcal{T}$, for a given resource allocation scheme $M$ in graph $G_d$.
We now define
\begin{equation}\label{eq: G's min cut}
    C^{\min}_d(t, M)= \underset{\kappa \in \mathcal{C}_{d}^{st}}{\min}\left\{ \sum_{(i,j)\in \kappa} |m_{(i,j)}|\right\},
\end{equation}
where $\mathcal{C}^{st}_d$ is the set of all the cutsets between $s$ and $t$ in $G_d$, and the summation in the parentheses is the size of a cutset $\kappa$.
We also define
\begin{equation}\label{eq: C'(M)}
    C'(M)=\min\limits_{t \in \mathcal{T}}C^{\min}_d(t,M).
\end{equation}
According to the discussion in \cite[Section~17]{yeung2008information}, the maximum multicast rate of the network, namely the
network capacity, is given by
\begin{equation}\label{eq: C'=C'(M)}
    C'\triangleq\max\limits_{M\in \mathcal{M}}C'(M).
\end{equation}

Although $C'$ completely characterizes the network capacity, it is in terms of the graph $G_d$, which is a derivative of the hypergraph $H$. Besides, $G_d$ can be very complicated even for a moderate network size.
The next theorem, which establishes that $C'$ is exactly equal to $C$ (cf.\,\eqref{eq: C=C(M)}), gives a succinct characterization of the network capacity directly in terms of $H$.
This fundamental theorem will be invoked repeatedly in the rest of the paper.

\begin{theorem}\label{Them: C=C'}
    $C'=C.$
\end{theorem}

\begin{proof}
See Appendix~\ref{Appendix: Proof of C=C'}.
\end{proof}

Theorem~\ref{Them: C=C'} establishes that the size of the minimum cut in $G_d$ is equal to the size of the minimum cut in the hypergraph $H$.
By virtue of this theorem, in the rest of the paper, we can discuss the network capacity in terms of $H$ without going through $G_d$.

The information-theoretic problem is to characterize the network capacity by obtaining lower and upper bounds on the network capacity and the conditions for these bounds to be tight. Toward this end, we first prove a fundamental upper bound on the network capacity under the one-hop interference model.

\begin{theorem}
\label{them: C<=1}
    The network capacity $C$ is at most 1 under the one-hop interference model.
\end{theorem}

\begin{proof}
    In the one-hop interference model, if there exist edges $(a_1,B_1)$, $(a_2,B_2) \in \mathcal{E}_H$ such that $(\{a_1\}\cup B_1)\cap (\{a_2\}\cup B_2) \neq \emptyset$, then $m_{a_1B_1} \cap m_{a_2B_2} = \emptyset$, i.e., if two edges ``share" a common node, the resource assigned to these two edges should be non-overlapping.

    Consider the output edges of the source $s$, i.e., hyperedges in $\mathcal{E}_H$ of the form $(s,J)$. As all the output edges share the same node $s$, the resource assigned to these edges cannot overlap. Additionally, as the resource pool is the interval $[0,1]$, the total resource size is 1. Then we have
    \begin{eqnarray*}
        C^{\min}_H(t, M)&=&\underset{K \in \mathcal{C}_{H}^{st}}{\min}\left\{ \sum_{(i,J)\in K} |m_{(i,J)}|\right\}\\
        &\stackrel{\rm i)}\leq& \sum_{(s,J)\in K^*} |m_{(s,J)}|\\
        &\stackrel{\rm ii)}\leq& 1,
    \end{eqnarray*}

\noindent where in $\rm i)$, $K^*$ is the cutset with partition $\{\{s\}, \mathcal{N}_0\setminus \{s\}\}$, and $\rm ii)$ is justified because $(i,J)\in K^*$ are all non-overlapping and the total resource size is 1.
\end{proof}

\subsection{Equivalent Linear Programming Formulation}\label{subsec:matching-lp}

The capacity characterization also admits a finite linear-programming formulation over feasible simultaneous transmissions. Let \(\mathcal F_H\) denote the set of all matchings of \(H\), including the empty matching, where a matching is a set of hyperedges no two of which are incident to a common node. Let \(\omega_\sigma\) be the fraction of the resource assigned to matching \(\sigma\). This is the time-sharing formulation over simultaneously schedulable transmissions, with each broadcast hyperedge treated as one transmission. Restricting the allowed transmissions to hyperedges with singleton head sets gives the corresponding unicast edge-matching formulation. By Theorem~\ref{Them: C=C'}, the network capacity \(C\) is the optimal value of
\begin{equation}\label{eq:matching-lp}
\begin{aligned}
\text{maximize}\quad
& R\\
\text{subject to}\quad
& \sum_{\sigma\in\mathcal F_H}\omega_\sigma=1,\\
& C_e=\sum_{\substack{\sigma\in\mathcal F_H\\e\in\sigma}}\omega_\sigma,
&& e\in\mathcal E_H,\\
& R\le \sum_{e\in K}C_e,
&& K\in\mathcal C_H^{st},\quad t\in\mathcal T,\\
& \omega_\sigma\ge0,
&& \sigma\in\mathcal F_H,\\
& R\ge0.
\end{aligned}
\end{equation}

To establish equivalence with the resource allocations in Section II.B, consider any feasible allocation \(M\). At each resource point \(x\in[0,1]\), the active hyperedges form a matching. Define
\[
\omega_\sigma
=
\left|
\left\{
x\in[0,1]:
\{e\in\mathcal E_H:x\in m_e\}=\sigma
\right\}
\right|.
\]
These weights sum to one and induce the same hyperedge capacities as \(M\). Conversely, given feasible matching weights, choose pairwise disjoint half-open intervals \(I_\sigma\subseteq[0,1)\) of lengths \(\omega_\sigma\), and set
\[
m_e=\bigcup_{\substack{\sigma\in\mathcal F_H\\e\in\sigma}}I_\sigma.
\]
This allocation satisfies the one-hop interference constraint and realizes the capacities \(C_e\). Thus, the two representations yield the same feasible hyperedge capacities and cut values.

\subsection{Edge-Based Representation}\label{subsec:edge-based-representation}
For ease of discussion, we introduce an edge-based representation for resource allocation on a hypergraph.
Consider a resource allocation scheme $M$ on a hypergraph $H=(\mathcal{N}, \mathcal{E}_H)$, which is derived from graph $G=(\mathcal{N},\mathcal{E})$.
For each edge \((u,v) \in \mathcal{E}\) such that \(v \in V'\) for some hyperedge \((u,V') \in \mathcal{E}_H\), define
\begin{equation}\label{eq:bar_m_definition}
\bar{m}_{(u,v)}
=
\bigcup_{\substack{(u,V') \in \mathcal{E}_H:\\ v \in V'}} m_{(u,V')}.
\end{equation}
Thus, \(\bar{m}_{(u,v)}\) collects all the resources assigned to the hyperedges outgoing from \(u\) whose head sets contain \(v\). We call \[\{\bar{m}_{(u,v)}:(u,v)\in \mathcal{E}\}\] the edge-based representation of $M$.

\begin{figure}
    \centering
    \includegraphics[width=0.9\linewidth]{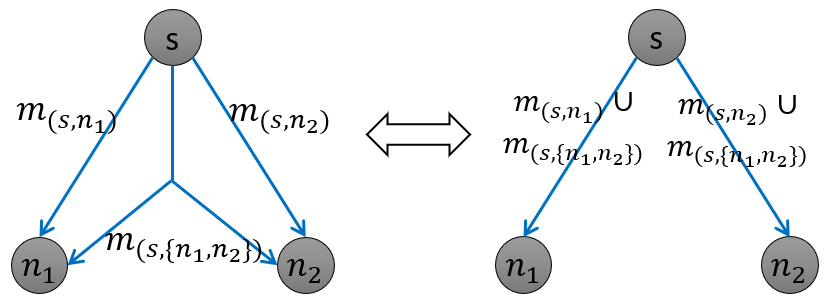}
    \caption{Equivalence between hyperedge representation and edge-based representation.}
    \label{fig: Equivalence between hyperedge and edge}
\end{figure}

 For example, as illustrated in Figure~\ref{fig: Equivalence between hyperedge and edge}, if the outgoing hyperedges from \(s\) are \((s,\{n_1\})\), \((s,\{n_2\})\), and \((s,\{n_1,n_2\})\), then
\[
m_{(s,\{n_1\})}
=
\bar{m}_{(s,n_1)} \setminus \bar{m}_{(s,n_2)},
\quad
m_{(s,\{n_2\})}
=
\bar{m}_{(s,n_2)} \setminus \bar{m}_{(s,n_1)},
\]
and
\[
m_{(s,\{n_1,n_2\})}
=
\bar{m}_{(s,n_1)} \cap \bar{m}_{(s,n_2)}.
\]

In general, assume that for a fixed node \(u\), the induced edge resources
\(\{\bar m_{(u,v)}:v\in\mathcal V_u\}\) are specified for a set
\(\mathcal V_u\subseteq\{v:(u,v)\in\mathcal E\}\). We can realize them by a
resource allocation on the hyperedges with tail \(u\) as follows. For each
nonempty subset \(B\subseteq \mathcal V_u\), define
\[
m_{(u,B)}
=
\left(\bigcap_{v\in B}\bar m_{(u,v)}\right)
\setminus
\left(\bigcup_{w\in \mathcal V_u\setminus B}\bar m_{(u,w)}\right).
\]
Then, for each \(v\in\mathcal V_u\), the induced edge resource is
\[
\bigcup_{B\ni v}m_{(u,B)}
=
\bar m_{(u,v)}.
\]
The sets \(m_{(u,B)}\) are pairwise disjoint for different \(B\), so
hyperedges with the same tail do not use overlapping resources.

The edge-based representation is introduced purely as a notational and bookkeeping convention. The underlying resource allocation remains to be defined on the hypergraph $H$, and all quantities such as cut sizes and network capacity are still interpreted and evaluated on the hypergraph. Note that under the one-hop interference model,
\begin{equation}
    \begin{aligned}
        |\bar{m}_{(u,v)}|&=\left| \bigcup_{\substack{(u,V') \in \mathcal{E}_H:\\ v \in V'}} m_{(u,V')} \right|\\
        &=\sum_{\substack{(u,V') \in \mathcal{E}_H:\\ v \in V'}}|m_{(u,V')}|,
    \end{aligned}
\end{equation}
 which denotes the aggregate capacity induced on \((u,v)\) by all hyperedges \((u,V')\) with \(v \in V'\).

\section{Structural Preliminaries on Paths and Intersections}\label{sec: Structural Preliminaries}

Theorem~\ref{Them: C=C'} allows us to characterize the network capacity directly on the hypergraph \(H\). For the structural analysis that follows, however, it is more convenient to describe the network structures in terms of directed paths in the underlying graph \(G_0\). In this section, we introduce path-based notions, including routing paths, multicast nodes, and intersection nodes, and establish several elementary properties that will be used in the subsequent capacity analysis.

 Let $G=(\mathcal{N},\mathcal{E})$ be an acyclic graph with a source $s$ and a destination set $\mathcal{T}$. Consider a sequence of nodes, $P=(n_1,\cdots,n_m)$, where $m \geq 2$, $n_1, \cdots, n_m \in \mathcal{N}$, and $(n_i,n_{i+1})\in \mathcal{E}$ for all $i=1,\cdots,m-1$. Denote the set of nodes and the set of edges on $P$ by $N(P)$ and $E(P)$ respectively. We call $P$ a directed path. In particular, a directed path that starts at the source $s$ and ends at a destination, i.e., $n_1=s$ and $n_m\in\mathcal{T}$, is called a {\em routing path}.

 For a routing path $P$ and $a,b \in N(P)$ with $a < b$,\footnote{Given the acyclic nature of the graph, for any two nodes $a$ and $b$ on the same path, we write $a < b$ to mean that node $a$ precedes node $b$ on the path.} the  subpath from node $a$ to $b$ on path $P$ is denoted by $P^{ab}$.
 For two directed paths \(P_1=(v_0,\ldots,v_r)\) and \(P_2=(w_0,\ldots,w_s)\) such that \(v_r=w_0\), we write
\[
(P_1,P_2):=(v_0,\ldots,v_r,w_1,\ldots,w_s)
\]
for their concatenation. More generally, if the destination of \(P_i\) is the initial node of \(P_{i+1}\) for all \(i=1,\ldots,k-1\), then \((P_1,\ldots,P_k)\) denotes the concatenation of these directed paths. In particular, if \(P^{ab}\) and \(Q^{bc}\) are subpaths with common endpoint \(b\), then \((P^{ab},Q^{bc})\) denotes the directed path obtained by concatenating them at \(b\).

All routing paths share a common node $s$ and some routing paths may share the same destination. To describe the relation between routing paths, we need to introduce some definitions.

For two different routing paths $P_1$ and $P_2$, we say that they are (internally node-) {\em disjoint} if \[ \bigl(N(P_1)\setminus(\{s\}\cup\mathcal T)\bigr) \cap \bigl(N(P_2)\setminus(\{s\}\cup\mathcal T)\bigr) =\emptyset . \] In the rest of the paper, we write $P_i \cap P_j = \emptyset$ to mean that two routing paths $P_i$ and $P_j$ are disjoint.

We distinguish between two situations when two paths are not disjoint. If the common nodes of two routing paths form a subpath that starts at the source $s$ and ends at a node that is neither the source nor a destination, we say that these two paths form a {\em multicast}, or simply these two paths are a multicast. Formally, for two routing paths $P_1=(n_1^1,\cdots,n_{k_1}^1)$ and $P_2=(n_1^2,\cdots,n_{k_2}^2)$, if there exists $1<l<\min(k_1,k_2)$ such that $n_i^1=n_i^2$  for all $i=1,2,\cdots,l$ and $n_i^1 \neq n_j^2$ for all $l<i<k_1$ and $l<j<k_2$, we say that $P_1$ and $P_2$ form a multicast. The common subpath $(n_1^1,\ldots,n_l^1)$ is called the {\em multicast prefix} of $P_1$ and $P_2$. When there is no ambiguity, it is also referred to as their {\em common prefix}.

For two routing paths $P_1=(n_1^1,\cdots,n_{k_1}^1)$ and $P_2=(n_1^2,\cdots,n_{k_2}^2)$, we say that they intersect at a node $n_c$ if $n_i^1=n_j^2=n_c$ and $n_{i-1}^1 \neq n_{j-1}^2$, where $1<i <k_1$ and $1<j<k_2$. In the remainder of the paper, we will simply say that $P_1$ and $P_2$ intersect or $P_1$ intersects with $P_2$.

\begin{definition}\label{def: multicast node and intersection node}
A node in a directed graph that is neither the source nor a destination is called a multicast node if its output degree is larger than one, and is called an intersection node if its input degree is larger than one.
\end{definition}

Note that a node can be both a multicast node and an intersection node. From this definition, if two paths form a multicast, then a multicast node exists on these two paths; and if two paths intersect at a node, then this node is an intersection node.

\begin{prop}\label{prop: intersection if not disjoint and multicast}
    If two distinct routing paths are neither disjoint nor a multicast, they must intersect at a node. Equivalently, if two distinct routing paths do not intersect at a node, they must be either disjoint or a multicast.
\end{prop}

\begin{proof}
See Appendix~\ref{app:proofs-propositions-1-2}.
\end{proof}

\begin{prop}\label{prop: Multicast have no intersection node}
    If two routing paths $P_1$ and $P_2$ are a multicast, then the subgraph formed by $P_1$ and $P_2$ contains no intersection node.
\end{prop}

In the remainder of the paper, when the subgraph formed by $P_1$ and $P_2$ contains no intersection node, we will simply say that there is no intersection node between $P_1$ and $P_2$.

\begin{proof}[Proof of Proposition~\ref{prop: Multicast have no intersection node}]
See Appendix~\ref{app:proofs-propositions-1-2}.
\end{proof}

\section{The Half-Rate Threshold}\label{sec: half-rate threshold}

\subsection{Pathwise \texorpdfstring{$1/2$}{1/2} Bound}

We first derive a general upper bound that applies to any path from the source to a destination.

\begin{prop}\label{prop: each path upper bound 1/2}
For any feasible resource allocation scheme \(M\) and any path \(P\) from a source to a destination that includes at least one intermediate node,
\[
f(P)=\min_{(u,v)\in E(P)}|\bar m_{(u,v)}|,
\]
called the rate of path \(P\),
is at most \(1/2\) under the one-hop interference model.
\end{prop}

\begin{proof}
Consider any intermediate node $v$ on the path $P$. Let
$e_{\rm in}=(u,v)$ and $e_{\rm out}=(v,w)$
denote the incoming edge and outgoing edge at node $v$ that are on path $P$, respectively.
By the definition of the edge-based representation, every hyperedge contributing to $\bar m_{(u,v)}$ is incident to $v$, and every hyperedge contributing to $\bar m_{(v,w)}$ is also incident to $v$. Hence, the one-hop interference model implies
\[
\bar m_{(u,v)}\cap \bar m_{(v,w)}=\emptyset.
\]
Since the total resource pool has size 1, we have
\[
|\bar m_{(u,v)}|+|\bar m_{(v,w)}|\le 1.
\]
It then follows from the definition of $f(P)$ that
\[
f(P)\le \min\{|\bar m_{(u,v)}|,|\bar m_{(v,w)}|\}\le \frac12.
\]
Therefore, the rate of any path with an intermediate node is at most $1/2$.

Now, we show that the rate $1/2$ is achievable.
Let the path be represented by the sequence of edges $e_1, e_2, \dots, e_k$. Under the one-hop interference model, an edge $e_i$ only interferes with edges that share its endpoints. We partition the total network resource into two equal, nonoverlapping resources, $m_1$ and $m_2$, each representing a rate of 1/2. Consider the resource allocation scheme that

\begin{itemize}
    \item allocates resource $m_1$ to all the odd-indexed edges $e_1, e_3, e_5, \dots$, i.e., $m_{e_i} = m_1$ for odd $i$;
    \item allocates resource $m_2$ to all the even-indexed edges $e_2, e_4, e_6, \dots$, i.e., $m_{e_i} = m_2$ for even $i$;
    \item allocates no resource to all other hyperedges.
\end{itemize}

\noindent This allocation is feasible because any two adjacent edges $e_i$ and $e_{i+1}$ always have indices of different parities, and thus are assigned disjoint resources, while edges with the same parity are non-incident.
Since only unicast hyperedges (see Footnote~1) on the path are assigned positive resource, the induced edge-based resource on each edge $e_i$ is exactly $m_{e_i}$.
Under this scheme, every edge on the path is assigned a resource of size $1/2$. The rate of the path is determined by the minimum of the rates of the edges along it, i.e.,
\[
f(P)=\min_{(u,v)\in E(P)}|\bar m_{(u,v)}|=\min(1/2,1/2,\dots)=1/2.
\]
This proves that the upper bound $1/2$ is achievable.
\end{proof}

\subsection{Network-Level Half-Rate Threshold}\label{subsec: necessary condition}

We next lift the pathwise bound to a network-level threshold. The direct-path case is exceptional, since a destination adjacent to the source can receive through a source hyperedge without using a relay. Hence, the nontrivial obstruction occurs when every routing path to a destination contains at least one relay node.

We first prove a simple lower bound that together with the
upper bound in Theorem~\ref{thm: bottleneck} will give an exact capacity statement.

\begin{lemma}\label{lem: half lower bound}
    If every destination in \(\mathcal{T}\) is reachable from \(s\) in \(G_0\), then
    the network capacity satisfies \(C\geq 1/2\).
\end{lemma}

\begin{proof}
    Choose a directed tree rooted at \(s\) that reaches every
    destination in \(\mathcal{T}\) as a subgraph. Such a tree exists because
    every destination is reachable from \(s\).

    Partition the resource pool into two disjoint resources \(m_1\) and
    \(m_2\), each of size \(1/2\). For every non-destination node \(u\) (where $u$ can be $s$)
    in the tree, let \(\operatorname{ch}(u)\) be the set of its
    children. If \(u\) is at even depth, assign \(m_1\) to the hyperedge
    \((u,\operatorname{ch}(u))\). If \(u\) is at odd depth, assign
    \(m_2\) to the hyperedge \((u,\operatorname{ch}(u))\). All other
    hyperedges are assigned zero resource.

    This allocation is feasible under the one-hop interference model.
    Indeed, consecutive transmissions on every root-destination path use
    disjoint resources, while transmissions at the same depth in the tree do not interfere with each other. Moreover, every cut separating \(s\)
    from a destination must contain at least one positive-resource
    hyperedge on the corresponding root-destination path, whose capacity
    is \(1/2\). Hence, every destination has a mincut of size at least \(1/2\), and
    therefore \(C\geq 1/2\).
\end{proof}

\begin{theorem}\label{thm: bottleneck}
    Let $t\in\mathcal{T}$. If there exists a node $v\in\mathcal{N}_0\setminus\{s,t\}$ whose removal disconnects $s$ from $t$ in $G_0$, then
    \[
        C^{\min}_H(t,M)\leq \frac{1}{2}
    \]
    for every resource allocation scheme $M\in\mathcal{M}$.
\end{theorem}

\begin{proof}
    Let $A\subseteq\mathcal{N}_0$ be the set of nodes reachable from $s$ by directed paths in $G_0$ that do not pass through $v$, including $s$ itself.
    Since $v$ separates $s$ from $t$, we have $s\in A$, $v\notin A$, and $t\notin A$.

    We first observe that for every edge $(a,b)\in\mathcal{E}_0$ with $a\in A$ and $b\notin A$, we must have $b=v$, which can be shown as follows.
    If $a\in A$, there exists a directed path from $s$ to $a$ in $G_0-v$.
    If additionally $b\neq v$, appending the edge $(a,b)$ yields a directed path from $s$ to $b$ in $G_0-v$, contradicting $b\notin A$.

    Now consider two cuts between $s$ and $t$ in the hypergraph~$H$:
    \begin{itemize}
        \item {\it Cut~1}: the partition $\{A,\;\mathcal{N}_0\setminus A\}$.
        By the observation above, all hyperedges in the associated cutset have the form $(a,B)\in\mathcal{E}_H$ with $a\in A$ and $v\in B$.
        \item {\it Cut~2}: the partition $\{A\cup\{v\},\;\mathcal{N}_0\setminus(A\cup\{v\})\}$.
        All hyperedges in the associated cutset have the form $(v,B)\in\mathcal{E}_H$ with $B\cap(\mathcal{N}_0\setminus(A\cup\{v\}))\neq\emptyset$.
    \end{itemize}
    Every hyperedge in the cutset of Cut~1 contains $v$ in its head set, and every hyperedge in the cutset of Cut~2 has $v$ as its tail.
    Hence, all hyperedges in both cutsets are incident to $v$, and by the one-hop interference model, their assigned resources are non-overlapping.
    Letting $S_1$ and $S_2$ denote the sizes of Cut~1 and Cut~2, respectively, we obtain $S_1+S_2\leq 1$, and therefore
    \[
        C^{\min}_H(t,M)\leq\min\{S_1,\,S_2\}\leq\frac{1}{2}.\qedhere
    \]
\end{proof}

Let $t$ be a destination reachable from $s$ with $(s,t)\notin\mathcal{E}_0$. By the vertex form of Menger's theorem for directed graphs, if there are no two internally node-disjoint paths from $s$ to $t$, then some $v\in\mathcal{N}_0\setminus\{s,t\}$ separates $s$ from $t$. Together with Theorem~\ref{thm: bottleneck} and Lemma~\ref{lem: half lower bound}, we obtain the following.

\begin{theorem}\label{thm: two paths necessary}
    Assume that every destination in \(\mathcal{T}\) is reachable from \(s\) in \(G_0\).
    If there exists a destination \(t\in\mathcal{T}\) such that every routing path from \(s\) to \(t\) has length at least two and there do not exist two disjoint routing paths from \(s\) to \(t\), then \(C=1/2\).
\end{theorem}

\begin{remark}\label{rem: single path half capacity}
    Theorem~\ref{thm: two paths necessary} implies that for every destination not directly connected to \(s\), two disjoint routing paths from \(s\) to that destination are necessary for the network capacity to exceed~$1/2$.
\end{remark}

\section{Disjoint Routing Paths and Parity Effects}\label{sec: capacity of non-intersect network}

With these structural notions introduced in Section~\ref{sec: Structural Preliminaries} in place, we first analyze routing structures in which the  routing paths are disjoint. This setting isolates the effect of one-hop interference along routing paths and highlights the role of path-length parity, without the additional complications caused by path intersections. In this section, we determine the exact capacity for two basic disjoint-path cases: the full-rate case, where the two routing paths to each destination contain a direct path or have the same parity, and the opposite-parity case, where the two paths to at least one destination have lengths at least two and opposite parity.

\subsection{Full-Rate Conditions for Disjoint Routing Paths}
In the rest of the paper, we will repeatedly consider whether the lengths of two paths have the same parity. For simplicity, we will refer to the parity of the length of a path as the parity of the path.

\begin{theorem}\label{thm: rate 1 achievable multiple destinations}
Assume that in \(G_0\) there exist two routing paths from $s$ to each destination $t\in \mathcal{T}$, and that all these routing paths are disjoint.
Then \(C=1\) if for each destination $t\in \mathcal{T}$, the two routing paths connecting $s$ to $t$ satisfy one of the following conditions:
\begin{itemize}
    \item[i)] at least one of the two paths has length $1$, or
    \item[ii)] both routing paths have the same parity.
\end{itemize}
\end{theorem}

\begin{proof}
For each destination \(t \in \mathcal{T}\), let
\(\mathcal{P}_t=\{P_t,\bar P_t\}\) denote the two routing paths from
\(s\) to \(t\). Let
\[
\mathcal T_1
:=
\{t\in\mathcal T:\text{ at least one path in }\mathcal P_t
\text{ has length }1\}
\]
and
\[
\mathcal T_2:=\mathcal T\setminus \mathcal T_1.
\]
For each \(t\in\mathcal T_1\), we use the length-one path from \(s\)
to \(t\). For each \(t\in\mathcal T_2\), both paths in
\(\mathcal P_t\) have length at least \(2\), and by assumption they
have the same parity.

If \(\mathcal T_2=\emptyset\), then every destination has a direct
edge from \(s\). In this case, allocating the entire resource \([0,1]\)
to the multicast hyperedge \((s,\mathcal T)\) achieves rate \(1\) for
all destinations. Hence, in the rest of the proof, assume that
\(\mathcal T_2\neq\emptyset\).

Partition the total network resource into two equal, nonoverlapping
resources, denoted by \(m_1\) and \(m_2\), each corresponding to a rate
of \(1/2\). For each \(t\in\mathcal T_2\), let \(n_t^1\) and
\(\bar n_t^1\) denote the first intermediate nodes along \(P_t\) and
\(\bar P_t\), respectively.

At the source \(s\), allocate resource \(m_1\) to the multicast
hyperedge
\[
\left(s,\mathcal T_1\cup \bigcup_{t\in\mathcal T_2}\{n_t^1\}\right)
\]
and allocate resource \(m_2\) to the multicast hyperedge
\[
\left(s,\mathcal T_1\cup \bigcup_{t\in\mathcal T_2}\{\bar n_t^1\}\right).
\]
These two hyperedges are assigned disjoint resources, so the one-hop
interference constraint at \(s\) is satisfied.

For every \(t\in\mathcal T_1\), both the above hyperedges contain
\(t\) in their head sets. Therefore, the induced resource on the direct
edge from \(s\) to \(t\) is \(m_1\cup m_2=[0,1]\), and hence destination
\(t\) receives rate \(1\).

Now consider a destination \(t\in\mathcal T_2\). The first edge of
\(P_t\) receives resource \(m_1\), while the first edge of \(\bar P_t\)
receives resource \(m_2\). Index the edges along \(P_t\) as
\(e_{t,1},e_{t,2},\ldots\), and index the edges along \(\bar P_t\) as
\(\bar e_{t,1},\bar e_{t,2},\ldots\), where \(i=1\) corresponds to the
edge outgoing from \(s\). Since all the routing paths in the network are disjoint, the paths corresponding to different destinations do not share any
edges or intermediate nodes. We then allocate resources to the remaining
edges as follows:
\begin{itemize}
    \item for path \(P_t\), allocate resource \(m_1\) to the
    odd-indexed edges \(e_{t,3},e_{t,5},\ldots\), and allocate resource
    \(m_2\) to the even-indexed edges \(e_{t,2},e_{t,4},\ldots\);
    \item for path \(\bar P_t\), allocate resource \(m_2\) to the
    odd-indexed edges \(\bar e_{t,3},\bar e_{t,5},\ldots\), and allocate
    resource \(m_1\) to the even-indexed edges
    \(\bar e_{t,2},\bar e_{t,4},\ldots\).
\end{itemize}
All these non-source transmissions are implemented by the corresponding
unicast hyperedges. All unspecified hyperedges are assigned zero
resource.

Under this scheme, adjacent edges on any path are assigned disjoint
resources, so the one-hop interference constraint is satisfied along
each path. Moreover, since the two paths in \(\mathcal P_t\) have the
same parity, the indices of their last edges, which terminate at \(t\),
have the same parity. Since \(P_t\) and \(\bar P_t\) start with different
resources, their last edges are also assigned different resources.
Thus, the one-hop interference constraint is also satisfied at
destination \(t\).

Therefore, for each \(t\in\mathcal T_2\), one path delivers rate
\(1/2\) and the other path delivers rate \(1/2\), so the total rate
received by \(t\) is
\[
\frac12+\frac12=1.
\]
Together with the previous argument for destinations in \(\mathcal T_1\),
we conclude that rate \(1\) is achievable simultaneously for all
destinations in \(\mathcal T\). It then follows from Theorem~\ref{them: C<=1} that \(C=1\).
\end{proof}

Theorem~\ref{thm: rate 1 achievable multiple destinations} applies to a network with any number of destinations when all the routing paths are disjoint, in particular two destinations. For this special case, the result can be further enhanced.

\begin{theorem}
\label{thm:rate-1-two-dest-intersection-free}
Assume that $G_0$ has two destinations and that there exist two disjoint routing paths
from \(s\) to each destination, and that the subgraph formed
by these four routing paths contains no intersection node. Then
\(C=1\) if for each destination, the two
routing paths connecting \(s\) to that destination satisfy one
of the following conditions:
\begin{enumerate}
\item at least one of the two paths has length \(1\), or
\item both routing paths have the same parity.
\end{enumerate}
\end{theorem}

\begin{remark}
    In contrast to Theorem~\ref{thm: rate 1 achievable multiple destinations},
    Theorem~\ref{thm:rate-1-two-dest-intersection-free} considers that the routing paths are intersection-free instead of totally disjoint, which is more general. However, Theorem~\ref{thm:rate-1-two-dest-intersection-free} cannot be generalized to \(|\mathcal{T}|\ge 3\), because multicast prefixes may create conflicting resource assignments when there are more than two destinations.
\end{remark}

\begin{proof}[Proof of Theorem~\ref{thm:rate-1-two-dest-intersection-free}]
Consider a subgraph as prescribed by the theorem.
Let \(\mathcal{T}=\{X,Y\}\). Define \(\mathcal{T}_1\) as the set of destinations
for which at least one of the two routing paths has length \(1\), and let
\(\mathcal{T}_2=\mathcal{T}\setminus \mathcal{T}_1\). For destinations in \(\mathcal{T}_1\), we use the
length-one path as in the proof of
Theorem~\ref{thm: rate 1 achievable multiple destinations} to achieve a rate of 1.
Thus it remains to consider the paths for the destinations in \(\mathcal{T}_2\).

 If \(|\mathcal{T}_2|\le 1\), then for at most one destination,
the two routing paths under consideration both have length at
least two. Note that for each destination in \(\mathcal{T}_1\), we use a
length-one path from the source, and no other routing path to that
destination is used in the construction. Hence, the alternating resource allocation in the proof of
Theorem~\ref{thm: rate 1 achievable multiple destinations}
can be applied directly, because no common prefix
between routing paths to different destinations can create a
conflict in the allocation.

Next, consider \(|\mathcal{T}_2|= 2\), i.e., \(\mathcal{T}_2=\{X,Y\}\). Let
\(P_X\) and \(\bar P_X\) be the two  paths to \(X\).
By Proposition~\ref{prop: intersection if not disjoint and multicast}, and given that $P_X$ and $\bar P_X$ are disjoint, each path to \(Y\) can form a multicast with at most one of them. Similarly, since
the two  paths to \(Y\) are disjoint, they cannot both
form a multicast with the same one of \(P_X\) and \(\bar P_X\).
Hence, without loss of generality, we may denote the two routing paths to $Y$ by \(P_Y\) and \(\bar P_Y\) such that any multicast between paths to different destinations can occur only between \(P_X\) and \(P_Y\), or between \(\bar P_X\) and \(\bar P_Y\).

Now apply the resource allocation in the proof of
Theorem~\ref{thm: rate 1 achievable multiple destinations}:
paths of the form \(P_t\) and $\bar{P}_t$ are assigned the resources \(m_1\) and \(m_2\) to their first edges, respectively, with the resources alternating
along each path. Therefore the
allocation is well-defined on their common prefix.
Note that at a multicast node, the two outgoing edges are assigned the same resource, which can be realized by the corresponding multicast hyperedge.
Finally, for each destination in \(\mathcal{T}_2\), the two paths
start with different resources and have the same parity, so their
last edges are assigned different resources. Hence, the one-hop interference constraint is satisfied. Thus each destination in
\(\mathcal{T}_2\) can receive at rate \(1\), while each destination in \(\mathcal{T}_1\) can receive at
rate \(1\) through its direct edges as in
Theorem~\ref{thm: rate 1 achievable multiple destinations}.
Together with Theorem~\ref{them: C<=1}, we conclude that \(C=1\).
The theorem is proved.
\end{proof}

\subsection{Exact Capacity with Two Opposite-Parity Routing Paths}

Theorem~\ref{them: C<=1} gives the general upper bound \(C\le 1\), while Theorem~\ref{thm: rate 1 achievable multiple destinations} identifies a sufficient condition for achieving this bound in the disjoint-routing-path regime. When the two disjoint routing paths to a destination both have length at least two but have opposite parity, this full-rate condition no longer applies. In this subsection, we determine the exact capacity of the topology formed by two such paths from \(s\) to a destination~\(t\).

Consider $G_0=(\mathcal{N}_0, \mathcal{E}_0)$ with a source $s$ and a single destination $t$ which consists of a pair of disjoint routing paths $(P_1, P_2)$, i.e., $\mathcal{N}_0=N(P_1)\cup N(P_2)$ and $\mathcal{E}_0=E(P_1)\cup E(P_2)$. Let $L_1 = |E(P_1)|$ and $L_2 = |E(P_2)|$ be the lengths of $P_1$ and $P_2$, respectively. Assume $L_1, L_2 \geq 2$. Let $s, a_1$, and $b_1$ be the source, the first intermediate node of $P_1$, and the first intermediate node of $P_2$, respectively. Let $H=(\mathcal{N}, \mathcal{E}_H)$ be the hypergraph derived from $G_0$. Specifically, $\mathcal{E}_H=\{(s,\{a_1,b_1\})\}\cup \mathcal{E}_0$. We continue to assume the one-hop interference model.

\begin{lemma}
\label{lem:odd_cycle}
If \(L_1, L_2 \ge 2\) and have opposite parity, then for any feasible resource allocation scheme \(M\),
\[
\sum_{e\in \mathcal{E}_H} |m_e| \le \frac{L_1+L_2-1}{2}.
\]
\end{lemma}

\begin{proof}

Let \(n:=|\mathcal E|=L_1+L_2\). Since \(L_1\) and \(L_2\)
have opposite parity, \(n\) is odd, and $n\ge 5$. The undirected cycle formed by
traversing \(P_1\) in the forward direction and \(P_2\) in the
reverse direction is an odd cycle of length \(n\) over the edges in
\(\mathcal E\).

For each \(x\in[0,1]\), let
\begin{equation*}
\Gamma(x):=\{e\in\mathcal E_H:x\in m_e\}.
\end{equation*}
Thus, \(\Gamma(x)\) is the set of hyperedges whose assigned resource
contains \(x\). Since \(M\) is feasible under the one-hop interference
model, no two distinct hyperedges in \(\Gamma(x)\) can share a node.

We now bound \(|\Gamma(x)|\). If
\((s,\{a_1,b_1\})\notin\Gamma(x)\), then
\(\Gamma(x)\subseteq\mathcal E\). Hence, \(\Gamma(x)\) is a set of
non-incident edges on an odd cycle of length \(n\), and
therefore
\begin{equation*}
|\Gamma(x)|\le \frac{n-1}{2}.
\end{equation*}

If \((s,\{a_1,b_1\})\in\Gamma(x)\), then the first and second edges
on \(P_1\) and \(P_2\) cannot belong to \(\Gamma(x)\), since each
of these four edges shares a node with \((s,\{a_1,b_1\})\). Removing
these four edges from the odd cycle leaves an undirected path with
\(n-4\) edges. Since \(n\) is odd, any set of non-incident
edges on this path has size at most \((n-3)/2\). Hence,
\begin{equation*}
|\Gamma(x)|\le 1+\frac{n-3}{2}=\frac{n-1}{2}.
\end{equation*}

Thus, for every \(x\in[0,1]\),
\begin{equation*}
|\Gamma(x)|\le \frac{n-1}{2}.
\end{equation*}

Now, for a measurable set \(m_e\subseteq[0,1]\), let \(\mathbf 1_{m_e}\) denote
its indicator function. Since \(|m_e|\) denotes the size of
\(m_e\), we have \(|m_e|=\int_0^1 \mathbf 1_{m_e}(x)\,dx\). Then
\begin{align*}
\sum_{e\in\mathcal E_H}|m_e|
&=
\sum_{e\in\mathcal E_H}\int_0^1 \mathbf 1_{m_e}(x)\,dx \\
&=
\int_0^1 \sum_{e\in\mathcal E_H}\mathbf 1_{m_e}(x)\,dx \\
&=
\int_0^1 |\Gamma(x)|\,dx \\
&\le
\int_0^1 \frac{n-1}{2}\,dx \\
&=
\frac{n-1}{2}
=
\frac{L_1+L_2-1}{2}.
\end{align*}
This proves the lemma.
\end{proof}

\begin{theorem}
\label{thm:sum_rate_bound}
If $L_1, L_2\geq 2$ and have opposite parity, then \[C=1 - \frac{1}{2\max\{L_1,L_2\}}.\]
\end{theorem}

\begin{proof}
We prove the theorem by showing that for every feasible resource allocation scheme \(M\),
\[
C(M)\le 1-\frac{1}{2\max\{L_1,L_2\}},
\]
and then constructing a specific scheme for which equality holds. This proves that
\[C=1 - \frac{1}{2\max\{L_1,L_2\}}.\]
Without loss of generality, assume \(L_2 \ge L_1\).

\vspace{1mm}
\noindent \textbf{1. Upper Bound.} Fix a feasible resource allocation scheme \(M\). Define
\begin{align*}
f_1:=\min\Biggl\{
&\min_{e\in E(P_1)\setminus\{(s,a_1)\}} |m_e|,\,
|m_{(s,a_1)}|+|m_{(s,\{a_1,b_1\})}|
\Biggr\},
\end{align*}
and
\begin{align*}
f_2:=\min\Biggl\{
&\min_{e\in E(P_2)\setminus\{(s,b_1)\}} |m_e|,\,
|m_{(s,b_1)}|+|m_{(s,\{a_1,b_1\})}|
\Biggr\}.
\end{align*}
Summing the capacities of the edges on each path excluding the first edge, we obtain
\begin{equation*}
\sum_{e\in E(P_1)\setminus\{(s,a_1)\}} |m_e|
\ge (L_1-1)f_1
\end{equation*}
and
\begin{equation*}
\sum_{e\in E(P_2)\setminus\{(s,b_1)\}} |m_e|
\ge (L_2-1)f_2.
\end{equation*}
Let
\begin{equation*}
S_{\mathrm{out}}
:=|m_{(s,a_1)}|+|m_{(s,b_1)}|+|m_{(s,\{a_1,b_1\})}|.
\end{equation*}
By Lemma~\ref{lem:odd_cycle},
\begin{equation}
S_{\mathrm{out}}+(L_1-1)f_1+(L_2-1)f_2
\le \frac{L_1+L_2-1}{2}.
\label{eq:opp-parity-main}
\end{equation}

For any node \(v\in \mathcal{N}\setminus\{s,t\}\), let \(C_{\mathrm{in}}(v)\) and \(C_{\mathrm{out}}(v)\) denote the total capacities of the incoming and outgoing hyperedges incident to \(v\), respectively. Under the one-hop interference model,
\begin{equation*}
C_{\mathrm{in}}(v)+C_{\mathrm{out}}(v)\le 1.
\end{equation*}
It follows from the definition of \(f_i\) that for every intermediate node \(v\) on \(P_i\),
\begin{equation*}
f_i\le \min\{C_{\mathrm{in}}(v),C_{\mathrm{out}}(v)\}.
\end{equation*}
Therefore,
\begin{equation*}
f_i\le \frac12,\qquad i=1,2.
\end{equation*}

The network throughput under \(M\) is bounded by
\begin{equation*}
C(M)\le \min\{S_{\mathrm{out}},f_1+f_2\}.
\end{equation*}
Indeed, the source cut has size \(S_{\mathrm{out}}\). On the other hand, for each branch \(P_i\), the definition of \(f_i\) gives a channel set of total capacity at most \(f_i\) that blocks that branch. Taking the union of the two branch-blocking channel sets disconnects \(t\) from \(s\), and its total capacity is at most \(f_1+f_2\).

We distinguish two cases.

\medskip
\noindent\textbf{Case 1:} \(f_1+f_2<S_{\mathrm{out}}\). In this case, \(C(M)\le f_1+f_2\). Substituting \(S_{\mathrm{out}}>f_1+f_2\) into \eqref{eq:opp-parity-main}, we obtain
\begin{equation*}
L_1f_1+L_2f_2<\frac{L_1+L_2-1}{2}.
\end{equation*}
To maximize \(f_1+f_2\) subject to this constraint and \(f_i\le 1/2\), shift rate from the longer path to the shorter path. Since \(L_2\ge L_1\), the maximum is obtained when \(f_1=1/2\). Hence,
\begin{equation*}
\frac{L_1}{2}+L_2f_2<\frac{L_1+L_2-1}{2},
\end{equation*}
which gives
\begin{equation*}
f_2<\frac12-\frac{1}{2L_2}.
\end{equation*}
Therefore,
\begin{equation*}
C(M)\le f_1+f_2
<1-\frac{1}{2L_2}
=1-\frac{1}{2\max\{L_1,L_2\}}.
\end{equation*}

\medskip
\noindent\textbf{Case 2:} \(f_1+f_2\ge S_{\mathrm{out}}\). In this case, \(C(M)\le S_{\mathrm{out}}\). Let
\begin{equation*}
L:=\frac{L_1+L_2-1}{2}.
\end{equation*}
Consider the optimization problem
\begin{align*}
\max\quad & S_{\mathrm{out}}\\
\text{s.t.}\quad
& S_{\mathrm{out}}+(L_1-1)f_1+(L_2-1)f_2\le L,\\
& S_{\mathrm{out}}\le f_1+f_2,\\
& 0\le f_i\le \frac12,\qquad i=1,2.
\end{align*}
We claim that at the optimum both inequalities are tight:
\begin{equation*}
S_{\mathrm{out}}=f_1+f_2,\qquad L_1f_1+L_2f_2=L.
\end{equation*}
The details are given in Appendix~\ref{Appendix: Proof of the tightness of constraints}.

Now maximize \(f_1+f_2\) subject to \(L_1f_1+L_2f_2=L\) and \(0\le f_i\le 1/2\). Since \(L_2\ge L_1\), the maximum is obtained when \(f_1=1/2\). Thus,
\begin{equation*}
\frac{L_1}{2}+L_2f_2=\frac{L_1+L_2-1}{2},
\end{equation*}
and hence
\begin{equation*}
f_2=\frac12-\frac{1}{2L_2}.
\end{equation*}
Therefore,
\begin{equation*}
C(M)\le S_{\mathrm{out}}
=f_1+f_2
=1-\frac{1}{2L_2}
=1-\frac{1}{2\max\{L_1,L_2\}}.
\end{equation*}

Combining the two cases, we have
\begin{equation*}
C(M)\le 1-\frac{1}{2\max\{L_1,L_2\}}.
\end{equation*}

\textbf{2. Lower Bound.}
We construct a feasible solution of \eqref{eq:matching-lp} using alternating matchings of the undirected odd cycle formed by the two paths. The construction gives every edge on the shorter path resource size \(1/2\) and every edge on the longer path resource size \(1/2-1/(2L_2)\), attaining the upper bound.
Let \(n=L_1+L_2\).
Enumerate the edges in \(E(P_1)\cup E(P_2)\) in a circular order
as \(e_1,\ldots,e_n\), where \(e_1,\ldots,e_{L_1}\) are the edges
of \(P_1\) and \(e_{L_1+1},\ldots,e_n\) are the edges of \(P_2\), i.e.,
\begin{equation*}
\tail(e_1)=\tail(e_n)=s,
\qquad
\head(e_{L_1})=\head(e_{L_1+1})=t,
\end{equation*}
\begin{equation*}
\head(e_i)=\tail(e_{i+1}),\quad i=1,\ldots,L_1-1,
\end{equation*}
and
\begin{equation*}
\tail(e_i)=\head(e_{i+1}),\quad i=L_1+1,\ldots,n-1.
\end{equation*}

Partition the resource pool \([0,1]\) into \(2L_2\)
disjoint resource blocks
\begin{equation*}
\Delta_r^{(0)},\Delta_r^{(1)},\qquad r=L_1+1,\ldots,n,
\end{equation*}
each of size \(1/(2L_2)\).

For each \(r\in\{L_1+1,\ldots,n\}\), define two alternating
edge sets
\begin{align*}
\mathcal A_r^{(0)}
&:=\{e_{r+1},e_{r+3},\ldots,e_{r+n-2}\},\\
\mathcal A_r^{(1)}
&:=\{e_{r+2},e_{r+4},\ldots,e_{r+n-1}\},
\end{align*}
where the indices are taken modulo \(n\). Since the edges in each
\(\mathcal A_r^{(q)}\) alternate on an odd cycle, they are
non-incident. Moreover,
\begin{equation*}
\mathcal A_r^{(0)}\cup \mathcal A_r^{(1)}
=
(E(P_1)\cup E(P_2))\setminus\{e_r\}.
\end{equation*}

We now define the resource allocation. For each \(r=L_1+1,\ldots,n\)
and each \(q\in\{0,1\}\), assign the whole resource block
\(\Delta_r^{(q)}\) to every edge in \(\mathcal A_r^{(q)}\). Equivalently,
an edge \(e\in E(P_1)\cup E(P_2)\) receives the block
\(\Delta_r^{(q)}\) if and only if \(e\in\mathcal A_r^{(q)}\).
The hyperedge \((s,\{a_1,b_1\})\) and all other hyperedges not
corresponding to edges in \(E(P_1)\cup E(P_2)\) are assigned zero
resource.

This allocation is feasible under the one-hop interference model.
Indeed, each resource block \(\Delta_r^{(q)}\) is assigned only to non-incident edges, while different resource blocks are
disjoint.

We next compute the capacity of each edge. If \(e_k\in E(P_1)\),
i.e., \(1\le k\le L_1\), then \(e_k\) is never the excluded edge
\(e_r\), since \(r>L_1\). For each \(r=L_1+1,\ldots,n\), the edge
\(e_k\) belongs to exactly one of \(\mathcal A_r^{(0)}\) and
\(\mathcal A_r^{(1)}\). Hence,
\begin{equation*}
|m_{e_k}|
=
\sum_{r=L_1+1}^{n}\frac{1}{2L_2}
=
\frac12.
\end{equation*}

If \(e_k\in E(P_2)\), i.e., \(L_1+1\le k\le n\), then \(e_k\)
is excluded exactly once, namely when \(r=k\). For every other
value of \(r\), it belongs to exactly one of \(\mathcal A_r^{(0)}\)
and \(\mathcal A_r^{(1)}\). Therefore,
\begin{equation*}
|m_{e_k}|
=
\sum_{\substack{r=L_1+1\\ r\ne k}}^{n}\frac{1}{2L_2}
=
\frac12-\frac{1}{2L_2}.
\end{equation*}

Thus every edge on \(P_1\) has capacity \(1/2\), and every edge on
\(P_2\) has capacity \(1/2-1/(2L_2)\).
\end{proof}

\begin{corollary}\label{cor:opposite-parity-two-path-five-six}
If \(L_1,L_2\ge 2\) and have opposite parity, then
\[
    C\ge \frac{5}{6}.
\]
\end{corollary}

\begin{proof}
Since \(L_1,L_2\ge 2\) and the two paths have opposite parity, \(\max\{L_1,L_2\}\ge 3\). By Theorem~\ref{thm:sum_rate_bound},
\[
    C
    =
    1-\frac{1}{2\max\{L_1,L_2\}}
    \ge
    1-\frac{1}{2\cdot 3}
    =
    \frac{5}{6}.
\]
\end{proof}

We next extend the single-destination opposite-parity capacity result in Theorem~\ref{thm:sum_rate_bound} to the multi-destination case in which the selected routing paths are disjoint.

\begin{corollary}\label{cor:multi-dest-opposite-parity-capacity}
Let $G_0$ be the graph formed by two disjoint routing paths for each destination, and assume that all these paths are disjoint. For each \(t\in\mathcal T\), let \(L_t\) and \(\bar L_t\) be the lengths of the two routing paths to \(t\). Let \(\mathcal T'\subseteq\mathcal T\) be the set of destinations whose two routing paths have opposite parity and lengths at least two. Then
\[
C=
\begin{cases}
1-\dfrac{1}{2\underset{t\in\mathcal T'}{\min}\max\{L_t,\bar L_t\}}, & \mathcal T'\neq\emptyset,\\[1mm]
1, & \mathcal T'=\emptyset.
\end{cases}
\]
\end{corollary}

\begin{proof}
First, consider the case \(\mathcal T'\neq\emptyset\). Fix a destination \(t\in\mathcal T'\), and let
\(G_t\) be the graph formed by the two routing paths
from \(s\) to \(t\). Since all routing paths in the graph
are disjoint, no directed edge from the nodes outside \(G_t\) can enter
an intermediate node of \(G_t\) (i.e., nodes that are neither \(s\) nor \(t\)). Thus any \(s\)-\(t\) cut of
\(G_t\) can be extended to an \(s\)-\(t\) cut of the whole
graph by placing all the nodes outside \(G_t\) on the source side.
The upper bound part of Theorem~\ref{thm:sum_rate_bound} then gives
\[
C\le
1-\frac{1}{2\max\{L_t,\bar L_t\}}.
\]
Since this holds for every \(t\in\mathcal T'\), minimizing over \(t\in\mathcal T'\) gives
\[
C\le
1-\frac{1}{2\,\underset{t\in\mathcal T'}{\min}\max\{L_t,\bar L_t\}}.
\]

For achievability, apply the construction in the proof of
Theorem~\ref{thm:sum_rate_bound} to each destination in
\(\mathcal T'\), and apply the construction in the proof of
Theorem~\ref{thm: rate 1 achievable multiple destinations} to
each destination in \(\mathcal T\setminus\mathcal T'\).
Now these constructions yield an edge-based allocation.
Since all
routing paths are disjoint, this edge-based representation is evidently
compatible on the edges that are not outgoing from the source. At the source, the resource allocation on the outgoing hyperedges can be obtained as prescribed in
Section~\ref{subsec:edge-based-representation}. This preserves the one-hop interference
constraints and gives every destination a mincut of size at least
\[
1-\frac{1}{2\,\underset{t\in\mathcal T'}{\min}\max\{L_t,\bar L_t\}}.
\]
This proves the \(\mathcal T'\neq \emptyset\) case.

If \(\mathcal T'=\emptyset\), then for every destination \(t\in\mathcal T\), the two selected routing paths either have the same parity or at least one of them has length \(1\). By Theorem~\ref{thm: rate 1 achievable multiple destinations}, rate \(1\) is achievable. Together with Theorem~\ref{them: C<=1}, this gives \(C=1\).
\end{proof}

\section{Routing Graphs and Structural Reduction}\label{Sec: Routing Graphs}
In Section~\ref{sec: capacity of non-intersect network}, we have already determined the exact capacity of networks consisting of disjoint routing paths, for the full-rate and opposite-parity cases. In the rest of the paper, we study the capacity of more general networks, where routing paths for different destinations may intersect. This problem, however, is much more difficult. We therefore focus on networks with two destinations and obtain lower and upper bounds for different cases.

In this section, we introduce a network structure called the {\it routing graph}, formed by selecting two internally node-disjoint routing paths from the source to each destination and taking their union. This structure is crucial for studying networks whose capacity can exceed \(1/2\) when all routing paths to a destination have length at least two.
\subsection{Routing Graphs}\label{subsec: routing graph def}

 A destination with a length-one routing path from the source can be handled trivially. In the edge-based representation, the direct edge from \(s\) to this destination can carry the whole resource pool \([0,1]\). Hence, such a destination does not impose additional constraints to paths connecting to the other destinations, and can be disregarded where we try to determine the network capacity. In other words, only the other destinations need to be considered. In the case that \(s\) has a directed edge to each destination, the network capacity is exactly equal to 1.

 Therefore, in the rest of this section, we assume the nontrivial case that every routing path from \(s\) to a destination in \(\mathcal T\) has length at least two. Under this assumption, it has been proved in Theorem~\ref{thm: two paths necessary} that two disjoint routing paths from the source to each destination are necessary for the network capacity to exceed \(1/2\). This motivates the following definition, which gives the minimal structure that \(G_0\) has to possess in order for \(C\) to exceed \(1/2\).

\begin{definition}\label{def: routing graph}
    A directed acyclic graph $G_r=(\mathcal{N}_r,\mathcal{E}_r)$ with source \(s\) and destination set \(\mathcal{T}\) is called a {\em routing graph} if for every destination $t_i\in\mathcal{T}$,
    \begin{enumerate}
        \item there exists a pair of disjoint routing paths, $(P_i,\bar{P}_i)$, from the source $s$ to $t_i$;
        \item the graph is composed solely of these paths, i.e., $\mathcal{N}_r=\bigcup_{t_i\in\mathcal{T}}(N(P_i)\cup N(\bar{P}_i))$ and $\mathcal{E}_r=\bigcup_{t_i\in\mathcal{T}}(E(P_i)\cup E(\bar{P}_i))$.
    \end{enumerate}
\end{definition}

Let $G$ be a directed graph with source $s$ and destination set $\mathcal{T}$, and let $G_r$ be a routing graph with the same source and the same destination set. If $G_r$ is a subgraph of $G$, then $G_r$ is called a {\it routing subgraph} of $G$. Note that \(G_0\) contains a routing subgraph if and only if there exist two disjoint routing paths connecting to each destination.

\begin{prop}\label{prop:routing-subgraph-necessary}
    If \(C>1/2\), then \(G_0\) contains a routing subgraph.
\end{prop}
\begin{proof}
    Since \(C>1/2\), every destination in \(\mathcal T\) must be reachable from \(s\) in \(G_0\). Then the proposition follows from Theorem~\ref{thm: two paths necessary} and Remark~\ref{rem: single path half capacity}.
\end{proof}

It will be established in Theorem~\ref{Theo: Lower Bound of Two destination Case} that for the two-destination case, if \(G_0\) contains a routing subgraph, then \(3/4 \leq C \leq 1.\)

\subsection{Excess Path Redundancy in the Two-Destination Case}\label{subsec: three path reduction}

Having established the necessity of a routing subgraph for the network capacity to exceed \(1/2\), a natural question is how additional path redundancy can potentially improve the network capacity. The following theorem addresses this question.

\begin{theorem}\label{theo: 2-and-3 paths}
Let \(G_0\) be a directed acyclic graph with two destinations.
Assume that one destination admits three or more disjoint routing paths in \(G_0\), and the other admits at least two.
Then \(G_0\) contains a routing subgraph \(G_r \subseteq G_0\), and \(G_r\) contains no intersection node.
\end{theorem}

\begin{proof}
    The proof is provided in the online supplement~\cite{CaiYeungOnlineSupplement}.
\end{proof}

Theorem~\ref{theo: 2-and-3 paths} implies that for the two-destination case, when path redundancy is higher than the minimum, i.e., one destination admits three or more disjoint routing paths and the other admits at least two, one can always extract an intersection-free routing subgraph. Then Theorem~\ref{thm:rate-1-two-dest-intersection-free} gives a sufficient condition for \(C=1\). Also, from Theorem~\ref{thm:two-dest-intersection-free-five-six} to be proved in Section~\ref{Sec: Capacity Bounds for Two-Destination Routing Graphs}, we can conclude that \(5/6\le C \le 1\) when path redundancy is higher than the minimum. We will discuss the general two-destination case in Section~\ref{Sec: Capacity Bounds for Two-Destination Routing Graphs}, after establishing a lower bound on the capacity in Theorem~\ref{Theo: Lower Bound of Two destination Case}.

\subsection{Two-Destination Structural Reduction}\label{subsec: two-destination-structural-reduction}
The preceding subsection shows that additional path redundancy can guarantee
the existence of an intersection-free routing subgraph. We now return to the general
setting where \(G_0\) is assumed to contain a routing subgraph, but an intersection-free routing subgraph is not guaranteed to
exist. The question is then whether the number of intersection nodes can still be controlled
when a routing graph is extracted from \(G_0\). We will see in Section~\ref{subsec: Routing-Subgraph Lower Bound} that this is important for lower bounding the capacity for the general case. The main result of this section is Theorem~\ref{theo: subgraph with 1 intersection}, which proves that there always exists a routing graph with at most one intersection node.

A graph \(G_0\) that contains a routing subgraph may itself contain many intersection
nodes. The next theorem shows that, for two destinations, one can
nevertheless extract from \(G_0\) a routing graph with at most one
intersection node.

For a routing path \(P\) in a routing graph, let \(\LN(P)\) denote the last node before its destination whose outdegree in the routing graph is at least two. Such a node always exists because the source has at least two outgoing edges.

\begin{prop}\label{prop: not_intersection_node}
    In a routing graph, no intersection node exists after $\LN(P)$ on a routing path $P$.
\end{prop}

\begin{proof}

Suppose there exists an intersection node $I$ after $\LN(P)$ on the routing path $P$. By Definition~\ref{def: multicast node and intersection node}, node $I$ is neither the source nor a destination of $P$, and it has more than one input edge. Since the routing paths connecting to the same destination must be disjoint in the routing graph, the input edges of $I$ must belong to routing paths connecting to different destinations.

However, $\LN(P)$ is the last multicast node on $P$, meaning that node $I$ and all the nodes after $I$ on the routing path $P$ have at most one output edge. This implies that all the routing paths passing through $I$ must connect to the destination of $P$. This contradicts our discussion in the last paragraph that the input edges of $I$ must belong to the routing paths connecting to different destinations.
Therefore, no intersection node can exist after $\LN(P)$ on $P$.
\end{proof}

Here we focus on the number of intersection nodes in a routing graph, as it will affect the network capacity and the computation cost of the optimization in the resource allocation part. Although it is in general difficult to bound the minimum possible number of intersection nodes in a routing graph, we prove in the next theorem that this is possible if the graph $G_0$ has two destinations.

\begin{prop}\label{prop: subpaths of disjoint are disjoint}
    If two routing paths $P_a$ and $P_b$ are disjoint, then any subpath of $P_a$ is disjoint with any subpath of $P_b$.
\end{prop}

\begin{theorem}\label{theo: subgraph with 1 intersection}
    If $G_0$ has two destinations and contains a routing subgraph, then there exists a routing subgraph of $G_0$ with at most one intersection node.
\end{theorem}

The proof of Theorem~\ref{theo: subgraph with 1 intersection} is constructive, and so it provides an algorithm for constructing the desired subgraph. This algorithm is given after the proof of this theorem.

\begin{figure*}[!htbp]
    \centering
    \begin{subfigure}[b]{0.15\textwidth}
        \centering
        \includegraphics[width=\linewidth]{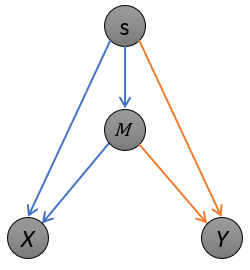}
        \caption{Case 3b}
        \label{fig:case3}
    \end{subfigure}
    \hfill
    \begin{subfigure}[b]{0.15\textwidth}
        \centering
        \includegraphics[width=\linewidth]{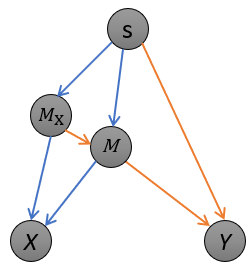}
        \caption{Case 4}
        \label{fig:case4}
    \end{subfigure}
    \hfill
    \begin{subfigure}[b]{0.15\textwidth}
        \centering
        \includegraphics[width=\linewidth]{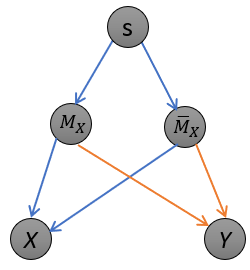}
        \caption{Case 5a}
        \label{fig:case5a}
    \end{subfigure}
    \hfill
    \begin{subfigure}[b]{0.15\textwidth}
        \centering
        \includegraphics[width=\linewidth]{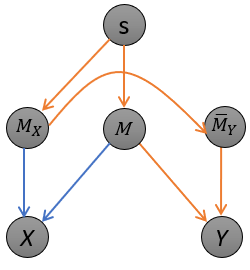}
        \caption{Case 5b(i)}
        \label{fig:case5bi}
    \end{subfigure}
    \hfill
    \begin{subfigure}[b]{0.15\textwidth}
        \centering
        \includegraphics[width=\linewidth]{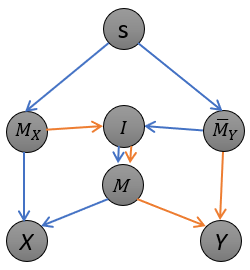}
        \caption{Case 5b(iii) (1)}
        \label{fig:case5biii1}
    \end{subfigure}
    \hfill
    \begin{subfigure}[b]{0.15\textwidth}
        \centering
        \includegraphics[width=\linewidth]{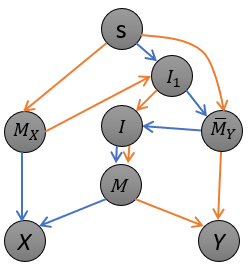}
        \caption{Case 5b(iii) (2)}
        \label{fig:case5biii2}
    \end{subfigure}

    \caption{Proof of Theorem~\ref{theo: subgraph with 1 intersection}: The paths connecting to $X$ are blue and the paths connecting to $Y$ are orange.}
    \label{fig:main}
\end{figure*}

\begin{proof}[Proof of Theorem~\ref{theo: subgraph with 1 intersection}]
    Consider a graph $G_0$ with the source $s$ and two destinations $X$ and $Y$. Since $G_0$ contains a routing subgraph, let $G=(\mathcal{N},\mathcal{E})$ be such a routing subgraph. By Definition~\ref{def: routing graph}, $G$ is composed of two disjoint routing paths $P_X$ and $\bar{P}_X$ from $s$ to $X$, and two disjoint routing paths $P_Y$ and $\bar{P}_Y$ from $s$ to $Y$. Define $\mathcal{P}=\{P_X,\bar{P}_X,P_Y,\bar{P}_Y\}$. Since the routing paths connecting to the same destination are disjoint, $P_X\cap\bar{P}_X=\emptyset$ and $P_Y\cap\bar{P}_Y=\emptyset$.

    We claim that there exist four routing paths $P_X', \bar{P}_X', P_Y'$ and $\bar{P}_Y'$, such that
    \begin{enumerate}
        \item $P_X'$ and $\bar{P}_X'$ are the routing paths connecting to $X$,  and $P_Y'$ and  $\bar{P}_Y'$ are the routing paths connecting to $Y$;
        \item $N(P^\prime) \subseteq \mathcal{N}_0$, $E(P^\prime) \subseteq \mathcal{E}_0$ for all $P' \in \{P_X', \bar{P}_X', P_Y', \bar{P}_Y'\}$; \label{Con: subgraph 1}
        \item $P_X'\cap \bar{P}_X'=\emptyset$ and $P_Y'\cap \bar{P}_Y'=\emptyset$;\label{Con: subgraph 2}
        \item $G'=(\mathcal{N}', \mathcal{E}')$ is a routing subgraph of $G_0$ with at most one intersection node, where $\mathcal{N}'=\bigcup_{P\in \mathcal{P}'}N(P)$ and $\mathcal{E}'=\bigcup_{P\in \mathcal{P}'}E(P)$.\label{Con: subgraph 3}
    \end{enumerate}
    For convenience, we denote $\LN(P_i)$ and $\LN(\bar{P}_i)$ as $M_i$ and $\bar{M}_i$ respectively, where $i \in \{X, Y\}$.
    We will prove the theorem by showing that for all the cases below, which exhaust all possibilities, we can construct a routing graph consisting of four routing paths with at most one intersection node:

\vspace{5pt}
\noindent
\textbf{Case~1\ }$\LN(P)$ is the source for all routing paths. By Proposition~\ref{prop: not_intersection_node}, there is no intersection node after $\LN(P)$.  Thus, keeping these four routing paths unchanged can satisfy all the required conditions.
\vspace{5pt}

\noindent
\textbf{Case~2\ }$\LN(P)$ is the source for three routing paths, and is a multicast node for one routing path. This case cannot exist as we now show. Without loss of generality, assume $M_X$ is a multicast node. In a graph with four routing paths, if $M_X$ is a multicast node, at least one other routing path besides $P_X$ must pass through $M_X$. However, since none of the other three routing paths passes through a multicast node, no such routing path can exist. Thus, this case cannot exist.

\vspace{5pt}
\noindent
{\bf Case~3} \ $\mbox{LN}(P)$ is the source for two routing paths, and is a multicast node for the other routing paths.
Since the routing paths connecting to the same destination must be disjoint, a multicast node must be on the routing paths connecting to different destinations.

{\bf Case~3a} The two routing paths with $\mbox{LN}(P)$ being a multicast node both connect to the same destination.
Without loss of generality, let $M_X$ and $\bar{M}_X$ be the source, and $M_Y$ and $\bar{M}_Y$ be multicast nodes. From the foregoing, $M_Y$ must be on another routing path connecting to $X$, say $P_X$.
Then $P_X$ contains $M_Y$ which is a multicast node, so that $M_X$ is not the source.
This is a contradiction to our assumption that
$M_X$ is the source. Therefore, this case does not exist.

{\bf Case~3b}
The two routing paths with $\mbox{LN}(P)$ being a multicast node connect to different destinations, namely $X$ and $Y$.
Without loss of generality, let $M_X$ and $\bar{M}_Y$ be the source, and let $\bar{M}_X$ and $M_Y$ be multicast nodes. From the foregoing, $\bar{M}_X$ must be on another routing path connecting to $Y$,
which must be $P_Y$ because $\bar{M}_Y$ is the source. Since $M_Y$ is the last multicast node on $P_Y$,
it must not precede $\bar{M}_X$ on $P_Y$, i.e.,  $\bar{M}_X \leq M_Y$ on $P_Y$.
If $\bar{M}_X \ne M_Y$, then $\bar{M}_X < M_Y$, and so
there is a subpath from $\bar{M}_X$ to $M_Y$ on $P_Y$. Likewise, since $\bar{M}_X$ is the last multicast node on $\bar{P}_X$, we have $M_Y< \bar{M}_X$ on $\PXb$
, and so there is a subpath from $M_Y$ to $\bar{M}_X$ on $\PXb$.
Since there is a path from $\bar{M}_X$ to $M_Y$ and a path from $M_Y$ to $\bar{M}_X$, the graph $G_0$ is cyclic, which is a contradiction. Therefore, $M_Y = \bar{M}_X$.

Now denote $M_Y$ and $\bar{M}_X$ by $M$, and construct a new set of routing paths
${\cal P}' = \{P_X, \bar{P}_X, P_Y', \bar{P}_Y \}$, where $P'_Y = ( \bar{P}_X^{sM}, P_Y^{MY} )$. As $M_X$ and $\bar{M}_Y$ are both the source, $P_X$ and $\PYb$ are disjoint with any other routing paths.
Hence, $P_Y'$ and $\bar{P}_Y$ are disjoint, and so $\cal{P}'$ forms a valid routing graph.

Now we show that each pair of paths in $\mathcal{P}'$ contains no common intersection node.
First, note that the pair $\bar{P}_X$ and $P_Y'$ form a multicast. By Proposition~\ref{prop: Multicast have no intersection node}, the subgraph formed by $\PXb$ and $P_Y'$ contains no intersection node. Since $M_X$ and $\bar{M}_Y$ are the source, $P_X$ and $\PYb$ are disjoint with any other routing paths, and so there is no intersection node on these two routing paths.
As such, $\cal{P}'$ contains no intersection node as desired. This is illustrated in Fig.~\ref{fig:case3}.

\vspace{5pt}
\noindent
\textbf{Case~4}\  $\LN(P)$ is a multicast node for three routing paths, and is the source for the remaining routing path.
Without loss of generality, we assume that $M_X$, $\bar{M}_X$, and $M_Y$ are multicast nodes, and $\bar{M}_Y$ is the source. Since routing paths $P_X$ and $\bar{P}_X$ are disjoint, they cannot share a multicast node, so that $M_X\neq \bar{M}_X$. On the other hand, $\bar{P}_Y$ has no multicast node.

Since the routing paths connecting to the same destination must be disjoint, a multicast node must be on the routing paths connecting to different destinations. Therefore, $M_X$ must be a common node of routing paths $P_X$ and $P_Y$, while $\bar{M}_X$ must be a common node of routing paths $\bar{P}_X$ and $P_Y$.
On the other hand, $M_Y$ must be on another routing path connecting to $X$, namely $P_X$ or $\bar{P}_X$.\footnote{Note that $M_Y$ cannot be on both $P_X$ and $\bar{P}_X$, otherwise $P_X$ and $\bar{P}_X$ are not disjoint.}

Since $P_Y$ goes through both $M_X$ and $\bar{M}_X$ and the graph is acyclic, we can assume without loss of generality that $P_Y$ goes through $M_X$ first and then $\bar{M}_X$, i.e.,
\begin{equation}\label{eq: proof of Case 4}
    M_X<\bar{M}_X \leq M_Y \text{ on } P_Y.
\end{equation}

We now show that $M_Y$ cannot be on $P_X$. If $M_Y$ is on $P_X$, since $M_X$ is the last multicast node on $P_X$, we would have $M_Y \leq M_X$ on $P_X$. Then together with (\ref{eq: proof of Case 4}), we see that there is a cycle from $M_Y$ to $M_Y$ with length at least 1. This contradicts the assumption that the graph is acyclic.

If $M_Y$ is on $\bar{P}_X$ and $\bar{M}_X \neq M_Y$, since $\bar{M}_X$ is the last multicast node on $\bar{P}_X$, we would have $M_Y < \bar{M}_X$ on $\bar{P}_X$. Then together with (\ref{eq: proof of Case 4}), we see that there is a cycle from $M_Y$ to $M_Y$ with length at least 1, which is contradictory. Therefore, we must have $M_Y = \bar{M}_X$.

Now we denote $\bar{M}_X$ and $M_Y$ by $M$ and construct a new set of routing paths ${\cal P}' = \{P_X, \bar{P}_X, P_Y', \bar{P}_Y \}$, where $P_Y' = (\bar{P}_X^{sM}, P_Y^{MY})$.
As in Case~3b, $\bar{M}_Y$ is the source, so $\PYb$ is disjoint with $P_Y'$. Therefore, $\mathcal{P}'$ forms a valid routing graph.
Now we show that the paths in each pair of paths in $\mathcal{P}'$ do not intersect with each other, implying that there is no intersection node in the routing graph.
Consider the pair $P_X$ and $P_Y'=(\PXb^{sM},P_Y^{MY})$. Since $\PXb^{sM}$ is the subpath of $\PXb$, it is disjoint with $P_X$. Additionally, by Proposition~\ref{prop: not_intersection_node}, all the nodes on $P_Y^{MY}$ other than $M$ are not an intersection node. Therefore, $P_X$ and $P_Y'$ do not intersect with each other. The remaining analysis is the same as Case~3b. As such,
$\cal{P}'$ forms a valid routing graph and contains no intersection node as desired. This is illustrated in Fig.~\ref{fig:case4}.

\vspace{5pt}
\noindent
\textbf{Case~5}\  $\LN(P)$ is a multicast node for all routing paths. Note that these four multicast nodes may coincide, meaning that some of these multicast nodes can be the same node in the graph. We will analyze Case 5 based on the number of distinct nodes among these four multicast nodes. Obviously, it is impossible for all these four multicast nodes to coincide with each other.

\vspace{5pt}
\textbf{Case 5a}\
There are two distinct multicast nodes among the four multicast nodes. As the routing paths connecting to the same destination are disjoint, they cannot share the same multicast node. Hence, the shared multicast node must be on the routing paths connecting to different destinations, namely $X$ and $Y$. Without loss of generality, assume $M_X = M_Y$ and $\bar{M}_X = \bar{M}_Y$.  Then we can construct a new set of routing paths ${\cal P}' = \{P_X, \bar{P}_X, P_Y', \bar{P}_Y' \}$, where

\begin{itemize}
    \item $P_Y^{'} = (P_X^{sM_X}, P_Y^{M_XY})$,
    \item $\bar{P}_Y^{'} = (\bar{P}_X^{s\bar{M}_X}, \bar{P}_Y^{\bar{M}_XY})$.
\end{itemize}

By Propositions~\ref{prop: not_intersection_node} and \ref{prop: subpaths of disjoint are disjoint}, the subpaths comprising $P_Y'$ and $\bar{P}_Y'$ are disjoint. Therefore, $P_Y'$ and $\bar{P}_Y'$ are disjoint and hence ${\cal P}'$ forms a valid routing graph.

By Proposition~\ref{prop: Multicast have no intersection node}, the pair $P_X$ and $P_Y'$ forms a multicast, and so contains no intersection node. Same for the pair $\PXb$ and $\PYb'$.
By Propositions~\ref{prop: not_intersection_node} and \ref{prop: subpaths of disjoint are disjoint}, the routing paths $P_X$ and $\PYb'$ do not intersect with each other and contain no intersection node. Same for the routing paths $\PXb$ and $P_Y'$.
Therefore, ${\cal P}'$ contains no intersection nodes as desired. This construction is illustrated in Fig.~\ref{fig:case5a}.

\vspace{5pt}
\textbf{Case 5b} There are three distinct multicast nodes, i.e., two of the multicast nodes are the same node. For all the previous cases, we have constructed routing graphs with no intersection node. For this case, we will construct a routing graph that contains at most one intersection node. The proof techniques are similar, but the details are tedious. As such, the proof will be deferred to Appendix~\ref{Appendix: Proof of 5b}.

\vspace{5pt}

\textbf{Case 5c} If there are four different multicast nodes, we claim that there must be a cycle in the graph. Since $M_X(\bar{M}_X)$ is a multicast node, there exists an outgoing subpath of $M_X(\bar{M}_X)$ that terminates at a node in the set $\{M_Y, \bar{M}_Y\}$. Likewise, there exists an outgoing subpath of $M_Y(\bar{M}_Y)$ that terminates at a node in the set $\{M_X, \bar{M}_X\}$. Without loss of generality, assume the aforementioned outgoing subpath from $M_X$ connects to $M_Y$, forming the path $M_X \xrightarrow[]{P_Y} M_Y$.
 The aforementioned outgoing subpath from $M_Y$ must connect to $\bar{M}_X$, because otherwise $M_X \xrightarrow[]{P_Y} M_Y \xrightarrow[]{P_X} M_X$ forms a cycle.  Similarly, the aforementioned outgoing subpath from $\bar{M}_X$ must connect to $\bar{M}_Y$. Finally, no matter whether the aforementioned outgoing subpath from $\bar{M}_Y$ connects to $M_X$ or $\bar{M}_X$, a directed cycle necessarily exists. Hence, this case does not exist.
Hence, in every possible case, the constructed graph is a routing subgraph of $G_0$ with at most one intersection node.

\end{proof}

Based on the proof of Theorem~\ref{theo: subgraph with 1 intersection}, we now present an algorithm for constructing a routing graph with at most 1 intersection node. In the following, we denote the destination of a routing path $P$ by $\dest(P)$.
The algorithm below only considers the cases that can occur. The other cases are shown to be impossible in the proof of Theorem~\ref{theo: subgraph with 1 intersection}.
The outdegrees used to define $\LN(P)$ are evaluated in the routing graph formed by the four paths in $\mathcal P$. If exactly two paths satisfy $\LN(P)\ne s$, they necessarily lead to different destinations, as shown in Case~3a of the proof of Theorem~\ref{theo: subgraph with 1 intersection}.

\begin{breakablealgorithm}
\caption{Construct a Routing Graph with at Most One Intersection Node}
\label{alg:construct_subgraph}
\begin{algorithmic}[1]
\Statex \textbf{Input:} Initial routing path set $\mathcal{P}=\{P_X, \bar{P}_X, P_Y, \bar{P}_Y\}$, source $s$, destinations $X$ and $Y$.
\Statex \textbf{Output:} A routing path set $\mathcal{P}'$ whose routing graph contains at most 1 intersection node.

\Statex \textbf{Step 1: Initialization}
\State For each $P \in \mathcal{P}$, compute $\LN(P)$.
\State Let $\mathcal{P}_m \gets \{ P \in \mathcal{P} \mid \LN(P) \neq s \}$.
\State $num\_multicast \gets |\mathcal{P}_m|$.

\Statex \textbf{Step 2: Case analysis based on the number of paths}
\Statex \hspace{2mm}\textbf{with a multicast node}

\If{$num\_multicast = 0$} \Comment{\makebox[2.4cm][l]{\textbf{Case 1}}}
    \State \Return $\mathcal{P}$.
\EndIf

\If{$num\_multicast = 2$} \Comment{\makebox[2.4cm][l]{\textbf{Case 3b}}}
    \State Let $P_{X,m}$ be the path in $\mathcal{P}_m$ to destination $X$.
    \State Let $P_{Y,m}$ be the path in $\mathcal{P}_m$ to destination $Y$.
    \State Let $M \gets \LN(P_{X,m})$. \Comment{\textbf{$\LN(P_{X,m})=\LN(P_{Y,m})$}}
    \State $P'_{Y,m} \gets (P_{X,m}^{sM}, P_{Y,m}^{MY})$.
    \State \Return $(\mathcal{P} \setminus \{P_{Y,m}\}) \cup \{P'_{Y,m}\vphantom{P_Y^{M_XM^1}}\}$.
\EndIf

\If{$num\_multicast = 3$} \Comment{\makebox[2.4cm][l]{\textbf{Case 4}}}
    \State Let $D_m$ be the destination with two paths in $\mathcal{P}_m$.
    \State Let $P_{m,1}, P_{m,2}$ be the paths to $D_m$.
    \State Let $P_{m,3}$ be the third path in $\mathcal{P}_m$.
    \State Let $M \gets \LN(P_{m,3})$.
    \If{$\LN(P_{m,1}) = M$}
        \State $P'_{m,3} \gets (P_{m,1}^{sM}, P_{m,3}^{M\dest(P_{m,3})})$;
    \Else \Comment{$\LN(P_{m,2})=M$}
        \State $P'_{m,3} \gets (P_{m,2}^{sM}, P_{m,3}^{M\dest(P_{m,3})})$.
    \EndIf
    \State \Return $(\mathcal{P} \setminus \{P_{m,3}\}) \cup \{P'_{m,3}\}$.
\EndIf

\If{$num\_multicast = 4$} \Comment{\makebox[2.4cm][l]{\textbf{Case 5}}}
    \State Let $D_L$ be the set of distinct last multicast nodes of
    \Statex \hspace{\algorithmicindent}paths in $\mathcal{P}_m$.
    \If{$|D_L| = 2$} \Comment{\makebox[2.4cm][l]{\textbf{Case 5a}}}
        \State Let $D_L = \{M_1, M_2\}$.
        \State Find $P_{X,M_1} \in \{P_X, \bar{P}_X\}, P_{Y,M_1} \in \{P_Y, \bar{P}_Y\}$
        \Statex \hspace{14mm}with $\LN(P_{X,M_1})=\LN(P_{Y,M_1})=M_1$.
        \State Find $P_{X,M_2} \in \{P_X, \bar{P}_X\} , P_{Y,M_2} \in \{P_Y, \bar{P}_Y\}$
        \Statex \hspace{14mm}with $\LN(P_{X,M_2})=\LN(P_{Y,M_2})=M_2$.
        \State $P_{Y,M_1} \gets (P_{X,M_1}^{sM_1}, P_{Y,M_1}^{M_1Y})$.
        \State $P_{Y,M_2} \gets (P_{X,M_2}^{sM_2}\vphantom{P_Y^{M_XM^1}}, P_{Y,M_2}^{M_2Y})$.
        \State \Return $\{P_{X,M_1}, P_{X,M_2}, P_{Y,M_1}, P_{Y,M_2}\}$.
    \EndIf

\If{$|D_L| = 3$} \Comment{\makebox[2.4cm][l]{\textbf{Case 5b}}}
    \State Let $D_L=\{M_{X,u}, M_{Y,u},M\}$, where $M$ is the
    \Statex \hspace{9mm}last multicast node of two routing paths in $\mathcal{P}$.
    \State Find $P_{X,M} \in \{P_X, \bar{P}_X\}, P_{Y,M} \in \{P_Y, \bar{P}_Y\}$  with
    \Statex \hspace{9mm}$\LN(P_{X,M})=\LN(P_{Y,M})=M$.
    \State Find $P_{X,u} \in \{P_X, \bar{P}_X\}, P_{Y,u} \in \{P_Y, \bar{P}_Y\}$  with
    \Statex \hspace{9mm}$\LN(P_{X,u})=M_{X,u}, \LN(P_{Y,u})=M_{Y,u}$.

    \If{$M_{X,u} \in N(P_{Y,u})$} \Comment{\makebox[2.4cm][l]{\textbf{Case 5b(i)}}}
        \State $P_{X,u} \gets (P_{Y,u}^{sM_{X,u}}\vphantom{P_Y^{M_XM^1}}, P_{X,u}^{M_{X,u}X})$.
        \State $P_{X,M} \gets (P_{Y,M}^{sM}\vphantom{P_Y^{M_XM^1}}, P_{X,M}^{MX})$.
    \ElsIf{$M_{Y,u} \in N(P_{X,u})$} \Comment{\makebox[2.4cm][l]{\textbf{Case 5b(ii)}}}
        \State $P_{Y,u} \gets (P_{X,u}^{sM_{Y,u}}, P_{Y,u}^{M_{Y,u}Y})$.
        \State $P_{Y,M} \gets (P_{X,M}^{sM}\vphantom{P_Y^{M_XM^1}}, P_{Y,M}^{MY})$.
    \Else \Comment{\makebox[2.4cm][l]{\textbf{Case 5b(iii)}}}
    \State $I \gets \text{First intersection node of } P_{X,M}^{M_{Y,u}M}\vphantom{P_Y^{M_XM^A}} \text{ and }$
    \Statex \hspace{2mm}\hspace{\algorithmicindent}\hspace{\algorithmicindent}$ P_{Y,M}^{M_{X,u}M}$.
        \If{$N(P_{Y,M}^{M_{X,u}I}) \cap N(P_{X,M}^{sM_{Y,u}}) = \emptyset$} \\
    \Comment{\makebox[2.4cm][l]{\textbf{Subcase (1)}}}
            \State $P_{Y,u} \gets (P_{X,M}^{sM_{Y,u}}\vphantom{P_Y^{M_XM^A}}, P_{Y,u}^{M_{Y,u}Y})$.
            \State $P_{Y,M} \gets (P_{X,u}^{sM_{X,u}}, P_{Y,M}^{M_{X,u}I}, P_{X,M}^{IM}, P_{Y,M}^{MY})$.
        \Else \Comment{\makebox[2.4cm][l]{\textbf{Subcase (2)}}}
            \State $P_{X,u} \gets (P_{Y,M}^{sM_{X,u}}, P_{X,u}^{M_{X,u}X})$.
            \State $P_{X,M} \gets (P_{Y,u}^{sM_{Y,u}}\vphantom{P_Y^{M_XM^A}}, P_{X,M}^{M_{Y,u}I}, P_{Y,M}^{IM}, P_{X,M}^{MX})$.
        \EndIf

    \EndIf
\EndIf
    \State \Return $\{P_{X,u}, P_{X,M}, P_{Y,u}, P_{Y,M}\}$.
\EndIf
\end{algorithmic}
\end{breakablealgorithm}

Theorem~\ref{theo: subgraph with 1 intersection} shows that, for any two-destination network containing a routing subgraph, the selected routing graph can be reduced to a structure with at most one intersection node. When the intersection-free case cannot be obtained, the constructive reduction leaves the \emph{butterfly-like} structure described below.

\begin{definition}[Butterfly-like Network\footnote{We refer the reader to \cite[Fig.~7]{AhlswedeCaiLiYeung2000} for the original butterfly network.}]\label{def: butterfly-like network}
A routing graph $G_r$ with source $s$, destinations $X$ and $Y$, and routing path pairs $(P_1, \bar{P}_1)$ to $X$ and $(P_2, \bar{P}_2)$ to $Y$ is a butterfly-like network if it contains exactly one intersection node, $I$, and has the following structure:
\begin{enumerate}
\item there exist three multicast nodes, $A, B, D$;
\item the paths intersect such that
\begin{itemize}
\item $A \in P_1 \cap \bar{P}_2$
\item $B \in \bar{P}_1 \cap P_2$
\item $D \in \bar{P}_1 \cap \bar{P}_2$
\item $I \in \bar{P}_1 \cap \bar{P}_2$;
\end{itemize}
\item  $A < I$, $B < I$, and $I \leq D$;
\item all nodes in $G_r$ apart from $s, X, Y, A, B, D$, and $I$ are relay nodes (i.e., their in-degree and out-degree are exactly equal to 1).
\end{enumerate}
\end{definition}

\begin{figure}
    \centering
    \begin{subfigure}[b]{0.48\columnwidth}
        \includegraphics[width=1\linewidth]{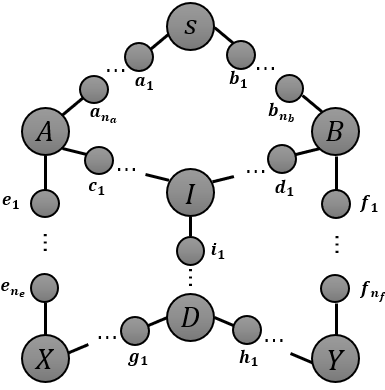}
        \caption{$I \neq D$}
        \label{fig: example of butterfly-like network 1}
    \end{subfigure}
    \begin{subfigure}[b]{0.48\columnwidth}
        \includegraphics[width=1\linewidth]{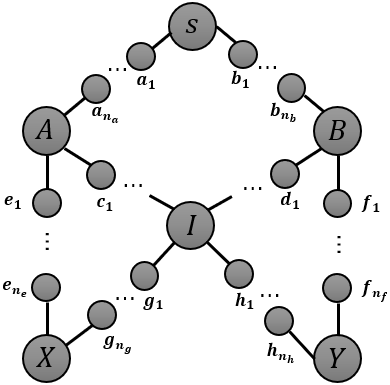}
        \caption{$I=D$}
        \label{fig: example of butterfly-like network 2}
    \end{subfigure}
    \caption{The illustration of the butterfly-like network}
    \label{fig: example of butterfly-like network}
\end{figure}

In the rest of the paper, when we discuss the butterfly-like networks as depicted in Figure~\ref{fig: example of butterfly-like network}, the subpaths $P^{sA}$, $P^{sB}$, $P^{AI}$, $P^{BI}$, $P^{AX}$, $P^{BY}$, $P^{DX}$, $P^{DY}$, and $P^{ID}$ are labeled $a, b, \cdots, i$, respectively. For any given subpath $p\in \{a,b, \cdots, i\}$, let $n_p$ denote the number of its intermediate nodes (i.e., all the nodes excluding its start and end nodes). We denote the $k^{\text{th}}$ intermediate node on subpath $a$ as $a_k$, with similar notation applying to all other subpaths.

Note that a subpath $p$ may have no intermediate nodes, in which case $n_p=0$. In this scenario, the subpath degenerates into a single, directed edge between its endpoints. For uniformity of notation, we let $\alpha_p$ and $\beta_p$ denote the first and last nodes of subpath $p$, respectively.
For the convenience of discussion, we adopt the convention that $p_0=\alpha_p$ and $p_{n_p+1}=\beta_p$.

\begin{corollary}\label{cor:intersection-free-or-butterfly}
Let \(G_0\) be a directed acyclic graph with two destinations. If \(G_0\) contains a routing subgraph, then
there exists a routing subgraph \(G_r\) of \(G_0\)
satisfying one of the following two conditions:
\begin{enumerate}[label=\roman*)]
    \item $G_r$ contains no intersection node, or
    \item $G_r$ is a butterfly-like network.
\end{enumerate}
\end{corollary}

\begin{proof}
The corollary follows from the constructive proof of Theorem~\ref{theo: subgraph with 1 intersection}. In all cases of the construction except Case~5b(iii), the selected routing graph contains no intersection node. In Case~5b(iii), the constructed routing graph has the one-intersection structure given in Definition~\ref{def: butterfly-like network}.
\end{proof}

\section{Capacity Bounds for Two-Destination Networks}\label{Sec: Capacity Bounds for Two-Destination Routing Graphs}

Section~\ref{sec: capacity of non-intersect network} determined the exact capacity of networks formed by disjoint routing paths for the full-rate and opposite-parity cases. In this section, we study two-destination networks containing a routing subgraph, where the routing paths for different destinations may intersect. With respect to the classification in Corollary~\ref{cor:intersection-free-or-butterfly} at the end of the last section, if \(G_0\) contains an intersection-free routing subgraph, we prove that \(C\ge 5/6\); otherwise, \(G_0\) contains a butterfly-like routing subgraph, and we prove that \(C\ge 3/4\). Finally, if \(G_0\) itself is a butterfly-like network, we tighten the universal upper bound on \(C\) to \(5/6\), i.e., for a butterfly-like network, \(3/4 \le C \le 5/6\).

\subsection{A Routing-Subgraph Lower Bound}
\label{subsec: Routing-Subgraph Lower Bound}

We first prove the following Lemma, which is instrumental in proving Theorem~\ref{thm:two-dest-intersection-free-five-six}.

\begin{lemma}\label{lem: 1/3 always achieve}
Let $\alpha$ be a constant such that $0 \le \alpha \le 1/3$ and let $(n_i, n_{i+1}, \dots, n_{j+1})$ be a path with edges $e_k = (n_k, n_{k+1})$, where $j \geq i+2$ and $i\leq k \leq j$. For any given $m_{e_i}$ and $m_{e_j}$ with $|m_{e_i}| = |m_{e_j}| = \alpha$, there exists a valid resource allocation scheme $(m_{e_i}, m_{e_{i+1}},\cdots, m_{e_j})$ under the one-hop interference model such that $|m_{e_l}|=\alpha$ for all $i\leq l \leq j$.
\end{lemma}

\begin{proof}
    We use induction to prove this lemma. For a subset $A$ of $[0,1]$, let $A^\mathrm{c}=[0,1]\setminus A$. Consider a path $(n_i, n_{i+1}, \dots, n_{j+1})$.
    When $j=i+2$, for any given $m_{e_i}, m_{e_{i+2}} \subseteq [0,1]$ where $|m_{e_i}|=|m_{e_{i+2}}|=\alpha$,
    there always exists $m_{e_{i+1}} \subseteq (m_{e_i} \cup m_{e_{i+2}})^\mathrm{c}$ with $|m_{e_{i+1}}|=\alpha$, because
    \[
        |(m_{e_i} \cup m_{e_{i+2}})^\mathrm{c}|=1-|m_{e_i} \cup m_{e_{i+2}}|
\ge  1 - 2\alpha \ge \alpha
    \]
    whenever $\alpha \le 1/3$. Then $(m_{e_i}, m_{e_{i+1}}, m_{e_{i+2}})$ is a valid resource allocation scheme.

    Assume that for $j=i+k$, for some $k\geq2$, there always exists a valid resource allocation scheme
    $(m_{e_i}, m_{e_{i+1}},\cdots, m_{e_{i+k}})$ for any given $m_{e_i}$ and $m_{e_{i+k}}$ with size $\alpha$ such that
    \begin{equation}\label{eq: |m|=alpha}
        |m_{e_{i+1}}|=\cdots=|m_{e_{i+k-1}}|=\alpha.
    \end{equation}
    Then, for $j=i+k+1$, for any given $m_{e_i}$ and $m_{e_{i+k+1}}$ with size $\alpha$,
    there always exists $m_{e_{i+k}} \subseteq m_{e_{i+k+1}}^\mathrm{c}$ with $|m_{e_{i+k}}|=\alpha$, because \[
    |m_{e_{i+k+1}}^\mathrm{c}|= 1-|m_{e_{i+k+1}}|=1-\alpha\geq\alpha
    \] whenever $\alpha \leq 1/3$.
    From our assumption, we know that there exists a valid resource allocation scheme
    $(m_{e_i}, m_{e_{i+1}},\cdots, m_{e_{i+k}})$ such that \eqref{eq: |m|=alpha} holds.
    Then $(m_{e_i}, m_{e_{i+1}},\cdots, m_{e_{i+k}}, m_{e_{i+k+1}})$ is a valid resource allocation scheme.
\end{proof}

\begin{theorem}\label{thm:two-dest-intersection-free-five-six}
If \(G_0\) has two destinations and contains a routing subgraph \(G_r\) with no intersection node, then
\[
    \frac{5}{6} \le C \le 1.
\]
\end{theorem}

\begin{proof}
Let \(\mathcal{T}=\{X,Y\}\).
We only need to prove that \(C\ge 5/6\) since \(C \le 1\) has already been established in Theorem~\ref{them: C<=1}.

By Definition~\ref{def: routing graph}, \(G_r\) is formed by two disjoint routing paths from \(s\) to each of \(X\) and \(Y\).
If a destination has a length-one routing path from~\(s\), then, in the
edge-based representation, the corresponding direct edge can carry the whole
resource pool \([0,1]\) to this destination. This destination can therefore be
removed from the construction. The remaining single-destination case is covered
by Theorem~\ref{thm: rate 1 achievable multiple destinations} when its two
routing paths have the same parity or one of them has length \(1\), and by
Corollary~\ref{cor:opposite-parity-two-path-five-six} when they have opposite
parity and both have length at least two. Hence, it remains to consider the case
where all four routing paths forming \(G_r\) have length at least two. For this remaining case, we will restrict our discussion to resource allocation to the subgraph \(G_r\), with the implicit assumption that zero resource is assigned to all the hyperedges outside \(G_r\).

Let \(P_X\) and \(\bar P_X\) be the two disjoint routing paths from \(s\) to \(X\),
and let \(P_Y\) and \(\bar P_Y\) be the two disjoint routing paths from \(s\) to \(Y\).
 Since \(G_r\) contains no intersection node, there is no intersection node
between any pair of routing paths connecting to different destinations. By
Proposition~\ref{prop: intersection if not disjoint and multicast}, each such
pair is either disjoint or a multicast. Moreover, since the two paths
to the same destination are disjoint, each routing path can form a multicast
with at most one routing path to the other destination. Hence, we may assume without loss of generality that any multicast between paths to different destinations can occur only between
\(P_X\) and \(P_Y\), or between \(\bar P_X\) and \(\bar P_Y\).

Let \(L_X\), \(\bar L_X\), \(L_Y\), and \(\bar L_Y\) denote the lengths of
\(P_X\), \(\bar P_X\), \(P_Y\), and \(\bar P_Y\), respectively. Partition \([0,1]\) into six
disjoint intervals \(m_1,\ldots,m_6\), each of size \(1/6\), and define
\[
U_0=m_1\cup m_2\cup m_3,\qquad
U_1=m_4\cup m_5\cup m_6 .
\]
All allocations below are specified in the edge-based representation. In the following, Case~1 and Case~2 are not mutually exclusive, but Cases~1 to 3 cover all possible length patterns.

\smallskip
\noindent\textbf{Case 1:} For each \(t\in\{X,Y\}\), either \(L_t\) is even
or \(\bar L_t\neq 2\).

Assign \(U_0\) to the first edge of both \(P_X\) and \(P_Y\), and then alternately assign \(U_1\) and \(U_0\) to the subsequent edges along the two paths. If \(P_X\) and \(P_Y\) share a
common prefix, the same alternating assignment is used on the common prefix.
For \(t\in\{X,Y\}\), let \(F_t\in\{U_0,U_1\}\) be the resource assigned to the
last edge of \(P_t\).

We now assign resources of size \(1/3\) to the remaining two paths
\(\bar P_X\) and \(\bar P_Y\). If \(\bar P_X\) and \(\bar P_Y\) do not share a common prefix, assign \(m_4\cup m_5\) to the first edge of each of
them. For \(t\in\{X,Y\}\), if \(\bar L_t=2\), then the assumption of this case
implies \(L_t\) is even and \(F_t=U_1\), and we assign \(m_1\cup m_2\) to the last edge of
\(\bar P_t\). If \(\bar L_t\ge 3\), then \(L_t\) can be even or odd. In this case, we assign to the last edge of \(\bar P_t\)
\[
\begin{cases}
m_4\cup m_5, & \text{if } F_t=U_0,\\
m_1\cup m_2, & \text{if } F_t=U_1
\end{cases},
\]
and use
Lemma~\ref{lem: 1/3 always achieve} to fill in the assignments for the remaining edges.

It remains to consider the case where \(\bar P_X\) and \(\bar P_Y\)
share a common prefix. Let \(\bar c\ge 1\) be the length of this common
prefix. We first assign the common prefix so that the incoming resource at the
multicast node is fixed. Assign \(m_4\cup m_5\) to the first edge of the common
prefix. If \(\bar c=1\), then the incoming resource at the multicast node is
\(m_4\cup m_5\). If \(\bar c=2\), assign \(m_1\cup m_6\) to the second edge. If
\(\bar c\ge 3\), assign \(m_4\cup m_5\) to the first edge and
\(m_1\cup m_6\) to the last edge of the common prefix, and use
Lemma~\ref{lem: 1/3 always achieve} to assign the remaining edges of the common prefix. Thus, for
\(\bar c\ge 2\), the incoming resource at the multicast node is
\(m_1\cup m_6\).

For \(t\in\{X,Y\}\), let \(\bar d_t=\bar L_t-\bar c\ge 1\) be the length of the
suffix of \(\bar P_t\) after the common prefix. If \(\bar d_t=1\), then the
suffix consists of a single edge. If \(\bar c=1\), then the incoming resource
is \(m_4\cup m_5\), and \(\bar L_t=2\). The assumption of this case implies
that \(L_t\) is even, and hence \(F_t=U_1\). Assign \(m_1\cup m_2\) to the
suffix edge. If \(\bar c\ge 2\), then the incoming resource is
\(m_1\cup m_6\). In this case, assign \(m_4\cup m_5\) to the suffix edge when
\(F_t=U_0\), and assign \(m_2\cup m_3\) when \(F_t=U_1\). If
\(\bar d_t\ge 2\), the suffix allocation is chosen from the
following table:
\[
\begin{array}{c|c|c|c}
\text{Incoming Resource} & F_t & \text{First Edge} & \text{Last Edge}\\
\hline
m_1\cup m_6 & U_0 & m_2\cup m_3 & m_4\cup m_5\\
m_1\cup m_6 & U_1 & m_4\cup m_5 & m_2\cup m_3\\
m_4\cup m_5 & U_0 & m_1\cup m_2 & m_4\cup m_5\\
m_4\cup m_5 & U_1 & m_3\cup m_6 & m_1\cup m_2
\end{array}
\]
In the above, the ``First Edge'' and ``Last Edge'' columns refer to the first
and last edges of the suffix, respectively. If \(\bar d_t\ge 3\), use
Lemma~\ref{lem: 1/3 always achieve} to assign the remaining edges of the suffix.

\smallskip
\noindent\textbf{Case 2:} For each
\(t\in\{X,Y\}\), either \(L_t\neq 2\) or \(\bar L_t\) is even.

This can be proved using the argument for Case~1 by interchanging \(P_t\) and \(\bar P_t\) for \(t\in\{X,Y\}\).

\smallskip
\noindent\textbf{Case 3:} Neither Case~1 nor Case~2 applies.

If Case~1 does not apply, then there exists \(t_1\in\{X,Y\}\)
such that \(\bar L_{t_1}=2\) and \(L_{t_1}\) is odd. If Case~2 does not
apply, there exists \(t_2\in\{X,Y\}\) such that \(L_{t_2}=2\) and
\(\bar L_{t_2}\) is odd. We must have \(t_1\neq t_2\), because if \(t_1=t_2\), then \(\bar L_{t_1}=2\) and \(\bar L_{t_1}\) is odd, which is a contradiction.
After possibly interchanging \(P_t\) and \(\bar P_t\) for \(t\in\{X,Y\}\), we
may assume without loss of generality that
\[
L_X=\bar L_Y=2 \; \text{ and } \; \bar L_X,L_Y\text{ are odd}.
\]
Write
\[
P_X=(s,n_a,X)\; \text{ and } \; \bar P_Y=(s,n_b,Y).
\]
Note that \(n_a\neq n_b\). Otherwise, \(P_X=(s,n_a,X)\) and
\(\bar P_Y=(s,n_b,Y)\) would form a multicast, contradicting the labeling assumption
above.
In the edge-based representation, assign \(m_1\cup m_2\cup m_3\) to
\((s,n_b)\), and assign \(m_3\cup m_4\cup m_5\) to \((s,n_a)\). The overlap
\(m_3\) is realized by the hyperedge \((s,\{n_a,n_b\})\).
Also, assign \(m_4\cup m_5\cup m_6\) to \((n_b,Y)\), and assign
\(m_1\cup m_2\cup m_6\) to \((n_a,X)\).

We next assign resources to \(\bar P_X\) and \(P_Y\). Recall that,
under our labeling assumption, any multicast between paths to different destinations
can occur only between \(P_X\) and \(P_Y\), or between \(\bar P_X\) and
\(\bar P_Y\). Hence, \(\bar P_X\) can share a common prefix only with
\(\bar P_Y=(s,n_b,Y)\), and \(P_Y\) can share a common prefix only with
\(P_X=(s,n_a,X)\). Since \(P_X\) and \(\bar P_Y\) have lengths two, any such
common prefix, if it exists, consists only of the first edge \((s,n_b)\) for
\(\bar P_X\) or \((s,n_a)\) for \(P_Y\), and both these edges were already allocated in the preceding step.

Note that all the four routing paths \(P_X, \bar P_X, P_Y\), and \(\bar P_Y\) have lengths
at least two. Since \(\bar L_X\) and \(L_Y\) are odd, this implies
\(\bar L_X, L_Y \ge 3\). For \(\bar P_X\), if its first edge is \((s,n_b)\),
the unassigned subpath is \(\bar P_X^{n_bX}\), whose length is
\(\bar L_X-1\), which is even and at least two. Otherwise, the entire path
\(\bar P_X\), whose length is \(\bar L_X\), remains unassigned, and this
length is odd and at least three. Similarly, for \(P_Y\), if its first edge is
\((s,n_a)\), the unassigned subpath is \(P_Y^{n_aY}\), whose length is
\(L_Y-1\), which is even and at least two. Otherwise, the entire path \(P_Y\),
whose length is \(L_Y\), remains unassigned, and this length is odd and at
least three.

The following table lists the resources assigned to the first and last edges of
these subpaths for different conditions:
\[
\renewcommand{\arraystretch}{1.15}
\begin{array}{c|c|c|c}
\text{Condition} & \text{Subpath} & \text{First Edge} & \text{Last Edge}\\
\hline
\noalign{\vskip 2pt}
(s,n_b)\notin E(\bar P_X)
& \bar P_X & m_1\cup m_2 & m_3\cup m_4\\
(s,n_b)\in E(\bar P_X)
& \bar P_X^{n_bX} & m_4\cup m_6 & m_3\cup m_5\\
(s,n_a)\notin E(P_Y)
& P_Y & m_4\cup m_5 & m_1\cup m_2\\
(s,n_a)\in E(P_Y)
& P_Y^{n_aY} & m_2\cup m_6 & m_1\cup m_3
\end{array}
\]
If the subpath has length at
least three, use Lemma~\ref{lem: 1/3 always achieve} to assign resources to
its remaining edges.

\vspace{2mm}

In the resource allocations for all Case~1 to Case~3 above, the two resources entering each destination are disjoint.
At every intermediate node, the union of the outgoing resources is disjoint from
the incoming resource. Hence, the one-hop interference constraint is satisfied.

It remains to verify that every cut separating \(s\) from each destination has capacity at least \(5/6\). In the resource allocations for all Case~1 to Case~3, for any \(t\in \{X,Y\}\), for the
two paths \(P_t\) and \(\bar P_t\), every edge on one of them has resource
size at least \(1/2\), and every edge on the other has resource size at least
\(1/3\). Let \(K\) be any cut separating \(s\) from~\(t\).  Since both \(P_t\) and \(\bar P_t\) are \(s\)-\(t\) paths, \(K\) contains at least one crossing edge from each path, where an edge \((u,v)\) is a \emph{crossing edge} of \(K\) if \(u\) lies on the source side of the cut and \(v\) lies on the other side.

Choose one crossing edge from each of \(P_t\) and \(\bar P_t\). First consider the case that two
crossing edges are not both outgoing from \(s\). Then their contribution to the
cut size is at least \(1/2+1/3=5/6\). Next consider the case that
both chosen crossing edges are outgoing from \(s\). Let these two edges be
\((s,v)\) and \((s,\bar v)\). In the edge-based representation, the total
capacity of the hyperedges originating from~\(s\) and crossing \(K\) is the size of the union of
the edge resources on all outgoing edges from~\(s\) that cross \(K\).
This contribution is at least
\[
\left|\bar m_{(s,v)}\cup \bar m_{(s,\bar v)}\right|=\frac56.
\]
Hence, every cut separating \(s\) from \(t\) has capacity at least \(5/6\).

Since this holds for both \(t=X\) and \(t=Y\), the constructed allocation
achieves a multicast rate at least \(5/6\). Therefore \(C\ge 5/6\), and hence
\(5/6\le C\le 1\).
\end{proof}

We next prove that, in the two-destination case, the existence of a routing subgraph guarantees a \(3/4\) lower bound for the network capacity.

\begin{theorem}\label{Theo: Lower Bound of Two destination Case}
    If \(G_0\) has two destinations and contains a routing subgraph, then
\[
    \frac{3}{4}\le C\le 1.
\]
\end{theorem}

\begin{remark}
Theorem~\ref{Theo: Lower Bound of Two destination Case} asserts that if \(G_0\) has two destinations and contains a routing subgraph, then \(C\geq 3/4\). If \(G_0\) contains a routing subgraph with no intersection node, then Theorem~\ref{thm:two-dest-intersection-free-five-six} asserts that \(C\geq 5/6\), which is a tighter lower bound.
\end{remark}

\begin{proof}[Proof of Theorem~\ref{Theo: Lower Bound of Two destination Case}]
Let \(\mathcal{T}=\{X,Y\}\).
Since \(G_0\) contains a routing subgraph, it contains two disjoint routing paths from \(s\) to each of \(X\) and \(Y\).
By Corollary~\ref{cor:intersection-free-or-butterfly}, \(G_0\) contains a routing graph \(G_r\subseteq G_0\) such that either \(G_r\) contains no intersection node, or \(G_r\) is a butterfly-like network.

It is sufficient to construct a feasible resource allocation on \(G_r\) that gives both destinations a mincut of size at least \(3/4\).
Such an allocation can be extended to \(G_0\) by assigning zero resource to all the hyperedges outside \(G_r\).
For any destination \(t\in\{X,Y\}\), by restricting an \(s\)-\(t\) cut of \(G_0\) to \(G_r\), the cut becomes an \(s\)-\(t\) cut of \(G_r\).
Hence, the capacity of this \(s\)-\(t\) cut in \(G_0\) is at least the capacity of the corresponding \(s\)-\(t\) cut in \(G_r\).

If \(G_r\) contains no intersection node, then Theorem~\ref{thm:two-dest-intersection-free-five-six} gives an allocation on \(G_r\) with a mincut of size at least \(5/6\) for both destinations.
Thus the desired \(3/4\) lower bound follows in this case.

It remains to consider the case where \(G_r\) is a butterfly-like network.
First, partition the total network resource $[0,1]$ into four equal, non-overlapping intervals:
$m_1=[0,\tfrac{1}{4})$,
$m_2=[\tfrac{1}{4},\tfrac{1}{2})$,
$m_3=[\tfrac{1}{2},\tfrac{3}{4})$, and
$m_4=[\tfrac{3}{4},1]$.
Our goal is to assign subsets of $[0,1]$, constructed from these four intervals, to edges in the edge-based representation such that the one-hop interference constraint is satisfied.
In this proof, assigning a resource to an edge $(u,v)$ means assigning the resource as the induced edge resource $\bar m_{(u,v)}$.

Since \(G_r\) is butterfly-like, it comprises three multicast nodes \(A\), \(B\), \(D\) and an intersection node \(I\), as illustrated in Figure~\ref{fig: example of butterfly-like network}. Refer to Figure~\ref{fig: example of butterfly-like network} for the notations \(a_i,b_i,\ldots\).

We define the routing paths on such a graph as follows: let $P_X$ and $P_Y$ denote the paths connecting to $X$ and $Y$ via nodes $A$ and $B$, respectively. Similarly, let $\PXb$ and $\PYb$ denote the paths connecting to $X$ and $Y$ that pass through the intersection node $I$, respectively.

We allocate $m_1 \cup m_2$ to the odd-indexed edges and $m_3 \cup m_4$ to the even-indexed edges of $P_X$. Similarly, we allocate $m_1 \cup m_3$ to the odd-indexed edges and $m_2 \cup m_4$ to the even-indexed edges of $P_Y$.

Note that $\bar{m}_{(e_{n_e},X)}\in\{m_1\cup m_2,\;m_3\cup m_4\}$ and
$\bar{m}_{(f_{n_f},Y)}\in\{m_1\cup m_3,\;m_2\cup m_4\}$.
Let $m_{\mathrm{free}}\in\{m_1,m_2,m_3,m_4\}$ denote the \emph{unique} interval that is disjoint with both
$\bar{m}_{(e_{n_e},X)}$ and $\bar{m}_{(f_{n_f},Y)}$, i.e.,
\[
m_{\mathrm{free}}\cap \bar{m}_{(e_{n_e},X)}=\emptyset
\quad\text{and}\quad
m_{\mathrm{free}}\cap \bar{m}_{(f_{n_f},Y)}=\emptyset.
\]
Equivalently,
\[
m_{\mathrm{free}} = [0,1]\setminus\bigl(\bar{m}_{(e_{n_e},X)}\cup \bar{m}_{(f_{n_f},Y)}\bigr).
\]
For example, if $\bar{m}_{(e_{n_e},X)}=m_3\cup m_4$ and $\bar{m}_{(f_{n_f},Y)}= m_2 \cup m_4$, then $m_{\mathrm{free}} = [0,1]\setminus\bigl((m_3\cup m_4)\cup (m_2 \cup m_4)\bigr)=m_1$.

For the first edge of $\PYb^{AI}$ and the first edge of $\PXb^{BI}$, i.e., $(A,c_1)$ and $(B,d_1)$, respectively, choose
\[
\bar{m}_{(A,c_1)} \in \{m_1,m_2,m_3,m_4\}\setminus\{m_{\mathrm{free}}\}
\]
and
\[
\bar{m}_{(B,d_1)} \in \{m_1,m_2,m_3,m_4\}\setminus\{m_{\mathrm{free}}\},
\]
such that
\[
\bar{m}_{(A,c_1)} \subseteq \bar{m}_{(a_{n_a}, A)}^\mathrm{c} \quad \bar{m}_{(B,d_1)} \subseteq \bar{m}_{(b_{n_b}, B)}^\mathrm{c}
\]
and
\[
\bar{m}_{(A,c_1)} \cap \bar{m}_{(B,d_1)} = \emptyset.
\]
This is always possible because $\bar{m}_{(a_{n_a}, A)}^\mathrm{c}$ and $\bar{m}_{(b_{n_b}, B)}^\mathrm{c}$ each consist of two intervals from $\{m_1,\allowbreak m_2,\allowbreak m_3,\allowbreak m_4\}$ and overlap in exactly one of these intervals. If $m_{\mathrm{free}}$ is this common interval, we let $\bar{m}_{(A, c_1)}$ and $\bar{m}_{(B, d_1)}$ be the other interval in $\bar{m}_{(a_{n_a}, A)}^\mathrm{c}$ and $\bar{m}_{(b_{n_b}, B)}^\mathrm{c}$, respectively. If $m_{\mathrm{free}}$ is not this common interval, then
\begin{itemize}
    \item either $m_{\mathrm{free}} \subseteq \bar{m}_{(a_{n_a}, A)}^\mathrm{c}$ or $m_{\mathrm{free}} \subseteq \bar{m}_{(b_{n_b}, B)}^\mathrm{c}$; or
    \item $m_{\mathrm{free}} \nsubseteq \bar{m}_{(a_{n_a}, A)}^\mathrm{c}$ and $m_{\mathrm{free}} \nsubseteq \bar{m}_{(b_{n_b}, B)}^\mathrm{c}$.
\end{itemize}
In either case, it's not difficult to see that it is possible to choose $\bar{m}_{(A,c_1)}$ and $\bar{m}_{(B,d_1)}$ as prescribed. The details are omitted here.
If the length of subpath $\PYb^{AI}$ is 1, then all edges on $\PYb^{AI}$ are already allocated. Otherwise, choose
\[
\bar{m}_{(c_{n_c}, I)} \in \{m_1,m_2,m_3,m_4\}\setminus\{m_{\mathrm{free}},\, \bar{m}_{(A,c_1)},\, \bar{m}_{(B,d_1)}\}
\]
for the edge $(c_{n_c}, I)$, the last edge of $\PYb^{AI}$.

If the length of subpath $\PXb^{BI}$ is 1, then all edges on the subpath are already allocated. Otherwise, consider
$(d_{n_d},I)$, the last edge of $\PXb^{BI}$, and proceed as follows:
\begin{itemize}
    \item If the length of $\PYb^{AI}$ is 1 (so $(A,c_1)=(A,I)$ is incident to $I$), allocate
    \[
    \bar{m}_{(d_{n_d}, I)} \in \{m_1,m_2,m_3,m_4\}\setminus\{m_{\mathrm{free}},\, \bar{m}_{(A,c_1)},\, \bar{m}_{(B,d_1)}\}
    \]
    to ensure that $\bar{m}_{(d_{n_d}, I)}$ is disjoint with the resource used by the edge incident to $I$ on $\PYb^{AI}$.

    \item If the length of $\PYb^{AI}$ is greater than one (so $(A,c_1)$ is \emph{not} incident to $I$), set
    \[
    \bar{m}_{(d_{n_d}, I)} = \bar{m}_{(A,c_1)}.
    \]
    Note that by construction,
    $\bar{m}_{(c_{n_c}, I)} \cap \bar{m}_{(d_{n_d}, I)}=\emptyset$.
\end{itemize}

Next, allocate $m_{\mathrm{free}}$ to the last edge of $\PXb$ and $\PYb$, i.e., $(g_{n_g}, X)$ and
$(h_{n_h}, Y)$. If the length of $\PXb^{IX}$ is 1 (in this case $I=D$), then all edges on the subpath are already allocated. Otherwise, the first
edge on $\PXb^{IX}$ is $(I,g_1)$ if $I=D$ and is $(I,i_1)$ if $I\neq D$. For the former case, choose
\[
\bar{m}_{(I, g_1)} \in \{m_1,m_2,m_3,m_4\}\setminus\{m_{\mathrm{free}},\, \bar{m}_{(c_{n_c},I)},\, \bar{m}_{(d_{n_d},I)}\}.
\]
For the latter case, choose
\[
\bar{m}_{(I, i_1)} \in \{m_1,m_2,m_3,m_4\}\setminus\{m_{\mathrm{free}},\, \bar{m}_{(c_{n_c},I)},\, \bar{m}_{(d_{n_d},I)}\}
\]
and
\[
\bar{m}_{(i_{n_i}, D)} \in \{m_1,m_2,m_3,m_4\}\setminus\{m_{\mathrm{free}},\, \bar{m}_{(I, i_1)}\},
\]
if $n_i \neq 0$.
The allocation for $\PYb^{IY}$ is analogous.

For the remaining edges in the edge-based representation, if any, Lemma~\ref{lem: 1/3 always achieve} guarantees the existence of a valid resource allocation scheme allocating an interval of size $1/4$ to each such edge.

This completes the resource allocation for this case, where the one-hop interference constraint is satisfied, and both destinations have a mincut of size at least \(3/4\).
Therefore, \(C\ge 3/4\).
The upper bound \(C\le 1\) follows from Theorem~\ref{them: C<=1}.
Hence, \(3/4\le C\le 1\).
\end{proof}

In the two-destination case, assume that both destinations are reachable from \(s\) and that every routing path from \(s\) to each destination has length at least two. Then by Theorem~\ref{thm: two paths necessary} and Theorem~\ref{Theo: Lower Bound of Two destination Case}, we arrive at the following dichotomy:
\begin{itemize}
    \item if \(G_0\) does not contain a routing subgraph, then \(C=1/2\);
    \item if \(G_0\) contains a routing subgraph, then \(3/4 \le C\le 1\).
\end{itemize}
Rather unexpectedly, under this setting, the network capacity cannot lie between \(1/2\) and \(3/4\).

The preceding results also show the benefit of path redundancy beyond the minimum required for \(C>1/2\). In the general two-destination case, where we only assume two disjoint routing paths from \(s\) to each destination (which may contain an intersection node), Theorem~\ref{Theo: Lower Bound of Two destination Case} gives
\[
    \frac{3}{4}\le C\le 1.
\]
In contrast, if one destination admits three or more disjoint routing paths while the other admits at least two, then Theorem~\ref{theo: 2-and-3 paths} guarantees an intersection-free routing subgraph. Hence, Theorem~\ref{thm:two-dest-intersection-free-five-six} gives the stronger guarantee
\[
    \frac{5}{6}\le C\le 1.
\]
Furthermore, if the extracted intersection-free routing subgraph satisfies the length-one or same-parity condition in Theorem~\ref{thm:rate-1-two-dest-intersection-free}, then \(C=1\). Thus, a single additional disjoint routing path not only lifts the guaranteed lower bound from \(3/4\) to \(5/6\), but also makes the full-rate condition in Theorem~\ref{thm:rate-1-two-dest-intersection-free} applicable.

\subsection{Upper Bound for Butterfly-Like Networks}
In Theorem~\ref{them: C<=1}, we established the universal upper bound \(C \le 1\) for a general network under the one-hop interference model. With certain additional knowledge on the structure of the network, we can determine in Theorem~\ref{thm:rate-1-two-dest-intersection-free} and Theorem~\ref{thm:sum_rate_bound} the exact value of \(C\). We also proved in Theorem~\ref{Theo: Lower Bound of Two destination Case} that if \(G_0\) has two destinations and contains a routing subgraph, then \(3/4 \le C \le 1\).

In this subsection, we further explore this line of thought. We prove in the next theorem that for the special case of butterfly-like networks, the upper bound on \(C\) can be further tightened.

\begin{theorem}\label{Them: Upper Bound of Two destination}
If \(G_0\) is a butterfly-like network, then
\[
    \frac{3}{4} \le C\le \frac{5}{6}.
\]
\end{theorem}

The proof of the upper-bound part of this theorem is deferred to Appendix~\ref{Appendix: Proofs for 5/6 upper bound}. The lower bound follows immediately from Theorem~\ref{Theo: Lower Bound of Two destination Case} because a butterfly-like network evidently contains a routing subgraph. Also note that Theorem~\ref{thm:two-dest-intersection-free-five-six} does not apply to a butterfly-like network because such a network has only one pair of disjoint routing paths to each destination, and hence every routing subgraph contains its unique intersection node \(I\).

\begin{corollary}
\label{cor:multi-dest-butterfly-upper}
Let \(G_0\) be a graph with destination set \(\mathcal{T}\) in which there exist two destinations \(t_i,t_j\in \mathcal{T}\) such that
the graph obtained by deleting all destinations in
\(\mathcal{T}\setminus\{t_i,t_j\}\) and their incident edges is a
butterfly-like network. Then the
network capacity of \(G_0\) is at most
\(5/6\).
\end{corollary}

\begin{proof}
Let \(G_{ij}\) be the graph obtained from \(G_0\) by deleting all
destinations in \(\mathcal{T}\setminus\{t_i,t_j\}\) and their
incident edges. Let \(C\) and \(C_{ij}\) denote the network capacities
of \(G_0\) and \(G_{ij}\), respectively.

Consider any rate \(R\) achievable in \(G_0\). Then there exists a
resource allocation scheme on \(G_0\) that satisfies the requirement of
every destination in \(\mathcal{T}\). After deleting the destinations
in \(\mathcal{T}\setminus\{t_i,t_j\}\) and their incident edges, this
scheme induces a feasible resource allocation scheme on \(G_{ij}\) for
the two destinations \(t_i\) and \(t_j\) that achieve rate \(R\).\footnote{Here we invoke the assumption that a destination has no output edges.} Hence, every rate achievable
in \(G_0\) is also achievable in \(G_{ij}\), which implies
\[
C\le C_{ij}.
\]
Since \(G_{ij}\) is a butterfly-like network,
Theorem~\ref{Them: Upper Bound of Two destination} gives
\[
C_{ij}\le \frac{5}{6}.
\]
Therefore,
\[
C\le \frac{5}{6}.
\]
\end{proof}

\begin{figure}[t]
\centering
\includegraphics[width=0.75\linewidth]{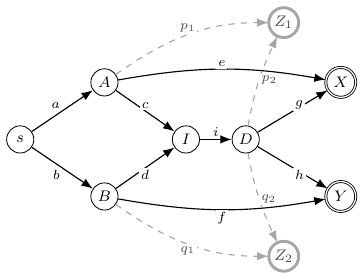}
\caption{A four-destination network satisfying Corollary~\ref{cor:multi-dest-butterfly-upper}. The dashed edges are precisely the edges incident to \(Z_1\) or \(Z_2\).}
\label{fig:multi-dest-butterfly-corollary}
\end{figure}

Figure~\ref{fig:multi-dest-butterfly-corollary} gives an
example illustrating Corollary~\ref{cor:multi-dest-butterfly-upper}. Let \(G_0\)
be the network in the figure, whose destination set is
\(\mathcal{T}=\{X,Y,Z_1,Z_2\}\). Taking \(t_i=X\) and \(t_j=Y\), the
graph obtained by deleting the destinations \(Z_1\) and \(Z_2\) and their
incident edges, which are dashed, is exactly the
two-destination butterfly-like network indicated by the solid edges.
Hence, the network capacity of \(G_0\) is at most \(5/6\).

\section{Tightness of the \texorpdfstring{$5/6$}{5/6} Bound for Butterfly-Like Networks}\label{Sec: Conditions for Achieving the 5/6 Bound}

Having established the \(5/6\) upper bound for butterfly-like networks, we now study its tightness.
In this section, we obtain a complete characterization for a butterfly-like network to achieve capacity \(5/6\) (Theorem~\ref{thm:butterfly_5_6_characterization}).
We first derive edgewise conditions that any $5/6$-achieving allocation on such a network must satisfy.

\begin{theorem}
\label{thm:edgewise_5_6}
Consider the butterfly-like networks in Figure~\ref{fig: example of butterfly-like network}. For a resource allocation scheme $M$ that can achieve network capacity \(5/6\), the following conditions must hold for both the cases \(I \neq D\) and \(I = D\):
\begin{enumerate}
    \item[i)] For every edge $\epsilon$ on subpaths \(a\), \(b\), \(e\), \(f\), \(|\bar{m}_\epsilon|=1/2\).
    \item[ii)] For every edge $\epsilon$ on subpaths \(c\), \(d\), \(g\), \(h\) (and \(i\) if \(I \neq D\)), \(|\bar{m}_\epsilon|\ge 1/3\).
\end{enumerate}
\end{theorem}

\begin{proof}
See Appendix~\ref{Appendix: Proof of the capacity necessary conditions}.
\end{proof}

Besides the edge capacities, the structural properties of the subpaths, specifically their lengths and parities, must satisfy certain conditions to achieve network capacity $5/6$.
These necessary conditions are presented in Theorem~\ref{thm:nec_struct_5_6_contracted}.
In this section and the corresponding proofs, we identify resource sets that differ only on a set of Lebesgue measure zero. We first prove the following lemma that will be invoked repeatedly.

\begin{lemma}\label{lem:alternation}
Under the one-hop interference model, let \(P = (n_0, n_1, \dots, n_l)\) be a directed path
such that $|\bar{m}_{(n_{k-1},n_{k})}|=1/2$ for all $1\leq k \leq l$.
Let \(S := \bar{m}_{(n_0,n_1)}\). Then
\[
\bar{m}_{(n_{k-1},n_k)} =
\begin{cases}
S, & \text{if } k \text{ is odd}\\[4pt]
S^{\mathrm c}, & \text{if } k \text{ is even}.
\end{cases}
\]
\end{lemma}

\begin{proof}
At each intermediate node \(n_k\) (\(1\le k\le l-1\)), the one-hop interference constraint requires
\(\bar{m}_{(n_{k-1},n_k)}\cap\bar{m}_{(n_k,n_{k+1})}=\emptyset\).
Since both sets are subsets of \([0,1]\) with size equal to $1/2$, they must be complementary, i.e.,
\(\bar{m}_{(n_k,n_{k+1})}=\bar{m}_{(n_{k-1},n_k)}^{\mathrm c}\).
The result then follows by induction on~\(k\).
\end{proof}

\begin{theorem}\label{thm:nec_struct_5_6_contracted}
Consider a butterfly-like network with $I=D$.
If the network achieves capacity $5/6$, then the following conditions hold:
\begin{enumerate}
    \item $n_g>0$ or $n_h>0$, if $n_a+n_e$ and $n_b+n_f$ have the same parity;
    \item $n_c>0$ or $n_g>0$, if $n_e$ is odd;
    \item $n_d>0$ or $n_h>0$, if $n_f$ is odd;
    \item $n_c\neq 1$, if $n_e$ is even, $n_a$ and $n_b$ have the same parity, and $n_d=n_g=0$;
    \item $n_g\neq 1$, if $n_e$ is even, $n_a$ and $n_b$ have different parities, and $n_c=n_d=0$;
    \item $n_d\neq 1$, if $n_f$ is even, $n_a$ and $n_b$ have the same parity, and $n_c=n_h=0$;
    \item $n_h\neq 1$, if $n_f$ is even, $n_a$ and $n_b$ have different parities, and $n_c=n_d=0$.
\end{enumerate}
\end{theorem}

\begin{remark}
    Although the conditions~1) to 7) in Theorem~\ref{thm:nec_struct_5_6_contracted} are necessary conditions for achieving capacity $5/6$, it turns out that they together form a sufficient condition. This will be discussed at the end of this section.
\end{remark}

\begin{corollary}\label{cor:nec_struct_5_6_noncontracted}
Consider a butterfly-like network with \(I\neq D\). Let
\[
n_g' := n_g+n_i+1
\;\; \text{and} \;\;
n_h' := n_h+n_i+1.
\]
Then \(n_g'\) and \(n_h'\) are exactly the numbers of intermediate nodes
on the routing paths from \(I\) to \(X\) and from \(I\) to \(Y\), respectively.
If there exists a resource allocation scheme \(M\) such that \(C(M)= 5/6\),
then the conditions in Theorem~\ref{thm:nec_struct_5_6_contracted}
remain necessary upon replacing \(n_g\) and \(n_h\) by \(n_g'\) and \(n_h'\),
respectively.
\end{corollary}

The proofs of Theorem~\ref{thm:nec_struct_5_6_contracted} and
Corollary~\ref{cor:nec_struct_5_6_noncontracted} are deferred to
Appendices~\ref{Appendix: Proof of thm:nec_struct_5_6_contracted}
and~\ref{Appendix: Proof of cor:nec_struct_5_6_noncontracted}, respectively.

In Theorem~\ref{thm:nec_struct_5_6_contracted} and Corollary~\ref{cor:nec_struct_5_6_noncontracted}, we have already presented the necessary conditions for achieving network capacity $5/6$. Next, we assert that the network capacity is $5/6$ for every instance of a butterfly-like network that satisfies conditions 1) to 7) of Theorem~\ref{thm:nec_struct_5_6_contracted}. To establish this, we present the following theorem, which shows that only finitely many reduced butterfly-like configurations need to be examined for the sufficiency proof.

\begin{theorem}
\label{thm:reduction_5_6}
Let $G_0$ be a butterfly-like network as shown in Fig.~\ref{fig: example of butterfly-like network}, and let a graph $G^{(r)}$ be
obtained from $G_0$ by setting
$n_q^{(r)} = n_q \bmod 2$ for each outer subpath $q\in\{a,b,e,f\}$
and
$n_q^{(r)} = \min\{n_q,\,2\}$ for each inner subpath~$q$,
where $q\in \{c,d,g,h\}$ if $I=D$ and $q\in \{c,d,g,h,i\}$
if $I\neq D$.
If\, $G^{(r)}$ admits a valid resource allocation scheme
$M^{(r)}$ with $C(M^{(r)})=5/6$ in which every
edge on the inner subpaths carries resource of size $1/3$, then $G_0$ also achieves
capacity~$5/6$.
\end{theorem}

\begin{proof}

We will construct a valid resource allocation scheme $M$ on $G_0$ that agrees with
$M^{(r)}$ on all the edges incident to the nodes
$s,A,B,I,X,Y$ (and $D$ when $I\neq D$).

\smallskip
\noindent\textbf{Outer subpaths.}
By Theorem~\ref{thm:edgewise_5_6}, every edge on the outer subpaths
$a,b,e,f$ in $M^{(r)}$ carries resource of size $1/2$.
By Lemma~\ref{lem:alternation}, the resource allocation alternates
between a set $S$ and its complement $S^{\mathrm c}$ along each such
subpath. Since $n_q$ and $n_q^{(r)}$ share the same parity,
extending the alternating pattern from $G^{(r)}$ to $G_0$
preserves the resource on both the boundary edges of each outer subpath.

\smallskip
\noindent\textbf{Inner subpaths.}
Consider an inner subpath $q$, where $q\in \{c,d,g,h\}$ if $I=D$ and $q\in \{c,d,g,h,i\}$
if $I\neq D$.
If $n_q\le 2$, then $n_q^{(r)}=n_q$ and the subpaths in $G_0$ and $G^{(r)}$ are identical; no modification is needed.
If \(n_q\ge 3\), then the subpath in \(G_0\) contains at least four edges.
Since \(n_q^{(r)}=2\), the corresponding subpath in
\(G^{(r)}\) has distinct first and last edges, and in \(M^{(r)}\)
both carry resource of size \(1/3\). We assign to the first and the last edges of the subpath in \(G_0\) the same resources as on the corresponding first and last edges in \(M^{(r)}\). Applying Lemma~\ref{lem: 1/3 always achieve} with \(\alpha=1/3\) then yields a valid allocation on the whole subpath in \(G_0\) that assigns resource of size \(1/3\) to every edge.

\smallskip
\noindent\textbf{Capacity.}
Let \(H\) and \(H^{(r)}\) be the hypergraphs corresponding to \(G_0\) and \(G^{(r)}\), respectively, (cf. Sec.~\ref{Sec: System model}). All cuts considered in this part are cuts in \(H\) and \(H^{(r)}\). We use the edge-based representation only as a convenient way to express the size of such cuts. More precisely, for a fixed tail node \(u\), if \(v_1\)\ and \(v_2\) are the head nodes of the outgoing edges from \(u\) that lie on the other side of a cut, then the total capacity of the hyperedges originating from \(u\) and crossing the cut is exactly
\[
|\bar{m}_{(u,v_1)}\cup\bar{m}_{(u,v_2)}|.
\]

Consider a fixed destination \((X\) or \(Y)\). Let \(K=\{\mathcal{N}_s,\mathcal{N}\setminus \mathcal{N}_s\}\) be any cut in \(H\) separating \(s\) from the destination. We define a corresponding cut \(\{\mathcal{N}_s^{(r)},\mathcal{N}^{(r)}\setminus \mathcal{N}_s^{(r)}\}\) of \(H^{(r)}\) as follows. For the nodes \(s\), \(A\), \(B\), \(I\), \(X\), \(Y\) (and \(D\) when \(I\neq D\)), the node belongs to \(\mathcal{N}_s^{(r)}\) if and only if it belongs to \(\mathcal{N}_s\) in \(H\). On each reduced subpath in $G^{(r)}$, an intermediate node belongs to \(\mathcal{N}_s^{(r)}\) if and only if the last node on the original subpath in \(H\) belongs to \(\mathcal{N}_s\). Let \(K^{(r)}\) be the induced cut in \(H^{(r)}\).

With this construction, for any reduced subpath in \(H^{(r)}\), its intermediate nodes and its last node always belong to the same side of the partition. Consequently, no hyperedge originating from an intermediate node of a reduced subpath can be in the cut \(K^{(r)}\). By Definition~\ref{def: cut and cutset}, a hyperedge \((u,V)\) belongs to the cutset of \(K^{(r)}\) if and only if \(u\in\mathcal{N}_s^{(r)}\) and at least one node in \(V\) lies outside \(\mathcal{N}_s^{(r)}\).

Now fix a node \(u\) among \(s\), \(A\), \(B\), and \(I\) (and among \(s\), \(A\), \(B\), \(I\), and \(D\) when \(I\neq D\)). Since the network is butterfly-like, at most two subpaths start from \(u\). Let \(v_1\) and \(v_2\) (if present) be the second nodes of these reduced subpaths in \(H^{(r)}\), with \(v_1\notin\mathcal{N}_s^{(r)}\) whenever possible. If \(u \notin \mathcal{N}_s^{(r)}\), or if all such nodes are in \(\mathcal{N}_s^{(r)}\), then no hyperedge originating from \(u\) is in \(K^{(r)}\), and the contribution of node \(u\) to the size of \(K^{(r)}\) is zero. Otherwise, let \(\bar{m}_1\) and \(\bar{m}_2\) denote the edge-based resources \(\bar{m}_{(u,v_1)}\) and \(\bar{m}_{(u,v_2)}\) assigned in \(M^{(r)}\), respectively, with the convention that \(\bar{m}_2=\emptyset\) if there is only one such subpath or if \(v_2 \in \mathcal{N}_s^{(r)}\).

By the definition of the edge-based representation, the sum of the capacities of all hyperedges originating from \(u\) and crossing \(K^{(r)}\) is exactly the size of the union of their corresponding edge-based sets. Thus, the cut size contributed by hyperedges originating from node \(u\) in \(H^{(r)}\) is exactly
\[
|\bar{m}_1 \cup \bar{m}_2|.
\]

Now consider the corresponding original subpaths in \(H\). For each such subpath starting at \(u\) and ending outside \(\mathcal{N}_s\), select the first edge that leaves \(\mathcal{N}_s\).
\begin{itemize}
    \item If all selected edges originate from \(u\), the hyperedges covering them contribute exactly \(|\bar{m}_1 \cup \bar{m}_2|\) to the size of \(K\), counting each hyperedge only once.
    \item Otherwise, the selected edges have distinct tail nodes, and the hyperedges covering them contribute \(|\bar{m}_1| + |\bar{m}_2|\) to the size of \(K\).
\end{itemize}

Since \(|\bar{m}_1| + |\bar{m}_2| \ge |\bar{m}_1 \cup \bar{m}_2|\) always holds, the hyperedges belonging to the original subpaths in \(H\) contribute at least
\[
|\bar{m}_1 \cup \bar{m}_2|
\]
to the size of \(K\).

Applying the same argument to each of the nodes \(s\), \(A\), \(B\), \(I\) (and \(D\) when \(I\neq D\)), we obtain that the cut size of \(K\) in \(H\) is at least the size of the corresponding cut \(K^{(r)}\) in \(H^{(r)}\). Since \(C(M^{(r)})=5/6\), every cut in \(H^{(r)}\) has size at least \(5/6\). Hence, every cut in \(H\) also has size at least \(5/6\), so \(C(M)\ge 5/6\). Combining this with the previously established upper bound \(C\le 5/6\), we conclude that \(C(M)=5/6\).
\end{proof}

\begin{prop}\label{prop:reduction_preserves_structural_conditions}
The network \(G_0\) satisfies conditions~1) to 7) in
Theorem~\ref{thm:nec_struct_5_6_contracted} when \(I=D\), with the replacement in
Corollary~\ref{cor:nec_struct_5_6_noncontracted} when \(I\neq D\), if and only
if \(G^{(r)}\) satisfies the same conditions.
\end{prop}

\begin{proof}
For outer subpath \(q\in\{a,b,e,f\}\), the reduction sets
\(n_q^{(r)}=n_q\bmod 2\). Hence, the parity of \(n_a\), \(n_b\), \(n_e\), and \(n_f\) is
preserved.
For the inner subpaths \(p \in \{c,d,g,h\}\), the reduction sets \(n_p^{(r)}=\min\{n_p,2\}\). Hence,
for each such \(p\), the validities of the conditions \(n_p=0\), \(n_p>0\), and \(n_p\neq 1\)
are preserved. Then it can readily be checked that conditions~1) to 7) in Theorem~\ref{thm:nec_struct_5_6_contracted} are satisfied by \(G_0\) if and only if they are satisfied by \(G^{(r)}\).

It remains to consider the case \(I \neq D\), with the replacement in Corollary~\ref{cor:nec_struct_5_6_noncontracted} for conditions~1) to 7) in Theorem~\ref{thm:nec_struct_5_6_contracted}.
In this case,
\begin{equation}\label{eq: G^r and G_0}
n_g' = n_g+n_i+1,\quad n_h' = n_h+n_i+1.
\end{equation}
Define \(n_g^{(r)\prime}\) and \(n_h^{(r)\prime}\) analogously for
\(G^{(r)}\), i.e.,
\begin{equation}\label{eq: reduced-prime-parameters}
n_g^{(r)\prime}=n_g^{(r)}+n_i^{(r)}+1,
\quad
n_h^{(r)\prime}=n_h^{(r)}+n_i^{(r)}+1.
\end{equation}
 Since
\[
\begin{aligned}
n_g'=1
&\quad\Longleftrightarrow\quad n_g=n_i=0\\
&\quad\Longleftrightarrow\quad n_g^{(r)}=n_i^{(r)}=0\\
&\quad\Longleftrightarrow\quad n_g^{(r)\prime}=1,
\end{aligned}
\]
the condition \(n_g'\neq 1\) is preserved by the reduction. The same argument applies to
\(n_h'\). Moreover, we see from \eqref{eq: G^r and G_0} and
\eqref{eq: reduced-prime-parameters} that \(n_g'\), \(n_h'\),
\(n_g^{(r)\prime}\), and \(n_h^{(r)\prime}\) are all positive. Therefore, it can readily be checked that the corresponding conditions~1) to 7), after the replacement in Corollary~\ref{cor:nec_struct_5_6_noncontracted}, are satisfied by \(G_0\) if and only if they are satisfied by \(G^{(r)}\).
\end{proof}

Since \(G^{(r)}\) satisfies \(n_a,n_b,n_e,n_f\in\{0,1\}\) and
\(n_c\), \(n_d\), \(n_g\), and \(n_h\) (and \(n_i\), if \(I\neq D\)) take values in
\(\{0,1,2\}\), only finitely many reduced configurations need to be examined.
By Theorem~\ref{thm:reduction_5_6} and Proposition~\ref{prop:reduction_preserves_structural_conditions}, it is
sufficient to verify that every reduced configuration satisfying conditions~1) to 7)
of Theorem~\ref{thm:nec_struct_5_6_contracted}, with the replacement in
Corollary~\ref{cor:nec_struct_5_6_noncontracted} when \(I\neq D\), achieves
rate \(5/6\) using an allocation that assigns resource of size \(1/3\) to every inner edge. In the case \(I=D\), there are \(2^4\cdot 3^4\) configurations; in the case \(I\neq D\), the additional subpath \(i\) gives a total of \(2^4\cdot 3^5\) configurations.
For each reduced configuration, we solve the linear program in \eqref{eq:matching-lp}, with the additional constraints
\[
\sum_{\substack{(u,V)\in\mathcal E_H\\v\in V}}C_{(u,V)}=\frac13
\]
for every directed edge \((u,v)\) on subpaths \(c,d,g,h\), and on subpath \(i\) when \(I\ne D\).

The inner-edge equalities impose the resource sizes required by Theorem~\ref{thm:reduction_5_6}. Let $R_{\mathrm{LP}}(G^{(r)})$ denote the optimal value of this restricted linear program. Since these equalities restrict the feasible allocations, $R_{\mathrm{LP}}(G^{(r)})\leq C$, where $C$ is the capacity of $G^{(r)}$. The upper bound for butterfly-like networks in Theorem~\ref{Them: Upper Bound of Two destination} gives $C\leq5/6$. Consequently, a feasible solution of this restricted linear program with $R=5/6$ establishes $R_{\mathrm{LP}}(G^{(r)})=C=5/6$ and supplies the allocation required by the reduction theorem. The finite verification therefore consists of solving this restricted linear program for the reduced configurations and testing whether rate $5/6$ is attained.

The exhaustive verification shows that every reduced configuration satisfying the corresponding structural conditions achieves \(C=5/6\). The verification procedure and its implementation are provided in the online supplement~\cite{CaiYeungOnlineSupplement}. Hence, conditions~1) to 7) together indeed form a sufficient condition.

Theorem~\ref{thm:nec_struct_5_6_contracted} and
Corollary~\ref{cor:nec_struct_5_6_noncontracted} give the corresponding
necessary structural conditions for the cases \(I=D\) and \(I\neq D\),
respectively. For sufficiency, Theorem~\ref{thm:reduction_5_6} shows that we only need to verify achievability on the reduced graph \(G^{(r)}\). The exhaustive linear-program verification
above checks all such reduced configurations and shows that every configuration
satisfying the corresponding structural conditions achieves rate \(5/6\).
Together with the necessity results, this gives the following complete characterization
for butterfly-like networks.
\begin{theorem}\label{thm:butterfly_5_6_characterization}
For a butterfly-like network, the capacity is equal to $5/6$ if and only if the structural conditions in Theorem~\ref{thm:nec_struct_5_6_contracted} (\(I=D\)) or Corollary~\ref{cor:nec_struct_5_6_noncontracted} (\(I\neq D\)) hold.
\end{theorem}

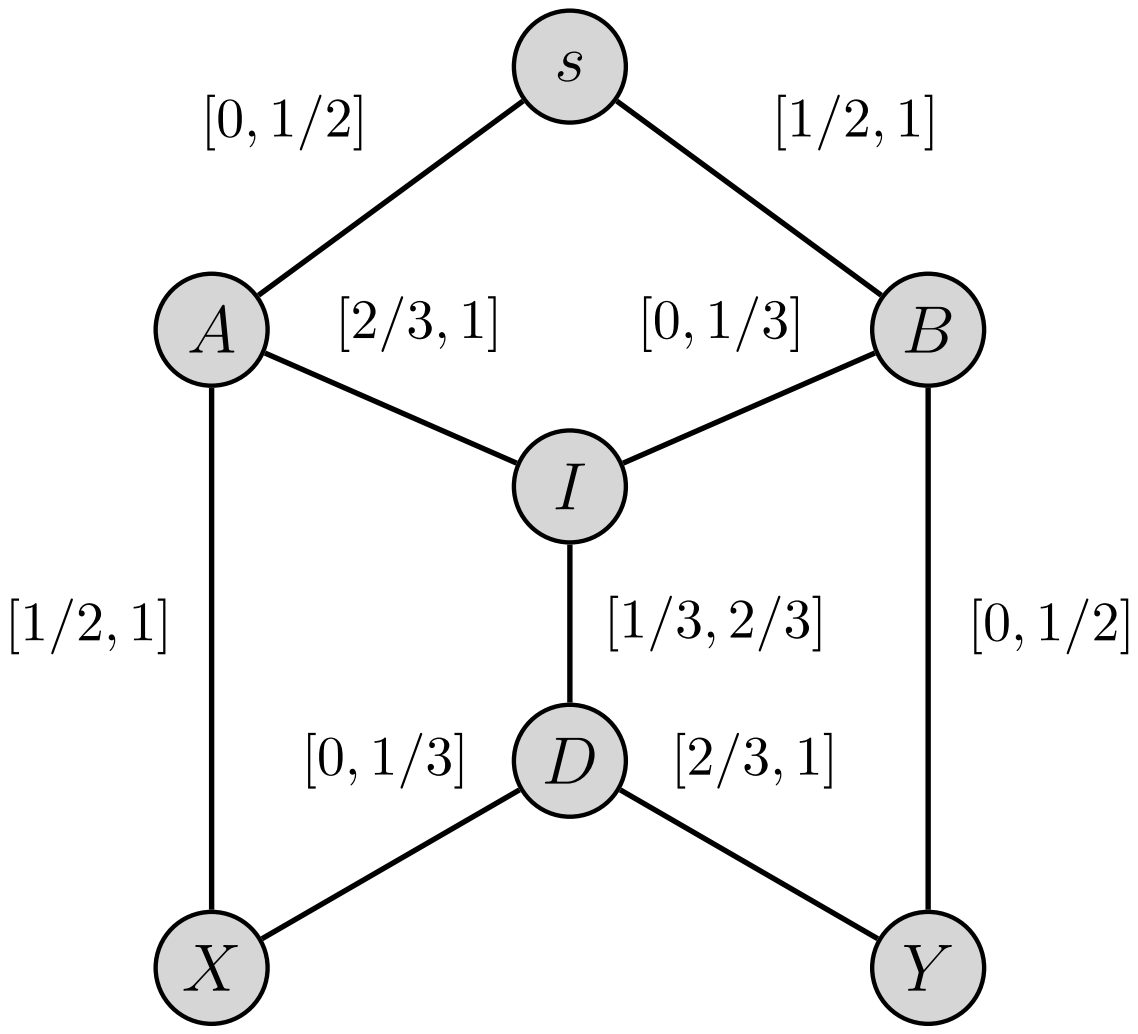
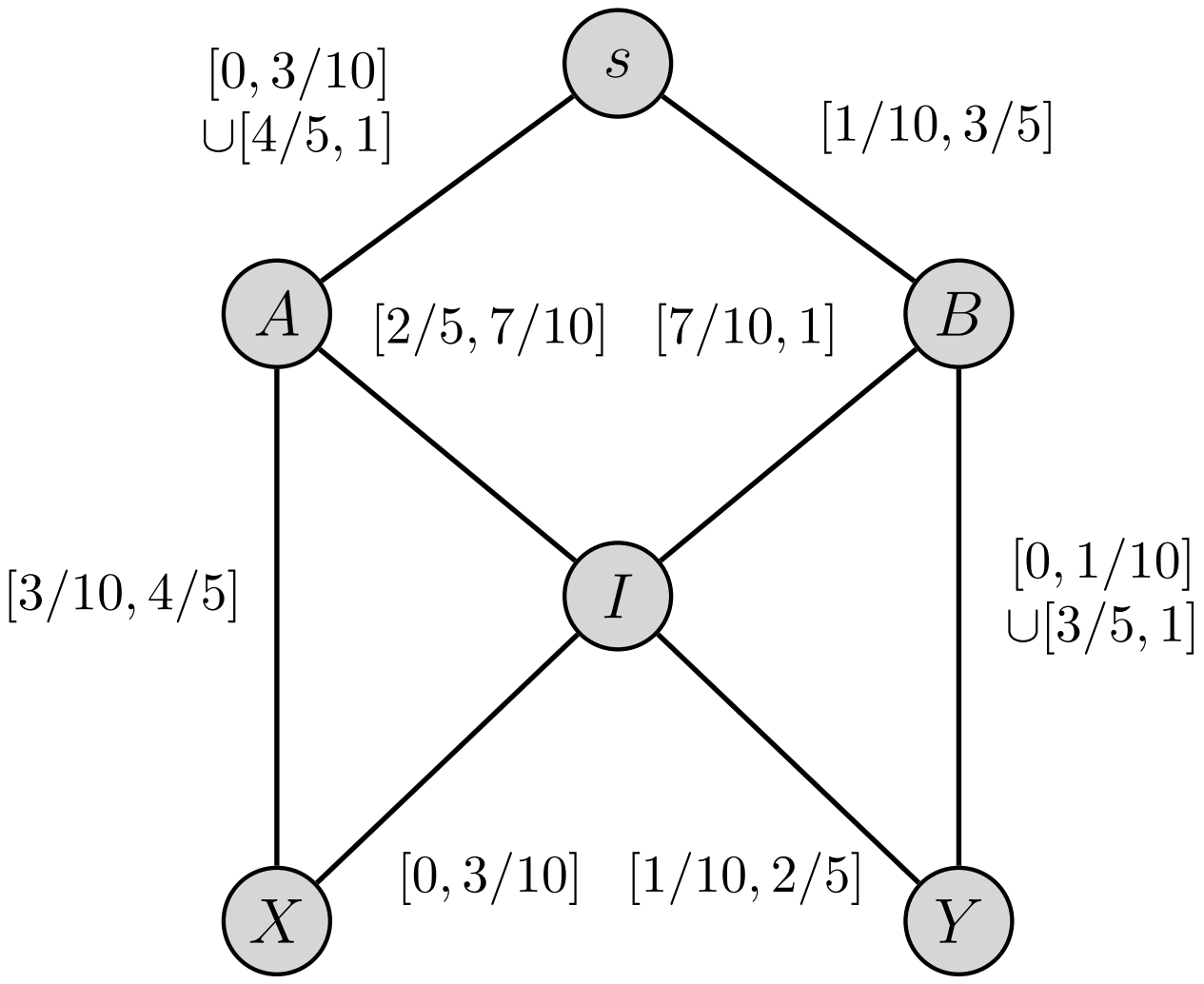
\begin{figure*}[t]
\tikzset{allocation diagram/.style={
  x=1bp,y=-1bp,
  station/.style={circle,draw=black,fill=black!16,line width=.78bp,
    inner sep=0pt,minimum size=20bp,font=\fontsize{12}{13}\selectfont},
  link/.style={draw=black,line width=.96bp},
  resource/.style={inner sep=0pt,align=center,font=\fontsize{10}{12}\selectfont}
}}

\newcommand{\distinctButterfly}{%
\begin{tikzpicture}[allocation diagram]
  \path[use as bounding box] (0,0) rectangle (240,194.83);
  \node[station] (s) at (120,16) {$s$};
  \node[station] (A) at (56,63) {$A$};
  \node[station] (B) at (184,63) {$B$};
  \node[station] (I) at (120,91) {$I$};
  \node[station] (D) at (120,140) {$D$};
  \node[station] (X) at (56,177) {$X$};
  \node[station] (Y) at (184,177) {$Y$};
  \draw[link] (s) -- (A);
  \draw[link] (s) -- (B);
  \draw[link] (A) -- (X);
  \draw[link] (B) -- (Y);
  \draw[link] (A) -- (I);
  \draw[link] (B) -- (I);
  \draw[link] (I) -- (D);
  \draw[link] (D) -- (X);
  \draw[link] (D) -- (Y);
  \node[resource] at (69,26) {$[0,1/2]$};
  \node[resource] at (171,26) {$[1/2,1]$};
  \node[resource] at (34,116) {$[1/2,1]$};
  \node[resource] at (206,116) {$[0,1/2]$};
  \node[resource] at (93,62) {$[2/3,1]$};
  \node[resource] at (147,62) {$[0,1/3]$};
  \node[resource] at (146,115.5) {$[1/3,2/3]$};
  \node[resource] at (87,140) {$[0,1/3]$};
  \node[resource] at (153,140) {$[2/3,1]$};
\end{tikzpicture}%
}

\newcommand{\contractedButterfly}{%
\begin{tikzpicture}[allocation diagram]
  \path[use as bounding box] (0,0) rectangle (240,194.83);
  \node[station] (s) at (120,16) {$s$};
  \node[station] (A) at (56,63) {$A$};
  \node[station] (B) at (184,63) {$B$};
  \node[station] (I) at (120,116) {$I$};
  \node[station] (X) at (56,177) {$X$};
  \node[station] (Y) at (184,177) {$Y$};
  \draw[link] (s) -- (A);
  \draw[link] (s) -- (B);
  \draw[link] (A) -- (X);
  \draw[link] (B) -- (Y);
  \draw[link] (A) -- (I);
  \draw[link] (B) -- (I);
  \draw[link] (I) -- (X);
  \draw[link] (I) -- (Y);
  \node[resource] at (60,24) {$[0,3/10]$\\$\cup[4/5,1]$};
  \node[resource] at (180,28) {$[1/10,3/5]$};
  \node[resource] at (27,116) {$[3/10,4/5]$};
  \node[resource] at (211,116) {$[0,1/10]$\\$\cup[3/5,1]$};
  \node[resource] at (96,66) {$[2/5,7/10]$};
  \node[resource] at (144,66) {$[7/10,1]$};
  \node[resource] at (96,169) {$[0,3/10]$};
  \node[resource] at (144,169) {$[1/10,2/5]$};
\end{tikzpicture}%
}
\centering
\begin{subfigure}[t]{0.49\linewidth}
\centering
\resizebox{\linewidth}{!}{\distinctButterfly}
\caption{\(I\neq D\), \(C=5/6\).}
\label{fig:traditional-butterfly-I-neq-D-allocation}
\end{subfigure}\hfill
\begin{subfigure}[t]{0.49\linewidth}
\centering
\resizebox{\linewidth}{!}{\contractedButterfly}
\caption{\(I=D\), \(C=4/5\).}
\label{fig:traditional-butterfly-I-eq-D-allocation}
\end{subfigure}
\caption{Resource allocation schemes for the two traditional butterfly networks. The label on an edge \((u,v)\) gives the edge-based resource \(\bar m_{(u,v)}\subseteq[0,1]\) allocated to that edge.}
\label{fig:traditional-butterfly-allocations}
\end{figure*}

\noindent\textbf{Example.}
Consider the traditional butterfly network, in which all the subpaths in
Figure~\ref{fig: example of butterfly-like network} degenerate into single
edges, i.e.,
\[
n_a=n_b=\cdots=n_i=0.
\]
For the case \(I\neq D\), we have
\[
n_g'=n_g+n_i+1=1,\qquad n_h'=n_h+n_i+1=1.
\]
Thus, upon replacing \(n_g\) and \(n_h\) by \(n_g'\) and \(n_h'\),
respectively, all the conditions in
Corollary~\ref{cor:nec_struct_5_6_noncontracted} are satisfied. Hence,
Theorem~\ref{thm:butterfly_5_6_characterization} gives \(C=5/6\).
Figure~\ref{fig:traditional-butterfly-allocations}(\subref{fig:traditional-butterfly-I-neq-D-allocation}) shows a resource allocation scheme that achieves \(C=5/6\).

In contrast, for the case \(I=D\), all \(n_a,\ldots,n_h\) are zero.
Since \(n_a+n_e\) and \(n_b+n_f\) have the same parity, condition~1) of
Theorem~\ref{thm:nec_struct_5_6_contracted} requires \(n_g>0\) or
\(n_h>0\), which is not satisfied. Therefore, the contracted traditional
butterfly network with \(I=D\) does not achieve capacity \(5/6\).
For this case, solving \eqref{eq:matching-lp} without the inner-edge equalities gives $C=4/5$, and Figure~\ref{fig:traditional-butterfly-allocations}(\subref{fig:traditional-butterfly-I-eq-D-allocation}) shows an optimal resource allocation scheme.

\section{Conclusion}\label{Sec: Conclusion}
This paper studies how topology and one-hop interference jointly determine the network coding capacity of finite directed acyclic wireless multicast networks with lossless local multicast transmissions. We formulate each possible local multicast transmission as a hyperedge and characterize the network capacity by maximizing the minimum source-destination cut in the hypergraph over all resource allocation schemes that satisfy the one-hop interference constraint.

Our results establish exact capacity characterizations for several routing structures, as well as lower and upper bounds for a few general cases. Any routing path containing at least one intermediate node has rate at most \(1/2\). For a single-destination network formed by two node-disjoint routing paths, the capacity is strictly less than \(1\) when both paths have length at least two and their lengths have opposite parity. Every two-destination network containing two disjoint routing paths from \(s\) to each destination contains either an intersection-free routing subgraph or a butterfly-like routing subgraph. From these structural results, we obtain a \(3/4\) lower bound on the network capacity when a routing subgraph exists, a \(5/6\) lower bound when an intersection-free routing subgraph exists, and a \(5/6\) upper bound for butterfly-like networks.

We further characterize when the \(5/6\) upper bound for butterfly-like networks is achievable. We first derive necessary conditions for a resource allocation scheme to achieve a multicast rate of \(5/6\). Building on these conditions, we obtain a necessary and sufficient structural characterization of butterfly-like networks with capacity \(5/6\), for which sufficiency can be verified using finitely many reduced configurations. Taken together, these results clarify how path-length parity and the presence of intersection nodes in routing subgraphs affect the network capacity under one-hop interference.

The model studied in this paper assumes that every non-destination node can multicast to every nonempty subset of its out-neighbors.
In a forthcoming work, we will study networks in which only a prescribed collection of local multicast transmissions is available, and develop routing and resource-allocation algorithms for this more general model.

\appendices
\section{Proof of Theorem~\ref{Them: C=C'}}\label{Appendix: Proof of C=C'}
We use the same notation for the nodes in the hypergraph $H=(\mathcal{N}_H, \mathcal{E}_H)$ and its corresponding nodes in the graph $G_d(\mathcal{N}_d,\mathcal{E}_d)$. Let $D=\mathcal{N}_d \setminus \mathcal{N}_H$ denote the set of dummy nodes in $G_d$.
Throughout this proof, we assume that the resource allocation scheme $M$ and the destination $t$ are fixed. Referring to (\ref{eq: C=C(M)}) and (\ref{eq: C'=C'(M)}), if we can prove $C'(M)=C(M)$, we can conclude that $C'=C$. Hence, in the following, we prove that $C'(M)=C(M)$.

First, we show that for any cutset $C^{st}_H$ in $H$ with partition $\{\mathcal{N}_H^s , \mathcal{N}_H^t\}$, we can construct a corresponding cutset $C^{st}_d$ in $G_d$ such that $|C^{st}_d| = |C^{st}_H|$. Let $\mathcal{N}^s_d=\mathcal{N}^s_H \cup D^s$, where $D^s$ is the set of dummy nodes whose corresponding hyperedge has all their nodes in $\mathcal{N}^s_H$, i.e., $D^s=\{n_{aB}\in D: a\in \mathcal{N}^s_H, B \subseteq \mathcal{N}^s_H\}$. Let $\mathcal{N}^t_d=\mathcal{N}_d \setminus \mathcal{N}^s_d$. Let $C_d^{st}$ be the cutset in $G_d$ associated with partition $\{N^s_d,N^t_d\}$.

It follows from the definition of $D^s$ that for each hyperedge $(a, B) \in C^{st}_H$, its corresponding dummy node $n_{aB}$ is in $\mathcal{N}^t_d$. As $a\in \mathcal{N}^s_d$ and $n_{aB} \in \mathcal{N}^t_d$, we have $(a, n_{aB}) \in C^{st}_d$.
 Moreover, since $n_{aB} \in \mathcal{N}^t_d$, we have $(n_{aB}, b_i) \notin C^{st}_d$ for all $b_i \in B$. Since a hyperedge is uniquely identified by the edge $(a, n_{aB})$, this implies that each hyperedge $(a, B) \in C^{st}_H$ corresponds to exactly one edge in $C^{st}_d$, i.e., $(a,n_{aB})$, whose weight is equal to the weight of $(a, B)$.
 Therefore, $|C^{st}_d| = |C^{st}_H|$, and from (\ref{eq: H's min cut}) to (\ref{eq: C'=C'(M)}), we can conclude that $C(M)\geq C^\prime(M)$ and so $C\ge C'$.

Again assume that $M$ and $t$ are fixed.
Next, consider any cutset $C^{st}_d$ in $G_d$ with partition $\{\mathcal{N}^s_d, \mathcal{N}^t_d\}$. We will construct a cutset $\tilde{C}^{st}_{d} \vphantom{\tilde{C}^{st}_{d}}$ such that $|\tilde{C}^{st}_{d}|\leq |C^{st}_{d}|$.
We do this in two steps.

\vspace{5pt}
\textbf{Step 1:}
Suppose there is a dummy node $n_{aB} \in \mathcal{N}_d^s$. If there exist edge(s) from $n_{aB}$ to nodes in $\mathcal{N}^t_d$, i.e., the cutset $C_d^{st}$ contains edge(s) from $n_{aB}$, then we construct a new cutset with a smaller or equal size by moving $n_{aB}$ from $\mathcal{N}_d^s$ to $\mathcal{N}_d^t$.

Note that for every such dummy node $n_{aB} \in \mathcal{N}^s_d$, we have $B\cap \mathcal{N}_d^t \neq \emptyset$. Therefore, after modifying the cutset, the edges $(n_{aB}, b_i)$ where $b_i\in B \cap \mathcal{N}_d^t$ are removed from the cutset. Meanwhile, if node $a \in \mathcal{N}^s_d$, then the edge $(a, n_{aB})$ is added to the cutset. Otherwise, no new edge is added to the new cutset.
In conclusion, in obtaining the new cutset from $C_d^{st}$, at most one edge is added and at least one edge is removed. Therefore, the size of the new cutset is at most equal to $|C_d^{st}|$. Note that after the modification, the cutset no longer contains any edge from the dummy node $n_{aB}$. We then repeat the above until the cutset no longer contains an edge from a dummy node. Denote the resulting cutset by $\bar{C}_{d}^{st}$ with partition $\{\bar{\mathcal{N}}_d^s, \bar{\mathcal{N}}_d^t\}$.

\vspace{5pt}
\textbf{Step 2:}
Suppose there is a dummy node $n_{aB} \in \bar{\mathcal{N}}_d^t$. If the neighbors of $n_{aB}$ are all in $\bar{\mathcal{N}}_d^s$, i.e., $a \in \bar{\mathcal{N}}_d^s$ and $B \subseteq \bar{\mathcal{N}}_d^s$, then move $n_{aB}$ from $\bar{\mathcal{N}}_d^t$ to $\bar{\mathcal{N}}_d^s$.
 Note that after moving $n_{aB}$ to $\bar{\mathcal{N}}_d^s$, the edge $(a, n_{aB})$ is removed from $\bar{C}_{d}^{st}$ while no edge is added to $\bar{C}_{d}^{st}$. Hence, the capacity of the cut does not increase. We then repeat the above until $\bar{\mathcal{N}}_d^t$ no longer contains a dummy node whose neighbors are all in $\bar{\mathcal{N}_d^s}$. Denote the resulting cutset by $\tilde{C}_{d}^{st}$ with partition $\{\tilde{\mathcal{N}}_d^s, \tilde{\mathcal{N}}_d^t\}$, and we have $|\tilde{C}_{d}^{st}| \leq |\bar{C}_{d}^{st}|$.
\vspace{5pt}

Observe that after Step 1, the cutset $\bar{C}_{d}^{st}$ does not contain any edge from a dummy node. Also, after Step 2, the cutset $\tilde{C}_{d}^{st}$ does not contain an edge from a dummy node.

Now for the cut $\tilde{C}_{d}^{st}$ we have obtained from Step 2, we construct the corresponding cutset $C^{st}_H$ with partition $\{\mathcal{N}^s_H,\mathcal{N}^t_H\}$, where $\mathcal{N}^s_H= \tilde{\mathcal{N}}_d^s\setminus D$ and $\mathcal{N}^t_H=\tilde{\mathcal{N}}_d^t\setminus D$ ($D$ is the set of dummy nodes in $G_d$), and show that $|C_H^{st}| = |\tilde{C}_d^{st}|$.

Compare the sizes of $\tilde{C}_{d}^{st}$ and $C^{st}_H$.  Note that from the construction of $G_d$, every hyperedge $(a,B)$ in $H$ is transformed into a dummy node $n_{aB}$ and the edges $(a,n_{aB})$, and $(n_{aB},b_i)$ for all $b_i \in B$. This structure ensures that any path between two nodes $a,b \in \mathcal{N}_H$  must pass through a dummy node in $G_d$, i.e., there must exist a dummy node between node $a$ and $b$ in $G_d$.
Therefore, for any edge $(a,u) \in \tilde{C}_d^{st}$, either $a$ or $u$ must be a dummy node.
Since no edge in $\tilde{C}_{d}^{st}$ can originate from a dummy node after Step 1, we conclude that for each edge $(a,u) \in \tilde{C}_{d}^{st}$, $u$ must be a dummy node. As such, an edge in ${\tilde C}_d^{st}$ has the form
$(a,n_{aB})$, where $a \in \tilde{\cal N}_d^s$, $n_{aB} \in \tilde{\cal N}_d^t \cap D$, and \[
B = \{ b_i \in {\cal N} : (n_{aB}, b_i) \in {\cal E}_d \} .
\]

In the following, we will prove that $|\tilde{C}_{d}^{st}|=|C^{st}_H|$.

\vspace{2mm}
\noindent \underline{$| \tilde{C}_d^{st} | \le |C_H^{st}|$}
\vspace{2mm}

Consider an edge $(a,n_{aB}) \in {\tilde C}_d^{st}$.
Since after Step~2, $\tilde{\cal N}_d^t$ does not contain a dummy node whose neighbors are all in $\tilde{\cal N}_d^s$, we have
$B \cap \tilde{\cal N}_d^t \ne \emptyset$. Moreover, since $B \cap D = \emptyset$,
we have
\[
B \cap {\cal N}_H^t = B \cap (\tilde{\cal N}_d^t \backslash D)
= B \cap \tilde{\cal N}_d^t \ne \emptyset .
\]
Therefore, by Definition~1, $(a,B) \in C_H^{st}$. Thus, we have shown that
if $(a,n_{aB}) \in \tilde{C}_d^{st}$, then $(a,B) \in C_H^{st}$.
It is evident that for $(a,n_{aB}), (a',n_{a'B'}) \in \tilde{C}_d^{st}$, if
$(a,n_{aB}) \ne (a',n_{a'B'})$, then $(a,B) \ne (a',B')$.
In other words, each  $(a,n_{aB}) \in \tilde{C}_d^{st}$ corresponds to a unique
hyperedge in $C_H^{st}$, namely $(a,B)$.
Since $(a,n_{aB}) \in \tilde{C}_d^{st}$ and $(a,B) \in C_H^{st}$ have the same weight,
i.e., $|m_{(a,n_{aB})}| = |m_{(a,B)}|$, we have
\begin{eqnarray*}
| \tilde{C}_d^{st} |
& = & \sum_{(a,n_{aB}) \in \tilde{C}_d^{st}} |m_{(a,n_{aB})}| \\
& \stackrel{\rm i)} {=} & \sum_{\substack{(a,B)\in C_H^{st}:\\ (a,n_{aB}) \in \tilde{C}_d^{st}}} |m_{(a,B)}| \\
& {\le} & \sum_{(a,B) \in {C}_H^{st}} |m_{(a,B)}| \\
& = & |C_H^{st}| ,
\end{eqnarray*}

\noindent where ${\rm i)}$  above follows because each edge in $\tilde{C}_d^{st}$ corresponds to a unique hyperedge in $C_H^{st}$.

\vspace{2mm}
\noindent \underline{$|C_H^{st}| \le | \tilde{C}_d^{st} |$}
\vspace{2mm}

Consider a hyperedge $(a, B)\in C_H^{st}$. By Definition \ref{def: cut and cutset}, we have $a \in \mathcal{N}_H^s$ and $B \cap \mathcal{N}_H^t \neq \emptyset$. From the construction of $C_H^{st}$, we have $\mathcal{N}^s_H= \tilde{\mathcal{N}}_d^s \vphantom{\tilde{\mathcal{N}}_d^{s^{\tilde{s}}}} \setminus D$ and $\mathcal{N}^t_H=\tilde{\mathcal{N}}_d^t\setminus D$. As $\mathcal{N}^s_H \subseteq \tilde{\mathcal{N}}_d^{s}$ and $\mathcal{N}^t_H \subseteq \tilde{\mathcal{N}}_d^t \vphantom{\tilde{\mathcal{N}}_d^{t^t}}$, it follows that $a \in \tilde{\cal N}_d^s$ and $B \cap \tilde{\cal N}_d^t \neq \emptyset$.
From the discussion following Step 2, we have $n_{aB} \in \tilde{\mathcal{N}}_d^t$.
As $a \in \tilde{\cal N}_d^s$ and $n_{aB} \in \tilde{\cal N}_d^t$, by Definition \ref{def: cut and cutset in G}, we have $(a,n_{aB}) \in {\tilde C}_d^{st}$. Thus, we have shown that
if $(a,B) \in C_H^{st}$, then $(a,n_{aB}) \in \tilde{C}_d^{st}$.
It is evident that for $(a,B), (a',B') \in C_H^{st}$, if $(a,B) \ne (a',B')$
, then $(a,n_{aB}) \ne (a',n_{a'B'})$.
In other words, each hyperedge $(a,B) \in C_H^{st}$ corresponds to a unique
edge in $\tilde{C}_d^{st}$, namely $(a,n_{aB})$.

Now consider
\begin{eqnarray*}
| C_H^{st} |
& = & \sum_{(a,B) \in C_H^{st}} |m_{(a,B)}| \\
& \stackrel{\rm i)} {=} & \sum_{\substack{(a,n_{aB})\in \tilde{C}_d^{st}:\\(a,B) \in C_H^{st}} } |m_{(a,n_{aB})}| \\
& {\le} & \sum_{(a,n_{aB}) \in \tilde{C}_d^{st}} |m_{(a,n_{aB})}| \\
& = & |\tilde{C}_d^{st}| ,
\end{eqnarray*}

\noindent where ${\rm i)}$ above follows because each hyperedge in $C_H^{st}$ corresponds to a unique edge in $\tilde{C}_d^{st}$. As $| \tilde{C}_d^{st} | \le |C_H^{st}|$ and $|C_H^{st}| \le | \tilde{C}_d^{st} |$, we have $| \tilde{C}_d^{st} | = |C_H^{st}|$. From (\ref{eq: H's min cut}) to (\ref{eq: C'(M)}), we conclude that $C(M) \leq C^\prime(M)$ and so $C \leq C'$.

As $C \geq C^\prime$ and $C \leq C^\prime$, we conclude that $C'=C$. The theorem is proved.

\section{Proof of Case~5b of Theorem~\ref{theo: subgraph with 1 intersection}}\label{Appendix: Proof of 5b}

\begin{prop}\label{prop: common subpath have one intersection node}
    If $P'=(n_1, n_2, \cdots, n_m)$ is a subpath of both routing paths $P_1$ and $P_2$, then $n_i$, $2\leq i \leq m$, is not an intersection node between $P_1$ and $P_2$.
\end{prop}

\begin{proof}
    For $n_i$, $2\leq i \leq m$, $n_{i-1}$ is also a common node between $P_1$ and $P_2$, which implies that the input degree of $n_i$ is 1 in the subgraph formed by $P_1$ and $P_2$. Hence, $n_i$ cannot be an intersection node between $P_1$ and $P_2$.

\end{proof}

\begin{prop}\label{prop: continued subpath have one common node}
    Let $P=(n_1, \cdots, n_m)$ be a path in an acyclic graph. Then, the subpaths $P_1=(n_1, \cdots, n_j)$ and $P_2=(n_j,\cdots,n_m)$ have one common node, namely node $n_j$.
\end{prop}

\begin{proof}
    Suppose $P_1$ and $P_2$ have another common node except $n_j$, say $n_k$. Then $n_k \xrightarrow[]{P_1} n_j \xrightarrow[]{P_2} n_k$ forms a cycle, which contradicts the assumption that the graph is acyclic. Hence, there is only one common node $n_j$ between $P_1$ and $P_2$.

\end{proof}

Since routing paths connecting to the same destination are disjoint, without loss of generality, assume $\bar{M}_X = M_Y$. Denote $\bar{M}_X$ and $M_Y$ by $M$.
Since $M_X$ and $\bar{M}_Y$ are multicast nodes, there must exist other routing paths that pass through them.
Then, we have $M_X$ on $P_X$ and either $P_Y$ or $\bar{P}_Y$, and $\bar{M}_Y$ on $\bar{P}_Y$ and either $P_X$ or $\bar{P}_X$.

In the following, we will consider three subcases, 5b~(i), 5b~(ii), and 5b~(iii). Note that 5b~(i) and 5b~(ii) are not mutually exclusive, but the three subcases together are exhaustive.

\textbf{Case 5b~(i)}
$M_X$ is on both $P_X$ and $\bar{P}_Y$. We can construct a new set of routing paths ${\cal P}' = \{P_X', \bar{P}_X', P_Y, \bar{P}_Y \}$, where

\begin{itemize}
    \item $P_X^{'} = (\bar{P}_Y^{sM_X}, P_X^{M_XX})$,
    \item $\bar{P}_X^{'} = (P_Y^{sM}, \bar{P}_X^{MX})$.
\end{itemize}

By Propositions~\ref{prop: Multicast have no intersection node}, \ref{prop: not_intersection_node}, and \ref{prop: subpaths of disjoint are disjoint}, $\cal{P}'$ forms a valid routing graph and contains no intersection node as desired. This is illustrated in Fig.~\ref{fig:case5bi}.

\textbf{Case~5b~(ii)}
 $\bar{M}_Y$ is on both $P_X$ and $\bar{P}_Y$. This case is analogous to Case 5b (i). The analysis follows a similar approach and we omit it here.

\textbf{Case~5b~(iii)}
$M_X$ is on both $P_X$ and $P_Y$, and $\bar{M}_Y$ is on both $\bar{P}_X$ and $\bar{P}_Y$.

Since $\bar{P}_X^{\bar{M}_YM}\vphantom{P_Y^{M_XM^1}}$ and $P_Y^{M_XM}$ are subpaths from distinct nodes $\bar{M}_Y$ and $M_X$ to the same node $M$, there must exist a common node of these two subpaths with input degree two, i.e., an intersection node. Let $I$ denote the first such intersection node. Note that the existence of the subpath $\PXb^{\bar{M}_YM}$ indicates that $\PXb$ passes through $\bar{M}_Y$ before $M$.
We further divide Case~5b~(iii) into subcases depending on whether $P_Y^{M_XI}$ overlaps with $\bar{P}_X^{s\bar{M}_Y}$.

\vspace{0.1cm}
\textbf{Subcase~(1) } $P_Y^{M_XI}$ does not overlap with $\bar{P}_X^{s\bar{M}_Y}$.

\noindent  We construct a new set of routing paths ${\cal P}' = \{P_X, \bar{P}_X, P_Y', \bar{P}_Y' \}$, where

\begin{itemize}
    \item $P_Y^{'} = (P_X^{sM_X}, P_Y^{M_XI}, \bar{P}_X^{IM},P_Y^{MY})$,
    \item $\bar{P}_Y^{'} = (\bar{P}_X^{s\bar{M}_Y}, \bar{P}_Y^{\bar{M}_YY})$.
\end{itemize}
See Fig.~\ref{fig:case5biii1} for an illustration.
Here $\bar{P}_X^{IM}$ can be omitted when $I$ and $M$ are the same node.
The routing paths $P_Y'$ and $\bar{P}_Y'$ are disjoint because \begin{itemize}
    \item $\bar{P}_X^{s\bar{M}_Y}$ is disjoint with $P_X^{sM_X}$ by Proposition~\ref{prop: subpaths of disjoint are disjoint};
    \item $\bar{P}_X^{s\bar{M}_Y}$ is disjoint with $P_Y^{M_XI}$ by the assumption of Subcase~(1);
    \item $\bar{P}_X^{s\bar{M}_Y}$ is disjoint with $\bar{P}_X^{IM}$ as $\bar{M}_Y < I$ on $\bar{P}_X$;
    \item The remaining disjointness conditions follow from Propositions~\ref{prop: not_intersection_node}.
\end{itemize}
 Hence, ${\cal P}'$ forms a valid routing graph.

It remains to show that in the subgraph consisting of the routing paths in $\mathcal{P}^{'}$, there is exactly one intersection node, namely $I$. Toward this end, we analyze the intersection nodes between each pair of routing paths connecting to different destinations:

\begin{itemize}
    \item  There is no intersection node between $P_X=(P_X^{sM_X}, P_X^{M_XX})$ and $P_Y'$. From Proposition~\ref{prop: not_intersection_node}, the subpath $P_X^{M_XX} \vphantom{P_Y^{M_XM^1}}$ has no common node with $P_Y'$ except $M_X$. Additionally, $P_X$ and $P_Y'$ share the same subpath $P_X^{sM_X}$ because $M_X$ is the last multicast node on $P_X$. Hence, $P_X$ and $P_Y'$ form a multicast. Finally, by Proposition~\ref{prop: Multicast have no intersection node}, the pair $P_X$ and $P_Y'$ contains no intersection node.
    \item There is no intersection node between $P_X$ and $\bar{P}_Y'$ by Propositions~\ref{prop: not_intersection_node} and \ref{prop: subpaths of disjoint are disjoint}.
    \item There is exactly one intersection node between $\bar{P}_X=(\PXb^{s\bar{M}_Y},\PXb^{\bar{M}_YI}, \PXb^{IM}, \PXb^{MX} )$ and $P_Y'$, namely $I$.
    Note that
    \begin{itemize}[label=\textbullet]
        \item The first subpath $P_X^{sM_X}$ of $P_Y'$ meets $\PXb$ only at $s$ by Proposition~\ref{prop: subpaths of disjoint are disjoint}. The last subpath $P_Y^{MY}$ meets $\PXb$ only at $M$ by Proposition~\ref{prop: not_intersection_node}.
        \item by Proposition~\ref {prop: common subpath have one intersection node}, there is no intersection node between $\PXb$ and $P_Y'$ on $\PXb^{IM}$ except possibly for $I$.
    \end{itemize}
    Therefore, we only have to analyze $\bar{P}_X$ and $P_Y^{M_XI}$.
Toward this end, note that
\begin{itemize}[label=\textbullet]
    \item there is no intersection node between $\PXb^{s\bar{M}_Y}$ and $P_Y^{M_XI}$ by the assumption of Subcase~(1);
    \item node $I$ is the only intersection node between $\PXb^{\bar{M}_YI}$ and $P_Y^{M_XI}$ since $I$ is the first intersection node between $\bar{P}_X^{\bar{M}_YM}\vphantom{P_Y^{M_XM^1}}$ and $P_Y^{M_XM} \vphantom{P_Y^{M_XM^1}}$; $\PXb^{IM}$ and $P_Y^{M_XI}$ have no common node except for $I$ by Proposition~\ref{prop: continued subpath have one common node}.
\end{itemize}

\item There is no intersection node between $\bar{P}_X$ and $\bar{P}_Y'$ by Proposition~\ref{prop: Multicast have no intersection node}.
\end{itemize}

Hence, $\cal{P}'$ contains exactly one intersection node, namely node $I$.

\vspace{5pt}
\textbf{Subcase~(2)}
$P_Y^{M_XI}$ overlaps with $\bar{P}_X^{s\bar{M}_Y}$.
We denote the first intersection node between $P_Y^{M_XI}$ and $\bar{P}_X^{s\bar{M}_Y}$ as $I_1$. Then we can construct a new set of routing paths ${\cal P}' = \{P_X', \bar{P}_X', P_Y, \bar{P}_Y \}$, where

\begin{itemize}
    \item $P_X'=(P_Y^{sM_X},P_X^{M_XX})$
    \item $\bar{P}_X'=(\bar{P}_Y^{s\bar{M}_Y}\vphantom{P_Y^{M_XM^1}}, \bar{P}_X^{\bar{M}_YI},P_Y^{IM},\bar{P}_X^{MX})$.
\end{itemize}

See Fig.~\ref{fig:case5biii2} for an illustration. The pair $P_X'$ and $\bar{P}_X'$ are disjoint:
\begin{itemize}
    \item $P_Y^{sM_X}$ is disjoint with $\bar{P}_X^{\bar{M}_YI}$. Otherwise, denote one of their common nodes by $I'$. Then $I'\xrightarrow{P_Y} M_X\xrightarrow{P_Y} I_1\xrightarrow{\PXb} \bar{M}_Y\xrightarrow{\PXb} I'$ forms a cycle.
    \item $P_Y^{sM_X}$ is disjoint with $P_Y^{IM}$ as $M_X<I$ on $P_Y$.
\end{itemize}
Hence, ${\cal P}'$ forms a valid routing graph.

It remains to show that in the subgraph consisting of the routing paths in $\mathcal{P}^{'}$, there is exactly one intersection node, namely, $I$. Toward this end, we analyze the intersection nodes between each pair of the routing paths connecting to distinct destinations:

\begin{itemize}
    \item There is no intersection node between $P_X'$ and $P_Y$ by Proposition~\ref{prop: Multicast have no intersection node}. Specifically, $P_X'$ and $P_Y$ form a multicast with $M_X$ being the multicast node.
    \item There is no intersection node between $P_X'$ and $\bar{P}_Y$ by Propositions~\ref{prop: not_intersection_node} and \ref{prop: subpaths of disjoint are disjoint}.
    \item There is exactly one intersection node between $\bar{P}_X'$ and $P_Y=(P_Y^{sI_1}, P_Y^{I_1I}, P_Y^{IM}, P_Y^{MY}\vphantom{P_Y^{M_XM^1}})$, namely $I$.
$\bar{P}_X^{\bar{M}_YI}$ cannot overlap with $P_Y^{sI_1}$. Otherwise, denote one of the common nodes by $I'$. Then $I'\xrightarrow{P_Y} I_1\xrightarrow{\PXb} \bar{M}_Y\xrightarrow{\PXb} I'$ forms a cycle. The remaining analysis is analogous to that for the pair $\PXb$ and $P_Y'$ in Subcase~(1).
\item There is no intersection node between $\bar{P}_X'$ and $\bar{P}_Y$, and the analysis is analogous to that for the pair $P_X$ and $P_Y'$ in Subcase~(1).
\end{itemize}

Hence, $\cal{P}'$ contains exactly one intersection node as desired.

\section{Proof of the tightness of constraints in Theorem~\ref{thm:sum_rate_bound}} \label{Appendix: Proof of the tightness of constraints}

\noindent Define the slacks
\[
\begin{aligned}
r_1 &= L - \bigl(S_{\text{out}} + (L_1-1)f_1 + (L_2-1)f_2\bigr) \ge 0,\\
r_2 &= (f_1+f_2) - S_{\text{out}} \ge 0.
\end{aligned}
\]

\noindent 1) Not both slacks can be positive at optimum.
If $r_1>0$ and $r_2>0$, increase $S_{\text{out}}$ by
$\eta := \min\{r_1, r_2\}>0$ while keeping $(f_1,f_2)$ fixed; this
improves the value of the objective function without violating the feasibility, which is a contradiction.
Hence, at any optimum, at least one of $r_1$ and $r_2$ is zero.

\smallskip
\noindent 2) In fact $r_2=0$ at optimum.
Suppose instead $r_2>0$. From 1) we must have $r_1=0$, i.e.,
$S_{\text{out}} + (L_1-1)f_1 + (L_2-1)f_2 = L$.
Pick small $t,s\ge 0$ with $L_1 t + L_2 s \le r_2/2$ and
$t \le f_1$, $s \le f_2$. Set
\[
f_1' = f_1 - t,\quad f_2' = f_2 - s,\quad
S_{\text{out}}' = S_{\text{out}} + (L_1-1)t + (L_2-1)s.
\]
Then the first constraint remains tight by construction, and
\[
(f_1'+f_2') - S_{\text{out}}'
= \bigl((f_1+f_2) - S_{\text{out}}\bigr) - (L_1 t + L_2 s)
\ge r_2/2 > 0,
\]
so feasibility is preserved while $S_{\text{out}}' > S_{\text{out}}$,
contradicting optimality. Therefore $r_2=0$, i.e., $S_{\text{out}} = f_1+f_2$.

\smallskip
\noindent3) Also $r_1=0$ at optimum.
Suppose $r_1>0$ while $r_2=0$ (so $S_{\text{out}}=f_1+f_2$).
If either $f_j<\tfrac12$ (for $j\in\{1,2\}$), increase $f_j$ and
$S_{\text{out}}$ by the same amount $\delta \le \min\{ \tfrac12 - f_j,\; r_1/L_j\}$.
Then the coupling constraint stays tight, and the main constraint slack
reduces to $r_1 - L_j\delta \ge 0$. This strictly improves the value of the objective function,
 which leads to a contradiction. The only remaining possibility is $f_1=f_2=\tfrac12$,
but then
\[
S_{\text{out}} + (L_1-1)f_1 + (L_2-1)f_2
= 1 + \tfrac{L_1+L_2-2}{2}
= \tfrac{L_1+L_2}{2} > L,
\]
which is infeasible. Hence, $r_1=0$.

Thus, at the optimum both constraints are tight:
\[
S_{\text{out}} = f_1 + f_2, \quad L_1 f_1 + L_2 f_2 = L.
\]

\section{Proof of the Upper Bound for Butterfly-Like Networks}\label{Appendix: Proofs for 5/6 upper bound}
\label{sec: Proof of Them: Upper Bound of Two destination}

\newcommand{\BS}{\textit{BS}}
\newcommand{\mn}{\textit{mn}}

The proof we present below applies to both the cases \(I=D\) and \(I \neq D\).
Let \(G_0=(\mathcal N,\mathcal E)\) be a butterfly-like network with source \(s\) and destinations \(X\) and \(Y\), and transform it into the directed hypergraph \(H=(\mathcal N,\mathcal E_H)\) as in Section~\ref{Sec: System model}.
We use the notation in Figure~\ref{fig: example of butterfly-like network}. Thus \(P_X\) and \(P_Y\) are the routing paths that do not pass through \(I\), while \(\PXb\) and \(\PYb\) are the routing paths that pass through \(I\).
Let \(N(Q)\) denote the set of nodes on a path or subpath \(Q\).

Fix a resource allocation scheme \(M\). Let
\[
C(M)\coloneqq \min\{C_H^{\min}(X,M),\,C_H^{\min}(Y,M)\}.
\]
To simplify notation, define the following resource sets:
\[
\begin{aligned}
m_A^{\mathrm{in}}&= \bar m_{(a_{n_a},A)},
&
m_B^{\mathrm{in}}&= \bar m_{(b_{n_b},B)},\\
m_{I,X}^{\mathrm{in}}&= \bar m_{(d_{n_d},I)},
&
m_{I,Y}^{\mathrm{in}}&= \bar m_{(c_{n_c},I)}
\end{aligned}
\]
and
\[
\begin{aligned}
m_A^{\mathrm{out}}
&=
\bigcup_{\substack{U\subseteq \Ng(A)\\ U\neq\emptyset}} m_{(A,U)},\\
m_B^{\mathrm{out}}
&=
\bigcup_{\substack{U\subseteq \Ng(B)\\ U\neq\emptyset}} m_{(B,U)},\\
m_I^{\mathrm{out}}
&=
\bigcup_{\substack{U\subseteq \Ng(I)\\ U\neq\emptyset}} m_{(I,U)}.
\end{aligned}
\]
Under the one-hop interference constraint, the resources assigned to hyperedges with the same tail are disjoint. Hence, \(|m_A^{\mathrm{out}}|\), \(|m_B^{\mathrm{out}}|\), and \(|m_I^{\mathrm{out}}|\) are the total capacities assigned to the hyperedges leaving \(A\), \(B\), and \(I\), respectively.
These definitions cover the degenerate case \(n_p=0\) through the convention \(p_0=\alpha_p\) and \(p_{n_p+1}=\beta_p\), where \(p \in \{a,b,\cdots\}\).

The proof combines cut constraints from \eqref{eq:matching-lp} with the resource budgets at \(A\), \(B\), and \(I\). At \(A\) or \(B\), the smaller of the incoming and outgoing resource totals is at most \(1/2\). At \(I\), the smallest of the two incoming resource totals and the outgoing total is at most \(1/3\). The cuts constructed below combine these limits to obtain \(C\le 1/2+1/3=5/6\).

We first construct cutsets for destination \(X\). Define
\[
\mathcal S_X^A
=
N(P_X^{AX})\cup N(\PYb^{AI})\cup N(\PXb^{IX}).
\]
The cut \((\mathcal N\setminus \mathcal S_X^A,\mathcal S_X^A)\) separates \(s\) from \(X\). The only edges from \(\mathcal N\setminus \mathcal S_X^A\) to \(\mathcal S_X^A\) are \((a_{n_a},A)\) and \((d_{n_d},I)\). Hence, the capacity of every hyperedge crossing this cut is accounted for by either \(|m_A^{\mathrm{in}}|\) or \(|m_{I,X}^{\mathrm{in}}|\), and therefore
\[
C_H^{\min}(X,M)\le |m_A^{\mathrm{in}}|+|m_{I,X}^{\mathrm{in}}|.
\]
Similarly, for the cut with destination side \(\mathcal S_X^A\setminus\{A\}\), the capacity of every hyperedge crossing the cut is accounted for by either \(|m_A^{\mathrm{out}}|\) or \(|m_{I,X}^{\mathrm{in}}|\). Hence,
\[
C_H^{\min}(X,M)\le |m_A^{\mathrm{out}}|+|m_{I,X}^{\mathrm{in}}|.
\]
For the cut with destination side \(\mathcal S_X^A\setminus\{I\}\), the capacity of every hyperedge crossing the cut is accounted for by either \(|m_A^{\mathrm{in}}|\) or \(|m_I^{\mathrm{out}}|\). Hence,
\[
C_H^{\min}(X,M)\le |m_A^{\mathrm{in}}|+|m_I^{\mathrm{out}}|.
\]
Finally, for the cut with destination side \(\mathcal S_X^A\setminus\{A,I\}\), the capacity of every hyperedge crossing the cut is accounted for by either \(|m_A^{\mathrm{out}}|\) or \(|m_I^{\mathrm{out}}|\). Hence,
\[
C_H^{\min}(X,M)\le |m_A^{\mathrm{out}}|+|m_I^{\mathrm{out}}|.
\]
Therefore,
\begin{align}
C_H^{\min}(X,M)
&\le
\min\Bigl\{
|m_A^{\mathrm{in}}|+|m_{I,X}^{\mathrm{in}}|,
|m_A^{\mathrm{out}}|+|m_{I,X}^{\mathrm{in}}|,\notag\\
&\qquad\quad
|m_A^{\mathrm{in}}|+|m_I^{\mathrm{out}}|,
|m_A^{\mathrm{out}}|+|m_I^{\mathrm{out}}|
\Bigr\}\notag\\
&=
\begin{aligned}[t]
\min\Bigl\{&
|m_A^{\mathrm{in}}|+\min\{|m_{I,X}^{\mathrm{in}}|,|m_I^{\mathrm{out}}|\},\\
&|m_A^{\mathrm{out}}|+\min\{|m_{I,X}^{\mathrm{in}}|,|m_I^{\mathrm{out}}|\}
\Bigr\}
\end{aligned}\notag\\
&=
\min\{|m_A^{\mathrm{in}}|,|m_A^{\mathrm{out}}|\}
+\min\{|m_{I,X}^{\mathrm{in}}|,|m_I^{\mathrm{out}}|\}.
\label{eq:anchor-separator-x}
\end{align}

The same construction on the \(Y\)-side, with
\[
\mathcal S_Y^B
=
N(P_Y^{BY})\cup N(\PXb^{BI})\cup N(\PYb^{IY}),
\]
gives
\begin{equation}
C_H^{\min}(Y,M)
\le
\min\{|m_B^{\mathrm{in}}|,|m_B^{\mathrm{out}}|\}
+\min\{|m_{I,Y}^{\mathrm{in}}|,|m_I^{\mathrm{out}}|\}.
\label{eq:anchor-separator-y}
\end{equation}

Since all hyperedges whose assigned resources contribute to \(m_A^{\mathrm{in}}\) or \(m_A^{\mathrm{out}}\) are incident to \(A\), the one-hop interference constraint gives
\[
|m_A^{\mathrm{in}}|+|m_A^{\mathrm{out}}|\le 1.
\]
Thus
\begin{equation}
\min\{|m_A^{\mathrm{in}}|,|m_A^{\mathrm{out}}|\}\le \frac12.
\label{eq:anchor-a-half-bound}
\end{equation}
Similarly,
\begin{equation}
\min\{|m_B^{\mathrm{in}}|,|m_B^{\mathrm{out}}|\}\le \frac12.
\label{eq:anchor-b-half-bound}
\end{equation}
Combining \eqref{eq:anchor-separator-x}--\eqref{eq:anchor-b-half-bound}, we obtain
\[
C(M)
\le
\frac12+
\min\{|m_{I,X}^{\mathrm{in}}|,|m_{I,Y}^{\mathrm{in}}|,|m_I^{\mathrm{out}}|\}.
\]

The hyperedges whose assigned resources contribute to \(m_{I,X}^{\mathrm{in}}\), \(m_{I,Y}^{\mathrm{in}}\), or \(m_I^{\mathrm{out}}\) are all incident to \(I\). Hence, the one-hop interference constraint at \(I\) gives
\[
|m_{I,X}^{\mathrm{in}}|+|m_{I,Y}^{\mathrm{in}}|+|m_I^{\mathrm{out}}|\le 1,
\]
and therefore
\[
\min\{|m_{I,X}^{\mathrm{in}}|,|m_{I,Y}^{\mathrm{in}}|,|m_I^{\mathrm{out}}|\}\le \frac13.
\]
It follows that
\[
C(M)\le \frac12+\frac13=\frac56.
\]
Since this holds for every feasible resource allocation scheme \(M\), Theorem~\ref{Them: C=C'} implies that the network capacity of a butterfly-like network is at most \(5/6\).

\section{Proof of Theorem~\ref{thm:nec_struct_5_6_contracted}}\label{Appendix: Proof of thm:nec_struct_5_6_contracted}
\label{sec: Proof of thm:nec_struct_5_6_contracted}

If a network achieves capacity $5/6$, then there exists a resource allocation scheme $M$ such that $C(M) = 5/6$.
By Theorem~\ref{thm:edgewise_5_6}, the resource carried by each of the subpaths $a,b,e$, and $f$ in $M$ must be $1/2$,
and the resource carried by each of the subpaths $c,d,g$, and $h$ in $M$ must be at least $1/3$.

We first state three claims for such a resource allocation scheme $M$ that will be used in the proofs of different cases.

\smallskip
\textbf{Claim 1.}
If the network achieves capacity $5/6$, then
\[
|\bar{m}_{(s,a_1)}\cup \bar{m}_{(s,b_1)}|\ge 5/6.
\]
\emph{Justification.}
Consider the cutset $K$ with partition $\{\{s\}, \mathcal{N}\setminus\{s\}\}$ and any $t\in \mathcal{T}$. Then by Theorem~\ref{Them: C=C'},
\begin{equation*}
    \begin{aligned}
        \sum_{(i,J)\in K}|m_{(i,J)}|&=|m_{(s,a_1)}|+|m_{(s,b_1)}|+|m_{(s,\{a_1,b_1\})}|\\
        &\geq C(M)\\
        &=5/6.
    \end{aligned}
\end{equation*}
As $|m_{(s,a_1)}|$, $|m_{(s,b_1)}|$, and $|m_{(s,\{a_1,b_1\})}|$ are disjoint, we have
\begin{equation*}
    \begin{aligned}
|\bar{m}_{(s,a_1)}\cup \bar{m}_{(s,b_1)}|&=|m_{(s,a_1)}\cup m_{(s,b_1)}\cup m_{(s,\{a_1,b_1\})}|\\&
=|m_{(s,a_1)}|+|m_{(s,b_1)}|+|m_{(s,\{a_1,b_1\})}|\\&
\ge 5/6.
    \end{aligned}
\end{equation*}

\medskip
\textbf{Claim 2.}
To achieve capacity \(5/6\), consider the following two routing paths in the network:
\[
P_1 = (s, a_1, \dots, a_{n_a}, A, e_1, \dots, e_{n_e}, X),
\]
\[
P_2 = (s, b_1, \dots, b_{n_b}, B, f_1, \dots, f_{n_f}, Y).
\]
Let \(\alpha = \bar{m}_{(s,a_1)}\) and \(\beta = \bar{m}_{(s,b_1)}\).
Let \(P_1[i]\) denote the \(i\)-th edge of $P_1$ and \(P_2[j]\) denote the \(j\)-th edge of $P_2$.
\begin{enumerate}
\item[i)]
\textbf{(Same parity.)}
If \(i\) and \(j\) have the same parity, then
\[
\bigl|\bar{m}_{P_1[i]}\cup\bar{m}_{P_2[j]}\bigr|
\;=\;|\alpha\cup \beta|
\;\ge\;\frac{5}{6}.
\]
\item[ii)]
\textbf{(Different parity.)}
If \(i\) and \(j\) have different parities, then
\[
\bigl|\bar{m}_{P_1[i]}\cup\bar{m}_{P_2[j]}\bigr|
\;=\;\frac{3}{2}-|\alpha\cup \beta|
\;\le\;\frac{2}{3}.
\]
\end{enumerate}

In particular,
\begin{itemize}
\item
Edges \((A,e_1)\) and \((B,f_1)\) correspond to \(P_1[n_a+2]\) and \(P_2[n_b+2]\), respectively. Thus, their total resource size is at least \(5/6\) if \(n_a\) and \(n_b\) share the same parity, and is at most \(2/3\) otherwise.
\item
Edges \((e_{n_e},X)\) and \((f_{n_f},Y)\) correspond to \(P_1[n_a+n_e+2]\) and \(P_2[n_b+n_f+2]\), respectively. Thus, their total resource size is at least \( 5/6\) if \(n_a+n_e\) and \(n_b+n_f\) share the same parity, and is at most \( 2/3\) otherwise.
\end{itemize}

\emph{Justification.}
By Lemma~\ref{lem:alternation}, the resource allocated to \(P_1[i]\) is \(\alpha\) if \(i\) is odd, and is \(\alpha^{\mathrm c}\) if \(i\) is even. Similarly, the resource allocated to \(P_2[j]\) is \(\beta\) if \(j\) is odd, and is \(\beta^{\mathrm c}\) if \(j\) is even.

For case~i), when \(i\) and \(j\) share the same parity, the pair of resources allocated to \(P_1[i]\) and \(P_2[j]\) is
either \((\alpha,\,\beta)\) or \((\alpha^{\mathrm c},\,\beta^{\mathrm c})\).
For the former case, the claim follows immediately from Claim~1.
For the latter case, we have
\begin{equation*}
    |\alpha^{\mathrm c}\cup \beta^{\mathrm c}|=|(\alpha\cap \beta)^{\mathrm c}|=1-|\alpha\cap \beta|.
\end{equation*}
Since \(|\alpha|=|\beta|=1/2\),
\begin{equation}\label{eq: proof_topology_1}
    |\alpha\cap \beta| = |\alpha| + |\beta| - |\alpha\cup \beta| = 1 - |\alpha\cup \beta|.
\end{equation}
Then the lower bound
\begin{equation*}
    \begin{aligned}
        |\alpha^{\mathrm c}\cup \beta^{\mathrm c}|&=1-|\alpha\cap \beta| \\
        &=1-(1 - |\alpha\cup \beta|)\\
        &=|\alpha\cup \beta|\\&
        \ge \frac{5}{6}
    \end{aligned}
\end{equation*}
 follows directly from Claim~1.

For case~ii), when \(i\) and \(j\) have different parities, the pair is
either \((\alpha,\,\beta^{\mathrm c})\) or \((\alpha^{\mathrm c},\,\beta)\).
For the former case (the latter case follows by symmetry), we have
\[
\begin{aligned}
|\alpha\cup \beta^{\mathrm c}|
&=\;|\alpha|+|\beta^{\mathrm c}|-|\alpha\cap \beta^{\mathrm c}| \\
&=\;\frac{1}{2}+\frac{1}{2}-\bigl(|\alpha|-|\alpha\cap \beta|\bigr) \\
&=\;1-\bigl(\frac12-|\alpha\cap \beta|\bigr) \\
&=\;\frac{1}{2}+|\alpha\cap \beta|.
\end{aligned}
\]
Substituting \(|\alpha \cap
\beta|\) from \eqref{eq: proof_topology_1}, we obtain
\[
\begin{aligned}
|\alpha\cup \beta^{\mathrm c}|
&=\;\frac{3}{2}-|\alpha\cup \beta| \\
&\le\;\frac{3}{2}-\frac{5}{6} \\
&=\;\frac{2}{3}.
\end{aligned}
\]

\medskip
\textbf{Claim 3.}
To achieve network capacity $5/6$, we have
\[
\bar{m}_{(A,c_1)} \subseteq \bar{m}_{(A,e_1)} \;\; \text{and} \;\; \bar{m}_{(B,d_1)}\subseteq \bar{m}_{(B,f_1)}.
\]

\emph{Justification.}
At node $A$, the one-hop interference constraint dictates that the
$\bar{m}_{(a_{n_a},A)}$ is disjoint with both $\bar{m}_{(A,e_1)}$ and $\bar{m}_{(A,c_1)}$. From Theorem~\ref{thm:edgewise_5_6}, we have $|\bar{m}_{(a_{n_a},A)}|=|\bar{m}_{(A,e_1)}|=\frac12$.
Combining with the constraint that the total incident resource at $A$
has size at most $1$, we have
\[
\begin{aligned}
    1&\geq |\bar{m}_{(a_{n_a},A)}\cup \bar{m}_{(A,e_1)}\cup \bar{m}_{(A,c_1)}| \\
    &=|\bar{m}_{(a_{n_a},A)}|+|\bar{m}_{(A,e_1)}\cup \bar{m}_{(A,c_1)}|\\
    &=\frac{1}{2}+|\bar{m}_{(A,e_1)}\cup \bar{m}_{(A,c_1)}|,
\end{aligned}
\]
or \[|\bar{m}_{(A,e_1)}\cup \bar{m}_{(A,c_1)}| \leq \frac{1}{2}.\]
Since $|\bar{m}_{(A,e_1)}|=\frac{1}{2}$, this implies that
\[
|\bar{m}_{(A,e_1)}\cup \bar{m}_{(A,c_1)}|
= \frac12
\]
and $\bar{m}_{(A,c_1)}\subseteq \bar{m}_{(A,e_1)}$. The claim that \(\bar{m}_{(B,d_1)}\subseteq \bar{m}_{(B,f_1)}\) follows by symmetry.

\medskip
We now prove 1) to 7) by contradiction.

\noindent\textbf{1) Assume that $n_g=n_h=0$ and $n_a+n_e$ and $n_b+n_f$ have the same parity.}
Then there is no intermediate node on either subpath $g$ or $h$, so the edges $(I,X)$ and $(I,Y)$ exist.
By Claim~2,
\[
|\bar{m}_{(e_{n_e},X)}\cup \bar{m}_{(f_{n_f},Y)}|
\ge \frac56.
\]
By Theorem~\ref{thm:edgewise_5_6} and the one-hop interference constraint at $I$, the resource allocated to the two incoming edges of $I$ (from subpaths $c$ and $d$) are disjoint and have total size at least $2/3$, and hence the total size of the outgoing resources from $I$ is at most $1/3$, i.e.,
\[
|\bar{m}_{(I,X)}\cup \bar{m}_{(I,Y)}|\le \frac13.
\]
Together with $|\bar{m}_{(I,X)}|$, $|\bar{m}_{(I,Y)}|
\geq 1/3$ from Theorem~\ref{thm:edgewise_5_6}, we have $\bar{m}_{(I,X)}=\bar{m}_{(I,Y)} \triangleq\bar{m}_I$ and $|\bar{m}_I|=1/3$.

The one-hop interference constraint at $X$ and $Y$ requires that
$\bar{m}_I\cap \bar{m}_{(e_{n_e},X)}=\emptyset$ and $\bar{m}_I\cap \bar{m}_{(f_{n_f},Y)}=\emptyset$,
so $\bar{m}_I\subseteq (\bar{m}_{(e_{n_e},X)}\cup \bar{m}_{(f_{n_f},Y)})^{\mathrm c}$. Hence,
\[
|\bar{m}_I|
\le 1-|\bar{m}_{(e_{n_e},X)}\cup \bar{m}_{(f_{n_f},Y)}|
\le 1-\frac56
=\frac16,
\]
contradicting $|\bar{m}_I|=1/3$. Therefore, $n_g+n_h>0$ is necessary under the stated parity condition.

\medskip
\noindent\textbf{2) Assume that $n_c=n_g=0$ and $n_e$ is odd.}
Then there is no intermediate node on subpaths $c$ and $g$, and the edges $(A,I)$ and $(I,X)$ exist.
Since $n_e$ is odd, Claim~2 gives $\bar{m}_{(e_{n_e},X)} = \bar{m}_{(A,e_1)}^{\mathrm c}$.
Moreover, we have
$\bar{m}_{(A,I)}\subseteq \bar{m}_{(A,e_1)}$ from Claim~3 and  $|\bar{m}_{(A,I)}|\geq1/3$ from Theorem~\ref{thm:edgewise_5_6}.

The interference constraint at $X$ requires $\bar{m}_{(I,X)}\cap \bar{m}_{(e_{n_e},X)}=\emptyset$, i.e.,
\[\bar{m}_{(I,X)}\subseteq \bar{m}_{(e_{n_e},X)}^c= \bar{m}_{(A,e_1)}.\]
From this, together with $\bar{m}_{(I,X)}\cap \bar{m}_{(A,I)}=\emptyset$ as required by the interference constraint at $I$, we have
\[
\bar{m}_{(I,X)} \subseteq \bar{m}_{(A,e_1)}\setminus \bar{m}_{(A,I)}.
\]
As $\bar{m}_{(A,I)} \subseteq \bar{m}_{(A,e_1)}$ from Claim~3,
\[
|\bar{m}_{(I,X)}|
\le |\bar{m}_{(A,e_1)}|-|\bar{m}_{(A,I)}|
\leq\frac12-\frac13=\frac16,
\]
contradicting Theorem~\ref{thm:edgewise_5_6} which asserts that  $|\bar{m}_{(I,X)}|\geq1/3$.
Hence, $n_c>0$ or $n_g>0$ is necessary when $n_e$ is odd.

\medskip
\noindent\textbf{3) Assume that $n_d=n_h=0$ and $n_f$ is odd.}
This case is symmetrical to case 2). So the proof is omitted.

\medskip

\noindent\textbf{4) Assume that $n_c=1$, $n_e$ is even, $n_a$ and $n_b$ have the same parity, and $n_d=n_g=0$.}
We will derive a contradiction in three steps.

\smallskip
\noindent\emph{Step 1: Upper bound on $|\bar{m}_{(A,e_1)}\cap \bar{m}_{(B,f_1)}|$.}

\noindent The conditions of 4) imply that edges $(A,c_1)$, $(c_1,I)$, $(B,I)$, and $(I,X)$ all exist.
Since $n_e$ is even, Lemma~\ref{lem:alternation} gives $\bar{m}_{(e_{n_e},X)}=\bar{m}_{(A,e_1)}$.
Since $n_a$ and $n_b$ have the same parity, Claim~2 implies
\[
|\bar{m}_{(A,e_1)}\cup \bar{m}_{(B,f_1)}|
\ge \frac56.
\]
Therefore
\[
\begin{aligned}
&|\bar{m}_{(A,e_1)}\cap \bar{m}_{(B,f_1)}|\\
&=\, |\bar{m}_{(A,e_1)}|+|\bar{m}_{(B,f_1)}|-|\bar{m}_{(A,e_1)}\cup \bar{m}_{(B,f_1)}| \\
&\le\, 1-\frac56 = \frac16.
\end{aligned}
\]

\noindent\emph{Step 2: $\bar{m}_{(B,I)}\subseteq \bar{m}_{(A,e_1)}$.}

\noindent From Claim~3, we have $\bar{m}_{(A,c_1)}\subseteq \bar{m}_{(A,e_1)}$. Hence,
\begin{equation}\label{eq: proof_nec_con_0}
    \bar{m}_{(A,e_1)}^{\mathrm c}\subseteq \bar{m}_{(A,c_1)}^{\mathrm c}.
\end{equation}
The one-hop interference constraint at $c_1$ and at $X$ implies that
\[
\bar{m}_{(c_1,I)}\subseteq \bar{m}_{(A,c_1)}^{\mathrm c}
\]and\[
\bar{m}_{(I,X)}\subseteq \bar{m}_{(e_{n_e},X)}^{\mathrm c}=\bar{m}_{(A,e_1)}^{\mathrm c}\subseteq \bar{m}_{(A,c_1)}^{\mathrm c},
\]
where the last set inclusion follows from \eqref{eq: proof_nec_con_0}.

The one-hop interference constraint at $I$ gives $\bar{m}_{(c_1,I)}\cap \bar{m}_{(I,X)}=\emptyset$.
Moreover, since $\bar{m}_{(c_1,I)}$, $\bar{m}_{(I,X)} \subseteq\bar{m}_{(A,c_1)}^{\mathrm c}$ and $|\bar{m}_{(c_1,I)}|$, $|\bar{m}_{(I,X)}|\geq 1/3$, we have
\begin{align}
|\bar{m}_{(A,c_1)}^{\mathrm c}|&\geq |\bar{m}_{(c_1,I)}\cup \bar{m}_{(I,X)}|\label{eq: proof_nec_con_1}
\\&=|\bar{m}_{(c_1,I)}|+|\bar{m}_{(I,X)}|\notag
\\&\geq\frac23,\label{eq: proof_nec_con_2}
\end{align}
which implies $|\bar{m}_{(A,c_1)}|=1-|\bar{m}_{(A,c_1)}^{\mathrm c}|\le 1/3$.
Combining with $|\bar{m}_{(A,c_1)}|\ge 1/3$ from Theorem~\ref{thm:edgewise_5_6}, we obtain $|\bar{m}_{(A,c_1)}|=1/3$. Hence, $|\bar{m}_{(A,c_1)}^{\mathrm c}|=2/3$. Then the inequality in \eqref{eq: proof_nec_con_2} holds with equality, which in turn implies that the inequality in \eqref{eq: proof_nec_con_1} also holds with an equality. Therefore,
\[
\bar{m}_{(c_1,I)}\cup \bar{m}_{(I,X)}=\bar{m}_{(A,c_1)}^{\mathrm c}.
\]

The edge $(B,I)$ is also incident to $I$, so the one-hop interference constraint requires
\[
\bar{m}_{(B,I)}\cap (\bar{m}_{(c_1,I)}\cup \bar{m}_{(I,X)})=\emptyset,
\]
or
\[
\bar{m}_{(B,I)}\cap\bar{m}_{(A,c_1)}^{\mathrm c}=\emptyset.
\]
Hence,
\[
\bar{m}_{(B,I)}\subseteq (\bar{m}_{(A,c_1)}^{\mathrm c})^{\mathrm c}=\bar{m}_{(A,c_1)}\subseteq \bar{m}_{(A,e_1)},
\]
where the last set inclusion follows from Claim~3.

\smallskip
\noindent\emph{Step 3: Deriving a contradiction.}

\noindent By Claim~3 and Theorem~\ref{thm:edgewise_5_6}, we have $\bar{m}_{(B,I)}\subseteq \bar{m}_{(B,f_1)}$ and $|\bar{m}_{(B,I)}|\geq 1/3$.
Combining this with $\bar{m}_{(B,I)}\subseteq \bar{m}_{(A,e_1)}$ from Step~2 gives
\[
|\bar{m}_{(A,e_1)}\cap \bar{m}_{(B,f_1)}|\ge |\bar{m}_{(B,I)}|\geq\frac13,
\]
contradicting the upper bound $|\bar{m}_{(A,e_1)}\cap \bar{m}_{(B,f_1)}|\le 1/6$ from Step~1.
Hence, $n_c\neq 1$ is necessary under the stated conditions.

\medskip
\noindent\textbf{5) Assume that $n_g=1$, $n_e$ is even, $n_a$ and $n_b$ have different parities, and $n_c=n_d=0$.}
We will derive a contradiction in three steps.

\smallskip
\noindent\emph{Step 1: Lower bound on $|\bar{m}_{(A,e_1)}\cap \bar{m}_{(B,f_1)}|$.}

\noindent The conditions imply that edges $(A,I)$, $(B,I)$, $(I,g_1)$, and $(g_1,X)$ all exist.
Since $n_e$ is even, Claim~2 gives $\bar{m}_{(e_{n_e},X)}=\bar{m}_{(A,e_1)}$.
Since $n_a$ and $n_b$ have different parities, Claim~2 yields
\[
|\bar{m}_{(A,e_1)}\cup \bar{m}_{(B,f_1)}|
\le \frac23.
\]
Therefore,
\[
\begin{aligned}
    &|\bar{m}_{(A,e_1)}\cap \bar{m}_{(B,f_1)}|\\
    &=|\bar{m}_{(A,e_1)}|+|\bar{m}_{(B,f_1)}|-|\bar{m}_{(A,e_1)}\cup \bar{m}_{(B,f_1)}|\\
&\ge 1-\frac23\\&=\frac13.
\end{aligned}
\]

\noindent\emph{Step 2:  $\bar{m}_{(g_1,X)}\subseteq \bar{m}_{(B,I)}$.}

\noindent By Theorem~\ref{thm:edgewise_5_6}, $|\bar{m}_{(A,I)}|$, $|\bar{m}_{(B,I)}|$, $|\bar{m}_{(I,g_1)}| \geq \frac13$. Then \[
|\bar{m}_{(A,I)}|+|\bar{m}_{(B,I)}|+|\bar{m}_{(I,g_1)}|\ge 1.
\]
The one-hop interference constraint at node $I$ requires \(\bar{m}_{(A,I)}\), $\bar{m}_{(B,I)}$, and $\bar{m}_{(I,g_1)}$ to be disjoint. Then
\[
\begin{aligned}
    1&\ge |\bar{m}_{(A,I)}\cup \bar{m}_{(B,I)} \cup \bar{m}_{(I,g_1)}|\\
    &=|\bar{m}_{(A,I)}|+|\bar{m}_{(B,I)}|+|\bar{m}_{(I,g_1)}|
    \ge1,
\end{aligned}
\]
which implies that $|\bar{m}_{(A,I)}|+|\bar{m}_{(B,I)}|+|\bar{m}_{(I,g_1)}|=1$ and $\bar{m}_{(A,I)}\cup \bar{m}_{(B,I)} \cup \bar{m}_{(I,g_1)}=[0,1]$. It follows that
\(\bar{m}_{(I,g_1)} \cap (\bar{m}_{(A,I)}\cup \bar{m}_{(B,I)})= \emptyset\). Since their sizes sum to $1$,
\[
\bar{m}_{(I,g_1)}^{\mathrm c} = \bar{m}_{(A,I)}\cup \bar{m}_{(B,I)}.
\]
The one-hop interference constraint at $g_1$ implies that
\begin{equation}\label{eq: proof_topology_2}
    \bar{m}_{(g_1,X)}\subseteq \bar{m}_{(I,g_1)}^{\mathrm c}= \bar{m}_{(A,I)}\cup \bar{m}_{(B,I)}.
\end{equation}
The one-hop interference constraint at $X$ requires $\bar{m}_{(g_1,X)}\cap \bar{m}_{(e_{n_e},X)}=\emptyset$, or $\bar{m}_{(g_1,X)}\cap \bar{m}_{(A,e_1)}=\emptyset$.
Since $n_c=0$, Claim~3 gives $\bar{m}_{(A,I)}\subseteq \bar{m}_{(A,e_1)}$. Combining with $\bar{m}_{(g_1,X)}\cap \bar{m}_{(A,e_1)}=\emptyset$, we have
$\bar{m}_{(g_1,X)}\cap \bar{m}_{(A,I)}=\emptyset$. Then from \eqref{eq: proof_topology_2},
\[
\bar{m}_{(g_1,X)}\subseteq (\bar{m}_{(A,I)}\cup \bar{m}_{(B,I)})\setminus\bar{m}_{(A,I)}=\bar{m}_{(B,I)},
\]
since $\bar{m}_{(A,I)}$ and $\bar{m}_{(B,I)}$ are disjoint.

\smallskip
\noindent\emph{Step 3: Deriving a contradiction.}

\noindent By Claim~3, we have $\bar{m}_{(B,I)}\subseteq \bar{m}_{(B,f_1)}$.
Combining with $\bar{m}_{(g_1,X)}\subseteq\bar{m}_{(B,I)}$ from Step~2, we obtain
\[
\bar{m}_{(g_1,X)}\subseteq \bar{m}_{(B,f_1)}.
\]
Recall from Step~2 that $\bar{m}_{(g_1,X)}\cap \bar{m}_{(A,e_1)}=\emptyset$. Therefore,
\[
\bar{m}_{(g_1,X)}\subseteq \bar{m}_{(B,f_1)}\setminus \bar{m}_{(A,e_1)}.
\]
However, since $|\bar{m}_{(A,e_1)}\cap \bar{m}_{(B,f_1)}|\ge 1/3$ from Step~1, we have
\[
\begin{aligned}
    |\bar{m}_{(B,f_1)}\setminus \bar{m}_{(A,e_1)}|
=& \; |\bar{m}_{(B,f_1)}|-|\bar{m}_{(A,e_1)}\cap \bar{m}_{(B,f_1)}|\\
\le& \; \frac12-\frac13\\=& \;\frac16.
\end{aligned}
\]
This contradicts the requirement that $|\bar{m}_{(g_1,X)}| \geq 1/3$.
Hence, $n_g\neq 1$ is necessary under the stated conditions.

\medskip
\noindent\textbf{6) and 7).}
The proofs follow by symmetry from cases 4) and 5) by exchanging the roles of $X$ and $Y$ (and of subpaths $e,g,c$ and $f,h,d$).
The details are omitted.

\section{Proof of Corollary~\ref{cor:nec_struct_5_6_noncontracted}}\label{Appendix: Proof of cor:nec_struct_5_6_noncontracted}
\label{sec: Proof of cor:nec_struct_5_6_noncontracted}
Fix a resource allocation scheme \(M\) such that \(C(M)= 5/6\).
Since \(I\neq D\), we have
\[
n_g'  \ge 1
\quad \text{and} \quad
n_h' \ge 1.
\]
Hence, conditions 1), 2), and 3) in Theorem~\ref{thm:nec_struct_5_6_contracted} are automatically satisfied, while the assumptions in 4)
and 6) can never hold. It therefore remains to prove 5) and 7).

We first note that Claim~2 in the proof of
Theorem~\ref{thm:nec_struct_5_6_contracted} remains valid here, since it does not depend on the
assumption \(I=D\). The same is true for Claim~3. In particular, when
\(n_c=n_d=0\), we have
\[
\bar{m}_{(A,I)} \subseteq \bar{m}_{(A,e_1)}
\;\;\text{and}\;\;
\bar{m}_{(B,I)} \subseteq \bar{m}_{(B,f_1)}.
\]

\medskip
\noindent\textbf{5) Assume that \(n_g'=1\), \(n_e\) is even, \(n_a\) and \(n_b\)
have different parities, and \(n_c=n_d=0\).}

Since \(n_g'=n_g+n_i+1=1\), we must have \(n_i=0\) and \(n_g=0\).
Together with \(n_c=n_d=0\), this means that the edges
\((A,I)\), \((B,I)\), \((I,D)\), and \((D,X)\) all exist.

We will derive a contradiction in three steps.

\smallskip
\noindent\emph{Step 1: Lower bound on
\(\bigl|\bar{m}_{(A,e_1)}\cap \bar{m}_{(B,f_1)}\bigr|\).}

\noindent By Theorem~\ref{thm:edgewise_5_6},
\[
|\bar{m}_{(A,e_1)}| = |\bar{m}_{(B,f_1)}| = \frac12.
\]
Since \(n_e\) is even, Claim~2 gives
\[
\bar{m}_{(e_{n_e},X)}=\bar{m}_{(A,e_1)}.
\]
Since \(n_a\) and \(n_b\) have different parities, Claim~2 yields
\[
\bigl|\bar{m}_{(A,e_1)}\cup \bar{m}_{(B,f_1)}\bigr|
\le \frac23.
\]
Therefore,
\[
\begin{aligned}
&\bigl|\bar{m}_{(A,e_1)}\cap \bar{m}_{(B,f_1)}\bigr|\\
&= |\bar{m}_{(A,e_1)}| + |\bar{m}_{(B,f_1)}|
   - \bigl|\bar{m}_{(A,e_1)}\cup \bar{m}_{(B,f_1)}\bigr| \\
&\ge \frac12 + \frac12 - \frac23
= \frac13.
\end{aligned}
\]

\noindent\emph{Step 2:
\(\bar{m}_{(D,X)}\subseteq \bar{m}_{(B,I)}\).}

\noindent By Theorem~\ref{thm:edgewise_5_6}, we have
\[
|\bar{m}_{(A,I)}|,\ |\bar{m}_{(B,I)}|,\ |\bar{m}_{(I,D)}| \ge \frac13.
\]
The one-hop interference constraint at \(I\) requires
\(\bar{m}_{(A,I)}\), \(\bar{m}_{(B,I)}\), and \(\bar{m}_{(I,D)}\) to be disjoint.
Since the total incident resource at \(I\) has size at most \(1\), we have
\[
\begin{aligned}
1
&\ge \bigl|\bar{m}_{(A,I)}\cup \bar{m}_{(B,I)}\cup \bar{m}_{(I,D)}\bigr| \\
&= |\bar{m}_{(A,I)}|+|\bar{m}_{(B,I)}|+|\bar{m}_{(I,D)}| \\
&\ge \frac13+\frac13+\frac13
=1.
\end{aligned}
\]
Hence, equality holds throughout, and therefore
\[
|\bar{m}_{(A,I)}|
=
|\bar{m}_{(B,I)}|
=
|\bar{m}_{(I,D)}|
=
\frac13
\]
and
\[
\bar{m}_{(I,D)}^{\mathrm c}
=
\bar{m}_{(A,I)}\cup \bar{m}_{(B,I)}.
\]

The one-hop interference constraint at \(D\) implies
\begin{equation}\label{eq: proof_nec_con_4}
    \bar{m}_{(D,X)}\subseteq \bar{m}_{(I,D)}^{\mathrm c}
=
\bar{m}_{(A,I)}\cup \bar{m}_{(B,I)}.
\end{equation}
On the other hand, the one-hop interference constraint at \(X\) requires
\[
\bar{m}_{(D,X)}\cap \bar{m}_{(e_{n_e},X)}=\emptyset.
\]
Since \(\bar{m}_{(e_{n_e},X)}=\bar{m}_{(A,e_1)}\), we have
\begin{equation}\label{eq: proof_nec_con_5}
    \bar{m}_{(D,X)}\cap \bar{m}_{(A,e_1)}=\emptyset.
\end{equation}
Moreover, because \(n_c=0\), Claim~3 gives
\[
\bar{m}_{(A,I)}\subseteq \bar{m}_{(A,e_1)}.
\]
Thus \(\bar{m}_{(D,X)}\cap \bar{m}_{(A,I)}=\emptyset\), and it follows from \eqref{eq: proof_nec_con_4} that
\[
\bar{m}_{(D,X)}\subseteq \bar{m}_{(B,I)}.
\]

\noindent\emph{Step 3: Deriving a contradiction.}

\noindent Since \(n_d=0\), Claim~3 gives
\[
\bar{m}_{(B,I)}\subseteq \bar{m}_{(B,f_1)}.
\]
Combining this with Step~2, we obtain
\[
\bar{m}_{(D,X)}\subseteq \bar{m}_{(B,f_1)}.
\]
It follows from \eqref{eq: proof_nec_con_5} that
\[
\bar{m}_{(D,X)}\subseteq \bar{m}_{(B,f_1)}\setminus \bar{m}_{(A,e_1)}.
\]
Then by Step~1,
\[
\begin{aligned}
\bigl|\bar{m}_{(B,f_1)}\setminus \bar{m}_{(A,e_1)}\bigr|
&= |\bar{m}_{(B,f_1)}|
 - \bigl|\bar{m}_{(A,e_1)}\cap \bar{m}_{(B,f_1)}\bigr| \\
&\le \frac12-\frac13
= \frac16.
\end{aligned}
\]
Hence,
\[
|\bar{m}_{(D,X)}|\le \frac16,
\]
which contradicts Theorem~\ref{thm:edgewise_5_6}, which asserts that
\[
|\bar{m}_{(D,X)}|\ge \frac13.
\]
This proves 5).

\medskip
\noindent\textbf{7)} The proof is symmetrical to that of 5), upon exchanging the
roles of \(X\) and \(Y\) (and of the subpaths \(e,g,c\) and \(f,h,d\)).
We omit the details.

\section{Proof of Theorem~\ref{thm:edgewise_5_6}}\label{Appendix: Proof of the capacity necessary conditions}

 Throughout this proof, we adopt the edge-based representation defined by \eqref{eq:bar_m_definition}. Then for an edge $(u,v)$, $|\bar{m}_{(u,v)}|$ gives the total capacity of all the hyperedges originating at node $u$ that contain node $v$ in their head sets.
However, we continue to refer to the hypergraph for a cut and the size of a cut.

To simplify the notation for subpaths, let \[\mathcal{V}(p) = \{p_1, p_2, \cdots, p_{n_p}\}\] denote the set of intermediate nodes on subpath~\(p\).
Furthermore, for any subpath \(p\) and index \(k\), we define the set of ``tail nodes''
\[
\mathcal{S}_{p,k} =
\begin{cases}
\{p_k,p_{k+1},\dots,p_{n_p}\}, & 1\le k\le n_p,\\
\emptyset, & k=n_p+1.
\end{cases}
\]

We first prove part ii) of the theorem.

\vspace{1mm}
\noindent\textbf{Tightness at \(A\) and \(B\).}
Let \(M\) be a resource allocation scheme with \(C(M)=5/6\).
Define
\[
\alpha_A
=
\min\{|m_A^{\mathrm{in}}|,|m_A^{\mathrm{out}}|\}\,
\text{ and }\,
\alpha_B
=
\min\{|m_B^{\mathrm{in}}|,|m_B^{\mathrm{out}}|\},
\]
and let
\[
\eta_X=|m_{I,X}^{\mathrm{in}}|,
\qquad
\eta_Y=|m_{I,Y}^{\mathrm{in}}|,
\qquad
\eta_o=|m_I^{\mathrm{out}}|.
\]
The separator bounds \eqref{eq:anchor-separator-x} and \eqref{eq:anchor-separator-y} give
\[
\begin{aligned}
C_H^{\min}(X,M)
\le{}&
\alpha_A+\min\{\eta_X,\eta_o\},
\\
C_H^{\min}(Y,M)
 \le{}&
\alpha_B+\min\{\eta_Y,\eta_o\}.
\end{aligned}
\]
Since \(C(M)=5/6\), both destination min-cuts are at least \(5/6\). Therefore,
\[
\alpha_A+\min\{\eta_X,\eta_o\}\ge \frac56\,
\text{ and }\,
\alpha_B+\min\{\eta_Y,\eta_o\}\ge \frac56.
\]
Moreover, \eqref{eq:anchor-a-half-bound} and \eqref{eq:anchor-b-half-bound} give
\[
\alpha_A\le \frac12\,
\text{ and }\,
\alpha_B\le \frac12.
\]
It follows that
\[
\min\{\eta_X,\eta_o\}\ge \frac13\,
\text{ and }\,
\min\{\eta_Y,\eta_o\}\ge \frac13.
\]
Thus \(\eta_X,\eta_Y,\eta_o\ge 1/3\). Moreover, the channel sets corresponding to \(\eta_X\), \(\eta_Y\), and \(\eta_o\) are all incident to \(I\), and the two incoming channel sets correspond to the two distinct incoming edges of \(I\). The one-hop interference constraint at \(I\) therefore gives
\[
\eta_X+\eta_Y+\eta_o\le 1.
\]
Consequently,
\[
\eta_X=\eta_Y=\eta_o=\frac13.
\]
Substituting this back into the two separator bounds yields
\[
\alpha_A=\alpha_B=\frac12.
\]

Since all the channels entering or leaving \(A\) are incident to \(A\), we have
\[
|m_A^{\mathrm{in}}|+|m_A^{\mathrm{out}}|\le 1.
\]
Together with \(\alpha_A=1/2\), this gives
\[
|m_A^{\mathrm{in}}|=|m_A^{\mathrm{out}}|=\frac12.
\]
Similarly,
\[
|m_B^{\mathrm{in}}|=|m_B^{\mathrm{out}}|=\frac12.
\]
Finally, by the edge-based representation,
\[
|m_A^{\mathrm{in}}|=|\bar m_{(a_{n_a},A)}|\,
\text{ and }\,
|m_B^{\mathrm{in}}|=|\bar m_{(b_{n_b},B)}|.
\]
Therefore,
\begin{equation} \label{eq:step1_tightness}
|\bar{m}_{(a_{n_a},A)}|
=
|\bar{m}_{(b_{n_b},B)}|
=
\frac12.
\end{equation}

\vspace{1mm}
\noindent\textbf{Lower bounds for inner subpaths.}
We first define a base set of nodes that includes the destination \(X\) and the ``left wing'' of the butterfly-like network:
\[
\mathcal{N}_{\text{base}}^X
=
\{A, X\} \cup \mathcal{V}(c) \cup \mathcal{V}(e) \cup \mathcal{V}(g).
\]
By symmetry, for destination \(Y\), define
\[
\mathcal{N}_{\text{base}}^Y
=
\{B, Y\} \cup \mathcal{V}(d) \cup \mathcal{V}(f) \cup \mathcal{V}(h).
\]
We also define the center node set
\[
\mathcal{N}_{\text{center}}
=
\begin{cases}
\{D, I\} \cup \mathcal{V}(i), & I \neq D,\\
\{I\}, & I = D.
\end{cases}
\]

\vspace{2mm}
\noindent \emph{Edges on subpath \(c\).}
Note that \(c_0=A\) and \(c_{n_c+1}=I\). For any edge \((c_{k-1}, c_k)\) where \(1 \le k \le n_c+1\),
consider the cut \(\{\mathcal{N} \setminus \mathcal{N}_{c,k}, \mathcal{N}_{c,k}\}\) for destination \(Y\), where
\[
\mathcal{N}_{c,k}
=
\mathcal{N}_{\text{base}}^Y \cup \mathcal{N}_{\text{center}} \cup \mathcal{S}_{c,k}.
\]
Note that the set \(\mathcal{N}_{c,k}\) contains the destination \(Y\). The edges from \(\mathcal{N} \setminus \mathcal{N}_{c,k}\) to \(\mathcal{N}_{c,k}\) are exactly those from \(b_{n_b}\) (to \(B\)) and \(c_{k-1}\) (to \(c_k\)).
Thus, the cut capacity is \(|\bar{m}_{(b_{n_b},B)}| + |\bar{m}_{(c_{k-1},c_k)}|\). To support capacity \(5/6\), we require that
\[
\frac{1}{2} + |\bar{m}_{(c_{k-1},c_k)}| \ge \frac{5}{6}.
\]
Therefore,
\begin{equation}\label{eq: proof_ness_condition_1_2}
    |\bar{m}_{(c_{k-1},c_k)}| \ge \frac{1}{3}.
\end{equation}

\vspace{2mm}
\noindent \emph{Edges on subpath \(d\).}
Due to the symmetry of the network, the analysis for subpath \(d\) for destination \(X\) is identical to that for subpath \(c\) for destination \(Y\). In the same way, we can obtain
\begin{equation}\label{eq: proof_ness_condition_1_1}
    |\bar{m}_{(d_{k-1},d_k)}| \ge \frac{1}{3}
\end{equation}
for \(1\leq k \leq n_d+1\).

\vspace{2mm}
\noindent \emph{Edges on subpath \(i\) (if \(I \neq D\)).}
 Note that \(i_0=I\) and \(i_{n_i+1}=D\). For any edge \((i_{k-1}, i_k)\) where \(1 \le k \le n_i+1\),
consider the cut \(\{\mathcal{N} \setminus \mathcal{N}_{i,k}, \mathcal{N}_{i,k}\}\) for destination \(X\), where
\[
\mathcal{N}_{i,k}
=
\{D\} \cup \mathcal{N}_{\text{base}}^X \cup \mathcal{S}_{i,k}.
\]
The edges from \(\mathcal{N} \setminus \mathcal{N}_{i,k}\) to \(\mathcal{N}_{i,k}\) are exactly those from \(a_{n_a}\) (to \(A\)) and \(i_{k-1}\) (to \(i_k\)). Therefore,
\[
\frac{1}{2}+|\bar{m}_{(i_{k-1},i_k)}|\ge \frac{5}{6},
\]
implying that
\[
|\bar{m}_{(i_{k-1},i_k)}|\ge \frac{1}{3}.
\]

\vspace{2mm}
\noindent \emph{Edges on subpath \(g\).}
Note that \(g_0=D\) and \(g_{n_g+1}=X\). For any edge \((g_{k-1},g_k)\) with \(1\le k\le n_g+1\),
consider the cut \(\{\mathcal{N}\setminus \mathcal{N}_{g,k},\mathcal{N}_{g,k}\}\) for destination \(X\), where
\[
\mathcal{N}_{g,k}=
\{A,X\}\cup \mathcal{V}(e)\cup \mathcal{S}_{g,k}.
\]
Clearly, \(X\in \mathcal{N}_{g,k}\). By construction, the edges from \(\mathcal{N} \setminus \mathcal{N}_{g,k}\) to \(\mathcal{N}_{g,k}\) are exactly those from \(a_{n_a}\) (to \(A\)) and \(g_{k-1}\) (to \(g_k\)).
Therefore, to support capacity \(5/6\), we need
\[
|\bar{m}_{(a_{n_a},A)}|+|\bar{m}_{(g_{k-1},g_k)}|\ge \frac{5}{6}.
\]
Using \eqref{eq:step1_tightness}, we obtain
\begin{equation}\label{eq: proof_ness_condition_1_3}
    |\bar{m}_{(g_{k-1},g_k)}|\ge \frac{5}{6}-\frac{1}{2}=\frac{1}{3}.
\end{equation}

\vspace{2mm}
\noindent \emph{Edges on subpath \(h\).}
By symmetry, the analysis for subpath \(h\) for destination \(Y\) is identical to that of subpath \(g\). Thus we obtain
\[
|\bar{m}_{(h_{k-1},h_k)}|\ge \frac{1}{3}.
\]

\vspace{1mm}
We now prove part i) of the theorem in three steps.

\noindent\textbf{1) Upper bound for edges from node $I$}

For any node $n$ and any outgoing edge $(n,w)$, the one-hop interference model dictates that $|\bar{m}_{(n,w)}| \le 1 - \sum_{u} |\bar{m}_{(u,n)}|$, which we will refer to as the {\em node capacity constraint}.

\vspace{1mm}
\noindent \underline{\(I \neq D\)}
From \eqref{eq: proof_ness_condition_1_2} for $k=n_c+1$ and \eqref{eq: proof_ness_condition_1_1} for $k=n_d+1$, we have
\(|\bar{m}_{(c_{n_c},I)}|\ge 1/3\) and \(|\bar{m}_{(d_{n_d},I)}|\ge 1/3\), respectively.
The node capacity constraint for node \(I\) implies that
\[
|\bar{m}_{(I,i_1)}| \le 1 - \left( |\bar{m}_{(c_{n_c},I)}| + |\bar{m}_{(d_{n_d},I)}| \right) \le 1-\frac{1}{3}-\frac{1}{3}=\frac{1}{3}.
\]

\vspace{2mm}
\noindent \underline{\(I = D\)}
Similarly, the total incoming capacity at \(I\) is at least \(2/3\). From the node capacity constraint for node $I$, we obtain
\[
|\bar{m}_{(I,g_1)}| \le 1 - \left( |\bar{m}_{(c_{n_c},I)}| + |\bar{m}_{(d_{n_d},I)}| \right) \le \frac{1}{3},
\]
which together with \eqref{eq: proof_ness_condition_1_3} implies that $|\bar{m}_{(I,g_1)}|=1/3$. Similarly, \(|\bar{m}_{(I,h_1)}| = 1/3\).

\vspace{2mm}
\noindent\textbf{2) Lower bound for outer subpaths}

We consider the cases $I\neq D$ and $I=D$ separately.

\noindent \underline{\(I \neq D\)}

\vspace{2mm}
\noindent \emph{Edges on subpath \(a\).}
Note that \(a_{n_a+1}=A\). For any edge \((a_{k-1},a_k)\) with \(1\le k\le n_a+1\),
consider the cut \(\{\mathcal{N}\setminus \mathcal{N}_{a,k}\), \(\mathcal{N}_{a,k}\}\) for destination \(X\), where
\[
\mathcal{N}_{a,k}
=
\{A, D, X\} \cup \mathcal{V}(e) \cup \mathcal{V}(g) \cup \mathcal{V}(i) \cup \mathcal{S}_{a,k}.
\]
Then \(X\in \mathcal{N}_{a,k}\), and the edges from \(\mathcal{N} \setminus \mathcal{N}_{a,k}\) to \(\mathcal{N}_{a,k}\) are exactly those from \(a_{k-1}\) (to \(a_k\)) and \(I\) (to \(i_1\)).
To support capacity $5/6$, we need
\[
|\bar{m}_{(a_{k-1},a_k)}| + |\bar{m}_{(I,i_1)}| \ge \frac{5}{6}.
\]
Using \( |\bar{m}_{(I,i_1)}| = 1/3\), we obtain
\[
|\bar{m}_{(a_{k-1},a_k)}|\ge \frac{5}{6}-\frac{1}{3}=\frac{1}{2}.
\]

\vspace{2mm}
\noindent \emph{Edges on subpath \(e\).}
Note that \(e_0=A\) and \(e_{n_e+1}=X\). For any edge \((e_{k-1},e_k)\) with \(1\le k\le n_e+1\),
consider the cut \(\{\mathcal{N}\setminus \mathcal{N}_{e,k},\mathcal{N}_{e,k}\}\) for destination \(X\), where
\[
\mathcal{N}_{e,k}
=
\{D, X\} \cup \mathcal{V}(g) \cup \mathcal{V}(i) \cup \mathcal{S}_{e,k}.
\]
The edges from \(\mathcal{N} \setminus \mathcal{N}_{e,k}\) to \(\mathcal{N}_{e,k}\) are exactly those from \(e_{k-1}\) (to \(e_k\)) and \(I\) (to \(i_1\)). Therefore,
\[
|\bar{m}_{(e_{k-1},e_k)}| + |\bar{m}_{(I,i_1)}| \ge \frac{5}{6},
\]
which yields \( |\bar{m}_{(e_{k-1},e_k)}|\ge 1/2\).

\vspace{2mm}
\noindent \emph{Edges on subpaths \(b\) and \(f\).}
By symmetry, the analysis for destination \(Y\) and subpaths \(b\) and \(f\) is identical to that of \(a\) and \(e\). Thus we obtain
\[
|\bar{m}_{(b_{k-1},b_k)}|\ge \frac{1}{2} \quad \text{and} \quad |\bar{m}_{(f_{k-1},f_k)}|\ge \frac{1}{2}.
\]

\noindent \underline{\(I = D\)}

\vspace{2mm}
\noindent \emph{Edges on subpath \(a\).}
Note that \(a_{n_a+1}=A\). For any edge \((a_{k-1},a_k)\) with \(1\le k\le n_a+1\),
consider the cut \(\{\mathcal{N}\setminus \mathcal{N}_{a,k}',\mathcal{N}_{a,k}'\}\) for destination \(X\), where
\[
\mathcal{N}_{a,k}'
=
\{A, X\} \cup \mathcal{V}(e) \cup \mathcal{V}(g) \cup \mathcal{S}_{a,k}.
\]
The edges from \(\mathcal{N} \setminus \mathcal{N}_{a,k}'\) to \(\mathcal{N}_{a,k}'\) are exactly those from \(a_{k-1}\) (to \(a_k\)) and \(I\) (to \(g_1\)).
Hence,
\[
|\bar{m}_{(a_{k-1},a_k)}| + |\bar{m}_{(I,g_1)}| \ge \frac{5}{6}.
\]
Using \( |\bar{m}_{(I,g_1)}| = 1/3\), we obtain \(|\bar{m}_{(a_{k-1},a_k)}|\ge 1/2\).

\vspace{2mm}
\noindent \emph{Edges on subpath \(e\).}
Note that \(e_0=A\) and \(e_{n_e+1}=X\). For any edge \((e_{k-1},e_k)\) with \(1\le k\le n_e+1\),
consider the cut \(\{\mathcal{N}\setminus \mathcal{N}_{e,k}',\mathcal{N}_{e,k}'\}\) for destination \(X\), where
\[
\mathcal{N}_{e,k}'
=
\{X\} \cup \mathcal{V}(g) \cup \mathcal{S}_{e,k}.
\]
The edges entering \(\mathcal{N}_{e,k}'\) are from \(e_{k-1}\) (to \(e_k\)) and \(I\) (to \(g_1\)). Therefore,
\[
|\bar{m}_{(e_{k-1},e_k)}| + |\bar{m}_{(I,g_1)}| \ge \frac{5}{6},
\]
which yields \(|\bar{m}_{(e_{k-1},e_k)}|\ge 1/2\).

\vspace{2mm}
\noindent \emph{Edges on subpaths \(b\) and \(f\).}
By symmetry, we can prove that \(|\bar{m}_{(b_{k-1},b_k)}|\ge 1/2\) and \(|\bar{m}_{(f_{k-1},f_k)}|\ge 1/2\).

\vspace{3mm}
\noindent\textbf{3) Upper bound for outer subpaths}

We have established that every edge on subpaths \(a\), \(b\), \(e\), and \(f\) has capacity at least \(1/2\) for both the \(I \neq D\) and \(I = D\) cases. We now show that each of these capacities is exactly~\(1/2\).

We first consider subpath \(a\). If \(n_a=0\), then subpath \(a\) consists of the single edge \((s,A)\), whose capacity is \(1/2\) by \eqref{eq:step1_tightness}. If \(n_a\ge 1\), then every edge on subpath \(a\) has an adjacent edge on the same subpath. Any two adjacent edges are incident to a common intermediate node, and hence their induced resources must be disjoint under the one-hop interference model. Since both edges have capacity at least \(1/2\), each of them must have capacity exactly \(1/2\). Therefore, every edge on subpath \(a\) has capacity \(1/2\).
The same arguments apply to subpath \(b\), so that every edge on subpath \(b\) has capacity exactly \(1/2\).

Next consider subpath \(e\). If \(n_e=0\), then subpath \(e\) consists of the single edge \((A,X)\). From the proof of \eqref{eq:step1_tightness}, the total outgoing capacity from \(A\) satisfies
\[
|m_A^{\mathrm{out}}|=\frac12.
\]
Since \(\bar m_{(A,X)}\subseteq m_A^{\mathrm{out}}\), we have
\[
|\bar m_{(A,X)}|\le |m_A^{\mathrm{out}}|=\frac12.
\]
Together with the previously proved lower bound \( |\bar m_{(A,X)}|\ge 1/2\), this gives
\[
|\bar m_{(A,X)}|=\frac12.
\]
If \(n_e\ge 1\), then every edge on subpath \(e\) has an adjacent edge on the same subpath. The adjacent-edge argument used above for subpath \(a\) implies that every edge on subpath \(e\) has capacity exactly \(1/2\).
The same argument applies to subpath \(f\), so that every edge on subpath \(f\) has capacity exactly \(1/2\).

This completes the proof of part~i), and hence of the theorem.

\section{Proofs of Propositions~\ref{prop: intersection if not disjoint and multicast} and~\ref{prop: Multicast have no intersection node}}\label{app:proofs-propositions-1-2}

\begin{proof}[Proof of Proposition~\ref{prop: intersection if not disjoint and multicast}]

Assume two distinct paths \( P_1 = (n_1^1, \cdots, n_{k_1}^1) \) and \( P_2 = (n_1^2, \cdots, n_{k_2}^2) \) are neither disjoint nor a multicast. We will show that there exists a node \( n_c \) such that \( n_i^1 = n_j^2 = n_c \) and \( n_{i-1}^1 \neq n_{j-1}^2 \) for some \( 1<i<k_1 \) and \(1 < j < k_2\).

    We will prove this by contradiction. In the rest of this proof, for a ``common node", we mean a node other than the source and the destinations. Suppose such a node \( n_c \) does not exist. This implies that either
    \begin{enumerate}
        \item there is no common node between \( P_1 \) and \( P_2 \), or
        \item for every common node \( n_c = n_i^1 = n_j^2 \), we have \( n_{i-1}^1 = n_{j-1}^2 \).
    \end{enumerate}

    First, if there is no common node \( n_c \) between \( P_1 \) and \( P_2 \), then the paths \( P_1 \) and \( P_2 \) are disjoint. This contradicts the assumption that \( P_1 \) and \( P_2 \) are not disjoint.

    Second, if for every common node \( n_c = n_i^1 = n_j^2 \), we have \( n_{i-1}^1 = n_{j-1}^2 \), then $n_c^\prime = n_{i-1}^1 = n_{j-1}^2$ is a common node of $P_1$ and $P_2$. By applying the same argument inductively, we have $n_1^1 = n_{j-i+1}^{2}= s$ if $i\leq j$ ($n_1^2 = n_{i -j +1}^{1}=s$ if $i \geq j$). If $i \neq j$, assume without loss of generality that $i<j$. Then $(n_1^2, \cdots, n_{j-i+1}^2)$ is a path from node $s$ to itself. Since $G$ is acyclic, this is a contradiction and so we must have $i=j$. Therefore, $P_1$ and $P_2$ are a multicast, which is a contradiction to the assumption that $P_1$ and $P_2$ are not a multicast. Hence, $P_1$ and $P_2$ must intersect at a node.
\end{proof}

\begin{proof}[Proof of Proposition~\ref{prop: Multicast have no intersection node}]
    Let $P_1 = (n_1^1, \ldots, n_{k_1}^1)$ and $P_2 = (n_1^2, \ldots, n_{k_2}^2)$ be two routing paths that form a multicast. By definition, there exists $l < \min(k_1, k_2)$ such that $n_i^1 = n_i^2$ for all $i = 1, 2, \ldots, l$ and $n_i^1 \neq n_j^2$ for all $l<i<k_1$ and $l<j<k_2$.

    We now prove the proposition by contradiction. Assume that $P_1$ and $P_2$ have a common intersection node $n = n_p^1 = n_q^2$ for some $1<p<k_1$ and $1<q<k_2$.

    We first consider the case that $p\leq l$. From the definition of a multicast, we have $n_p^1=n_p^2$. Additionally, from $n_p^1=n_q^2$, we have $n_p^2 = n_q^2$. This implies that $p=q$ as the graph is acyclic. Let $p=q=r$.
    If $r=1$, then $n$ is the source, which cannot be an intersection node. If $1<r\leq l$, then from the definition of a multicast, we have $n_{r-1}^1=n_{r-1}^2$. This implies that $n$ has only one input degree in the subgraph formed by $P_1$ and $P_2$. Then again, $n$ is not an intersection node. If $r > l$, since $r=p\leq l$, we have arrived at a contradiction.

    By symmetry, the case $q\leq l$ can be treated in exactly the same way as for the case $p\leq l$. Finally, for the case $l<p<k_1$ and $l<q<k_2$, we have $n_i^1 \neq n_j^2$ for all $l<i<k_1$ and $l<j<k_2$, which contradicts the condition that $n_p^1 = n_q^2$.

    Therefore, we conclude that the subgraph formed by $P_1$ and $P_2$ contains no intersection node.
\end{proof}

\section*{Acknowledgment}

The authors would like to thank Prof.~Kin~Hong~Lee,
Dr.~Raymond~K.~Chan, and Prof.~John~K.~Zao for their
helpful discussions during the early stages of this work.


\end{document}